\documentclass[trackchanges]{aastex701}

\graphicspath{{./}{figures/}}

\usepackage{amsmath}
\usepackage{adjustbox}
\usepackage{longtable}
\usepackage{booktabs}
\usepackage{placeins}
\usepackage{float}
\usepackage{needspace}
\hypersetup{hypertexnames=false}
\newcommand{\FibreNormSR}{0.9688}
\newcommand{\FibreNormMLP}{0.9824}
\newcommand{\FibreSRGap}{0.0146}
\newcommand{\FibreMLPGap}{0.0044}

\newcommand{\StellarMLPOriginalRtwo}{0.8353}
\newcommand{\StellarMLPSpectrumRtwo}{0.7916}
\newcommand{\StellarMLPNormalisedSpectrumRtwo}{0.7269}
\newcommand{\StellarMLPRawSpectrumRtwo}{0.8659}

\newcommand{\condz}{\texttt{cond+z}}
\newcommand{\origz}{\texttt{orig+z}}
\newcommand{\cond}{\texttt{cond}}
\newcommand{\orig}{\texttt{orig}}
\newcommand{\uncond}{\texttt{uncond}}

\usepackage{xcolor}

\shorttitle{Conditional latents for equation discovery}
\shortauthors{Rogers et al.}

\begin{document}
\title{Conditional latent factorisation for equation discovery: \\ Discovering interpretable stellar mass equations from representations of galaxy spectra.}

\author[orcid=0009-0008-2649-6426, sname='Rogers']{Brian Rogers}
\affiliation{Astrophysics, University of Oxford, Banbury Road, OX1 3RH, UK}
\email[show]{brian.rogers@physics.ox.ac.uk}  
\affiliation{Breakthrough Listen, University of Oxford, Denys Wilkinson Building, Keble Road, Oxford OX1 3RH, UK}

\author[orcid=0000-0001-9426-7723, sname='Bartlett']{Deaglan J. Bartlett}
\affiliation{Astrophysics, University of Oxford, Banbury Road, OX1 3RH, UK}
\email{deaglan.bartlett@physics.ox.ac.uk}

\author[orcid=0000-0001-5578-359X, sname='Lintott']{Chris J. Lintott}
\affiliation{Astrophysics, University of Oxford, Banbury Road, OX1 3RH, UK}
\email{chris.lintott@physics.ox.ac.uk}

\author[orcid=0000-0002-8873-5065, sname='Melchior']{Peter Melchior}
\affiliation{Department of Astrophysical Sciences, Princeton University, Princeton, NJ 08544, USA}
\email{peter.melchior@princeton.edu}

\author[orcid=0000-0003-4823-129X, sname='Croft']{Steve Croft}
\affiliation{Breakthrough Listen, University of Oxford, Denys Wilkinson Building, Keble Road, Oxford OX1 3RH, UK}
\affiliation{Breakthrough Listen, University of California, 501 Campbell Hall 3411, Berkeley, CA 94720, USA}
\affiliation{SETI Institute, 339 Bernardo Avenue, Suite 200, Mountain View, CA 94043, USA}
\email{steve.croft@physics.ox.ac.uk}

\author[orcid=0000-0001-5838-8405, sname='Bowles']{Micah Bowles}
\affiliation{Astrophysics, University of Oxford, Banbury Road, OX1 3RH, UK}
\affiliation{Ellison Institute of Technology, Heatley Rd, Oxford OX4 4GE, UK}
\email{micah.bowles@physics.ox.ac.uk}

\begin{abstract}
Representations from self-supervised learning are increasingly used as low-dimensional features of data in astronomy. Such representations reflect underlying physical properties of observed objects, making them useful for various downstream tasks such as parameter inference and outlier detection. 
This work examines representations of galaxy spectra, a particularly well-studied area for representation learning in astronomy, and uses them to develop a framework for automatic and physically motivated equation discovery. We take pre-trained representations and produce conditional
representations, a novel method which allows us to repress redshift and (later) other conditional information and thus discover interpretable equations for predicting stellar mass automatically
using a symbolic regression framework. We jointly fit redshift and the conditional latent, and discover equations with an interpretable and physically relevant form that align with theoretical expectations.
We extend the analysis by conditioning on the spectral normalisation factor, a flux-related quantity used to normalise each spectrum before encoding. 
Comparison with the redshift-conditioned results suggests that properties associated with flux-limited survey selection contribute substantially to stellar-mass prediction.
We find that the discovered equations learn a combination of conditional latent variables that aligns with a galaxy's position on the colour-magnitude diagram and distinguishes between red-sequence and blue-cloud galaxies. The methodology developed in this work, using conditional representations with symbolic regression, can provide insight into representations which are often not easily interpretable, as well as automating equation discovery using both known and unknown factors of variation.
\end{abstract}

\section{Introduction}
\label{sec:intro}
In this work, we attempt to discover interpretable equations for stellar mass by applying symbolic regression to conditioned representations of galaxy spectra. Self-supervised representations from neural networks are increasingly used to represent data in astronomy. Representations can be used for a series of downstream tasks; for galaxy spectra they have been used for outlier detection \citep{liang2023outlier, SpenderII, bohm2023fast, nicolaou2026identifying}, parameter estimation \citep{hahn2025reconstructing}, classification \citep{portillo2020dimensionality} and similarity search \citep{Parker_2024}. Neural networks trained using self-supervision can produce high-quality representations by training on large, survey-level data products;
models benchmark their performance against how well they recover physical parameters or classes from their representations using other, more lightweight models, often referred to as probes. Parameter regression and object classification using self-supervised representations are key motivations for the development of self-supervised models \citep{Parker_2024, parker2026aion, rizhko2025astrom3}. 

In this work, we use conditional representations \citep{2025dontcrepresentationsscientific} to repress redshift information in existing latent variables of galaxy spectra. Creating latent variables of galaxy spectra is a well-studied area of representation learning in astronomy \citep{portillo2020dimensionality, SpenderI, SpenderII, nicolaou2026identifying}; conditioning latent variables using additional information is a novel method which takes a step beyond existing representation learning approaches. Conditioning allows the representation to become insensitive to a given variable which is important if one wants to examine what the representation encodes beyond the known or nuisance variable.
We then apply symbolic regression to these conditional representations to produce interpretable equations for predicting stellar masses. Symbolic regression has been applied to representations in astrophysics before \citep{cranmer2020discovering, shao2023universal, lemos2023rediscovering}. For example, in \cite{sommovigo2026learning}, symbolic regression was used to effectively parameterise dust attenuation curves using latent variables produced by an Information-Ordered Bottleneck autoencoder \citep{ho2023information}. The learned equations outperformed existing dust attenuation models across dust mixtures whilst providing an interpretable form. 

Applying conditioning or controlling latent representations prior to the application of symbolic regression is a novel method. We analyse the discovered equations
and show that they align with what would be expected from analytical considerations, which allow us to interpret the conditional latents physically. We present this work as a general framework for interpretable regression on latent variables in the presence of known factors and provide motivation for this in \S\ref{sec:motivation}.

In \S\ref{sec:data} we introduce the data used in this work; \S\ref{sec:methods} describes the methodology
for producing the underlying representation, conditional representation and the symbolic search. We present results
in \S\ref{sec:results}, where we analyse the learned equations (\S\ref{subsec:frontier}, \S\ref{subsec:inspect}),
interpret these equations in relation to theoretical considerations (\S\ref{subsec:interpretation}, \S\ref{subsec:notevolution}),
and establish that the relation encodes selection bias (\S\ref{subsec:selection}). 
In \S\ref{sec:norm_conditioning}, we condition on a flux-related quantity, the spectral normalisation, demonstrating that the method can be extended to different conditioning variables, and compare the results with those in \S\ref{sec:results}. This comparison suggests that flux effects play a significant role in prediction.
We finish by exploring the potential applications for this method beyond the example presented in this work and some consequences for training self-supervised models in \S\ref{sec:discussion}.

\section{Motivation}
In the following section, we outline the motivation for this work. We briefly describe how stellar mass may be derived from the luminosity in \S\ref{subsec:first_principles}. We then discuss how stellar mass would be estimated from representations or latent variables in \S\ref{subsec:building_predictions} and the problems with traditional approaches. We propose a method to address these issues in \S\ref{subsec:entanglement}. The wider implications for the developed method are discussed later, in \S\ref{sec:discussion}.

\label{sec:motivation}
\subsection{Stellar mass from first principles}
\label{subsec:first_principles}
For a flux-limited survey, a galaxy of
luminosity $L$ is detected only if
\begin{equation}
\label{eq:flux-threshold}
  F = \frac{L}{4\pi D_L^2(z)} \;\geq\; F_{\rm lim},
\end{equation}
where the limiting flux is $F_{\rm lim}$, $L$ is the luminosity, $z$ is the redshift, and $D_L$ is the luminosity distance. For an observed galaxy, the flux--luminosity relation gives
\begin{equation}
\label{eq:lum-from-flux}
  L = 4\pi D_L^2(z)\, F .
\end{equation}
Converting to stellar mass using the mass-to-light
ratio $\Upsilon \equiv M_\star/L$ and taking base-ten logarithms,
\begin{equation}
\label{eq:split-from-flux}
  \log_{10} M_\star \;=\; 2\log_{10} D_L(z) \;+\; \log_{10} F \;+\; \log_{10} \Upsilon \;+\;\mathrm{const},
\end{equation}
and since $D_L \approx D_H\,z$ at low redshift, where $D_H = c/H_0$ is the Hubble distance,
\begin{equation}
\label{eq:z2}
  \log_{10} M_\star \; \approx \; \underbrace{2\log_{10} z\vphantom{\log_{10} f}}_{\text{Geometric}}
  \;+\; \underbrace{\log_{10} F +\log_{10} \Upsilon \;}_{\text{Galaxy}} \;+\; \mathrm{const}.
\end{equation}
Equation~\ref{eq:z2} allows one to see clearly the contribution of redshift and galaxy properties to the stellar mass which will be useful for comparisons later in this work.

\subsection{Building a prediction for stellar mass from latent variables}
\label{subsec:building_predictions}
Suppose that we have a representation of a galaxy's spectrum, $x_i$, which encodes the properties of the galaxy. If the representation has encoded enough information and we have a sufficiently expressive function, $f$, then
\begin{equation}
    \log_{10}{\widehat{M}_{\star,i}} = f(x_i),
\end{equation}
where $i$ denotes an individual galaxy and $\log_{10}{\widehat{M}_{\star,i}}$ is a predicted stellar mass. If the latent representation contains information about the redshift, the flux and the mass-to-light ratio of the galaxy, then in principle it can accurately predict the stellar mass. This underlies many motivations for the use of representations in astronomy: given sufficiently good representations (i.e., that contain the necessary information), one can recover parameters with probes trained on the representations. However, we cannot necessarily tell what exactly in the representation is being used by the predictor. 

One problem with this approach is that neural network probes are often considered, for all practical purposes, black boxes. This may not matter if one cares only about regression or classification performance, but it may pose a significant hurdle to one who wishes to explain how their models work or what their representations mean. One solution is to use symbolic regression, which searches for equations that fit data from a pre-defined function space \citep[see, e.g.,][]{Kronberger_2024}.

In the next section, we address a fundamental problem for any physical explanation when using symbolic regression: when latent variables are entangled.

\subsection{The problem of entanglement}
\label{subsec:entanglement}
Representation learning frameworks will not naturally encode factors, such as redshift, flux and mass-to-light ratio, in distinct dimensions of a representation automatically: they are entangled and can encode information in a highly non-linear way. This makes any physical interpretation of latent variables challenging. When learning equations using symbolic regression, it can make it difficult to interpret the underlying form, especially when known factors are present, because many different latent variables can encode relevant information to a particular known factor. See \cite{wu2025insights} for a discussion on this type of behaviour that is relevant to astronomy.

If $x_i$ were conditioned on a known factor so that it was essentially independent of a factor or factors that we already understand, this would help solve problems associated with entanglement. We could learn equations in terms of these latents and what is already known, enabling us to more easily identify and interpret what additional information is contained within the latent representation. This is potentially a powerful mechanism for actually understanding what representations contribute and mean beyond what we already know. Controlling representations would be generally useful because of this property: that we could isolate parts of the representation that known factors cannot account for.

For example, one might try to learn to predict the stellar mass with symbolic regression using latent variables and redshift; however, this is not straightforward if redshift information is already strongly encoded and entangled in the latent variables. In such a case, any physical interpretation of the equation produced by our regression would be obscured. Without a more sophisticated method, it would be difficult to separate out an axis for redshift and then to reproduce the known form in Equation~\ref{eq:z2}. We also would not know if a particular latent included in any equation actually reflects the galaxy properties or whether it encodes something different, such as the geometric relation of redshift in Equation~\ref{eq:z2}.

If we knew what the underlying equation should be, we could impose a suitable form, such as one stemming from Equation~\ref{eq:z2}
\begin{equation}
    \label{eq:expected_model}
     \log{\widehat{M}_{\star,i}} = f(z_i, x_i) = 2\log{D_L(z_i)} + g(z_i, x_i) + C
\end{equation}
where $2\log{D_L(z_i)}$ is the geometric term of Equation~\ref{eq:z2} and $g(z_i, x_i)$ is an unknown function that would reflect galaxy properties. Ideally, $g$ should be something that is easy to understand and relate to the galaxy properties in Equation~\ref{eq:z2}. However, nothing guarantees that the latent variables can produce anything like the form of Equation~\ref{eq:z2} if they are strongly entangled with redshift; we will explore this further in \S\ref{subsec:interpretation}. 

To find this type of equation automatically is difficult and it requires solving two problems: i) finding a good representation $x_i$ with little dependence on redshift and ii) discovering the equation from scratch. In this work, we use conditional representations from the method presented in \cite{2025dontcrepresentationsscientific} to help address i); we then use symbolic regression to solve ii) using the conditional representations along with redshift (the known factor). We discover a close approximation to Equation~\ref{eq:expected_model} and important aspects of the underlying stellar mass equation in Equation~\ref{eq:z2}, from only data and mild assumptions about the function space. This helps us to understand the role of survey selection in the prediction, and interpret what the representation indicates about the physical properties of the underlying galaxies.

\section{Data}
\label{sec:data}

We use optical spectra from the main galaxy sample of the Sloan Digital Sky Survey I and II \citep{Abazajian_2009}.
We use the data provided by `Multimodal Universe' (MMU) \citep{audenaert2024multimodal} which selects the primary spectra of galaxies with ``good'' plate qualities from Data Release 17 \citep{Abdurro’uf_2022}.
In \S\ref{sec:redshift_removal}, we split the spectra at random into an 80:10:10 (train/validation/test) split. This produces a training set of $422,481$ spectra, with validation and test sets of $52,810$ and $52,811$ spectra, respectively. During this work, we found an issue in the MMU data-processing pipeline using an outlier detection method on the same conditional representations we present here; the method is beyond the scope of this work and will appear in a follow-up.  The issue introduces mislabelling of a small number of spectra: from preliminary work, we estimate that 0.5\% of the spectra have been assigned the wrong catalogue attributes, including spectrum ID and redshift. We do not expect this small mislabelling rate to materially affect the results presented in this work. 

For the values of stellar mass, $\log_{10}\!\left(M_\star/M_\odot\right)$, used in this work, we adopt the MPA-JHU catalogue's estimates of \texttt{lgm\_tot\_p50}, derived using the Bayesian methodology and model grids described in \cite{2003MNRAS.341...33K}. We use $\log_{10}{M_\star}$ as a shorthand for the logarithmic stellar mass. We match the spectra to the SDSS DR8 \citep{aihara2011eighth} galaxy catalogue distributed through astroML \citep{astroML}, accessed using \texttt{fetch\_sdss\_specgals}. This catalogue incorporates photometric and spectroscopic quality cuts, together with a redshift selection of $z > 0.02$, as specified in its documented SQL query.\footnote{\url{https://github.com/astroML/astroML/blob/ef1ae3c0d3beaf7176849c7b796acbcfa1425855/astroML/datasets/sdss_specgals.py\#L61-L72}} We cross-match the SDSS sample with the catalogue using the spectrum's object ID, \texttt{specObjID}. We keep objects at redshift $z\leq0.3$; the vast majority of objects lie below redshift $z=0.3$, and
this is therefore a reasonable range of galaxies to consider and we may expect modest redshift evolution in this range.  We filter for galaxy spectra with a mask ratio, which is defined to be the proportion of pixels in the spectrum that are not usable, less than or equal to 0.5 (i.e., at least half of the spectrum is available and has not been masked). We also drop
any spectra that do not have a reported stellar mass. This produces training, validation and test sets of 352{,}896, 44{,}246 and 44{,}141 spectra respectively, after applying the cuts for the redshift conditioning analysis. The normalisation conditioning analysis uses training, validation and test samples of 352{,}855, 44{,}240 and 44{,}135 spectra, respectively, after removing any non-finite or non-positive normalisation values.

\section{Methods}
\label{sec:methods}

\subsection{\textit{Spender}: auto-encoding galaxy spectra}
In this work, we use the representations produced by the \textit{Spender I} autoencoder model for galaxy spectra \citep{SpenderI}. The \textit{Spender} model is an autoencoder that is trained to compress and reconstruct spectra as accurately as possible using an
error-weighted $L_2$ loss; it uses an attentive convolutional encoder and decoder with a redshift operation, spectrum resampling,
and convolution after the decoder block. We refer the reader to the \textit{Spender I} paper for architectural and loss considerations along with technical implementations. We use \textit{Spender I} as a backbone and keep the model's weights frozen;
we train only the flow model on the existing 10-dimensional latent representations (\S\ref{subsec:fm}, \S\ref{sec:redshift_removal}). We adopt the same data processing methodology from the \textit{Spender} paper:
each spectrum is resampled onto a fixed-length vector of dimension 3921 and then normalised by dividing by the median flux in the region between
rest-frame 5300~\AA{} and 5850~\AA{} \citep{SpenderI, melchior_Spender}. We note that this will likely affect how luminosity is encoded in the latent representation.

\subsection{Flow matching}
\label{subsec:fm}
Flow matching is a generative modelling framework that interpolates between couplings of arbitrary source and target distributions \citep{lipman2022flow}.
Flow matching allows one to transform a simple distribution into a more complex and often intractable target distribution. In our case, we can map a simple Gaussian distribution to the more complex distribution of latent variables produced by the \textit{Spender} model \citep{2025dontcrepresentationsscientific}. In Appendix~\ref{app:latent_distributions}, we plot the original and conditional latent distributions dimension by dimension, to illustrate the transport between the base and target to be learned by the flow model.

A flow is a deterministic, time-continuous, bijective transformation of a $d$-dimensional Euclidean space $\mathbb{R}^d$, which can be extended to other state spaces.
A flow $\psi$ can be defined in terms of a velocity field, $u$, often referred to as a vector field, using an ordinary differential equation (ODE) \citep{lipman2024flow}:
\begin{equation}
  \label{eqn:flow_ode}
  \frac{d}{dt}\psi_t(x_0)
  = u_t\!\left(\psi_t(x_0)\right),
  \qquad \psi_0(x_0)=x_0.
\end{equation}
Here, $t$ is a timestep that parameterises the stage in the transformation between distributions, i.e., $t=0$ is the base distribution and $t=1$ is the target distribution. Flow matching learns the velocity field $u_t$, and the
resulting flow is evaluated by numerically solving
Equation~\ref{eqn:flow_ode}.

A probability path $p_t$ is required to interpolate between the source, $x_0 \sim p_0$, and target distributions, $x_1 \sim q$.
A common choice for the probability path is the conditional optimal-transport (OT) or linear path with a unit Gaussian source distribution $p_0 = \mathcal{N} (0, I)$:

\begin{equation}
     p_{t|1}(x|x_1) = \mathcal{N}(x|t x_1, (1 - t)^2 I),
      \qquad 0 \leq t < 1,
\end{equation}
where $x_1\sim q$. Averaging these conditional distributions over the target samples defines $p_t$, which approaches
$q$ as $t\to1$. For training, we independently sample $x_0$ and $x_1$ from the base and target distributions and construct interpolation points:
\begin{equation}
    x_t = (1 - t)x_0 + tx_1 .
\end{equation}
A neural network is trained to predict the interpolation velocity from $x_t$ and $t$, using the loss defined in Equation~\ref{eq:cfm_loss}.
For Gaussian optimal-transport, the loss function for the velocity field model, $u_t^{\theta}$, parameterised by the model weights $\theta$, is

\begin{equation}
    \label{eq:cfm_loss}
    \mathcal{L}_u = \mathbb{E}_{t, x_0, x_1} ||u_t^{\theta}(x_t) - (x_1 - x_0)||^2,
\end{equation}
where $t \sim \mathcal{U}[0,1]$, $x_0 \sim \mathcal{N}(0,I)$ and $x_1 \sim q$.
With a trained velocity model, it is then possible to sample from the data distribution by solving the ODE defined in Equation~\ref{eqn:flow_ode} with an appropriate numerical method \citep{Iserles_2008}. 

In this work, $p_0$ is a unit Gaussian and $q$ is the distribution of galaxy-spectrum representations produced by the \textit{Spender} encoder. As the flow is bijective, it is also possible to recover the `seed' from the base distribution that generates the target by solving the ODE in reverse from the target distribution. We note that errors in the solution of the ODE may impact the base representations and therefore a strong solver is ideal to minimise this source of error. We use the `midpoint' method with 20 solver steps for the representations presented in this work implemented by the flow matching library \citep{lipman2024flow, torchdiffeq}. We note that for the counterfactual generation example in Section~\ref{subsec:effect_norm_conditioning} we use 100 solver steps.

A conditional flow takes additional information, $y$, changing the conditional loss to be

\begin{equation}
    \mathcal{L}_c = \mathbb{E}_{t, x_0, x_1, y} ||u_t^{\theta}(x_t, y) - (x_1 - x_0)||^2,
\end{equation}
where $x_1$ and $y$ are paired targets. In our case, $x_1$ is a latent representation and $y$ is the galaxy's redshift. We train the flow matching model using both $\mathcal{L}_u$ and $\mathcal{L}_c$. For a fraction of the data in each mini-batch used to train the network, we replace $y$ with $\varnothing$ \citep{ho2022classifier}, a null vector which contains no conditional information. We replace $50\%$ of the conditioning information in each mini-batch which provides equal weighting to both pathways in the overall loss. This means that the network can approximate both the conditional and unconditional flow using the same neural network. In the following section \S\ref{sec:redshift_removal}, we discuss how these seeds are recovered and briefly describe their properties when conditioning information is present.

\subsection{What We Don't C (WWDC)}
\label{sec:redshift_removal}
In this work, we use conditional latent flow matching with a classifier-free guidance approach to training.
For more general details on the methodology, please refer to \cite{2025dontcrepresentationsscientific}.
We train a flow matching model on the outputs of the frozen \textit{Spender} model.
The flow model transforms a simple unit Gaussian distribution into the target latent distribution: the latent space of the \textit{Spender} model.
Our choice of base distribution is arbitrary. However, the Gaussian choice provides an elegant and straightforward coupling path to learn between the base and target distributions.

We use redshift as a piece of conditional information when generating the latent variable distribution.
For each latent variable encoding a galaxy's spectrum, we then recover its ``seed'': the variable in the base distribution that deterministically maps to the target latent variable using the seed together with the redshift value.
When using a flow matching path with guidance, it is expected that a fully conditional flow can remove information associated with the redshift whilst still maintaining properties not associated with redshift \citep{2025dontcrepresentationsscientific}.
In practice, this means that correlations between the latent variables and redshift will be reduced because redshift is provided during the conditioning process; the
initial ``seed'' need not encode it. In the following sections we use the following names to refer to latent variable types:

\begin{itemize}
  \item Original (\orig): the latent variable produced by the \textit{Spender} model. This is fixed from the pre-trained \textit{Spender} model
  and is what the latent flow matching uses as a target. We denote the original latent variables as $\tilde{x}_k$, where $k$ denotes the latent index.
  \item Conditional seed (\cond): the latent variable produced by inverting the flow model, solving from the target distribution to the base,
  using available conditioning information. In this case, we use the redshift as conditioning; redshift is therefore the variable repressed in the base distribution. We denote the conditional seeds as $x_k$, where $k$ denotes the latent index.
  \item Unconditional seed (\uncond): the latent variable produced by inverting the flow model without using any conditional information. A null variable used to train the model unconditionally
  is used in place of any conditional information.
\end{itemize}

The architecture of the flow model used in this work is inspired by \cite{gengmean}. The velocity-field network comprises linear layers, Adaptive Layer Normalization (AdaLN) blocks \citep{peebles2023scalable} and SiLU activations \citep{elfwing2018sigmoid}. The time steps from the flow are embedded using sinusoidal embeddings and the conditional variable, redshift, is projected to the hidden dimension using a single linear layer. The timestep and conditional embeddings are added and used as input to the AdaLN layer which offers an expressive conditioning mechanism for the flow.

\subsection{Symbolic regression}
Having described the methodology to create the conditional representations from the existing \textit{Spender} representations in \S\ref{sec:redshift_removal}, we now describe how symbolic regression is used. We use the genetic-programming-based Operon code \citep{Burlacu:2020:GECCOcomp} to fit the symbolic equations used in this work. We fit the stellar mass, $\log_{10}{M_\star}$ (described in \S\ref{sec:data}), using the latent variables listed in \S\ref{sec:redshift_removal}. In addition to fitting the latent variables, we fit only redshift to predict stellar mass; we also append redshift to the original and conditional latent variables respectively. The full set of variables used to predict stellar mass is:

\begin{itemize}
  \item Original only (\orig): the latent variable produced by the \textit{Spender} model, which is what the latent flow matching uses as a target.
  \item Original and redshift (\origz): the original latent variable as above with redshift appended as an additional input. 
  \item Conditional only (\cond): the latent variable produced by solving the flow model using redshift.
  \item Conditional and redshift (\condz): the conditional latent variable as above with redshift appended as an additional input. 
  \item Unconditional only (\uncond): the latent variable produced by inverting the flow model without using redshift in conditioning.
  \item Redshift only ($z$): redshift is the sole variable used to predict the target variable, stellar mass.
\end{itemize}

The search allows the four arithmetic operations (addition, subtraction, multiplication and
division) together with natural logarithms, the exponential function and powers (i.e., $x^n$) plus fitted constants and
the input variables themselves. The logarithm uses either $\ln|x|$ or $\ln(x+1)$. The search is driven by two
objectives, mean squared error and expression length, so that each run returns a Pareto front
rather than a single equation. 

Before symbolic regression, we standardise each latent using the mean and standard deviation of the training set and apply the same transformation to the validation and test sets. We do not rescale redshift when it is used in the fits. For each search seed, we randomly select 10,000 training spectra. We limit the search trees to contain at most 25 nodes; expression lengths also include outer multiplicative scale and additive offsets added by the Operon code which can increase the search to up to $L=29$. Each search runs for up to 1,000 generations with an evaluation budget of $10^7$ and up to 1,000 iterations per local coefficient optimisation. We also use the SymPy package \citep{10.7717/peerj-cs.103} to convert the equations into a machine
readable format.

We exclude candidate expressions flagged as having any nonfinite predictions on the full training and validation sets. At each maximum length budget, we select the eligible expression with the highest validation $R^2$ among lengths up to the budget for each seed; we favour shorter lengths in the event of a tie and then report the test $R^2$. For the frontier plots only, where a selected expression produces any nonfinite values on the test set, we display the highest finite test $R^2$ among the selected equations at smaller length budgets for the same seed. This fallback does not change the selected equation or its recorded score; the tables in Appendix~\ref{app:full-front} report the equations returned by Operon at their exact lengths along with their test scores. We average the displayed scores across the three seeds to quantify the symbolic-search variability across the set of fixed representations and mark a point with an open triangle if any seed used a fallback.

\section{Results}
\label{sec:results}
\subsection{The performance--complexity frontier}
\label{subsec:frontier}

\begin{figure}[htbp]
  \centering
  \includegraphics[width=0.90\linewidth]{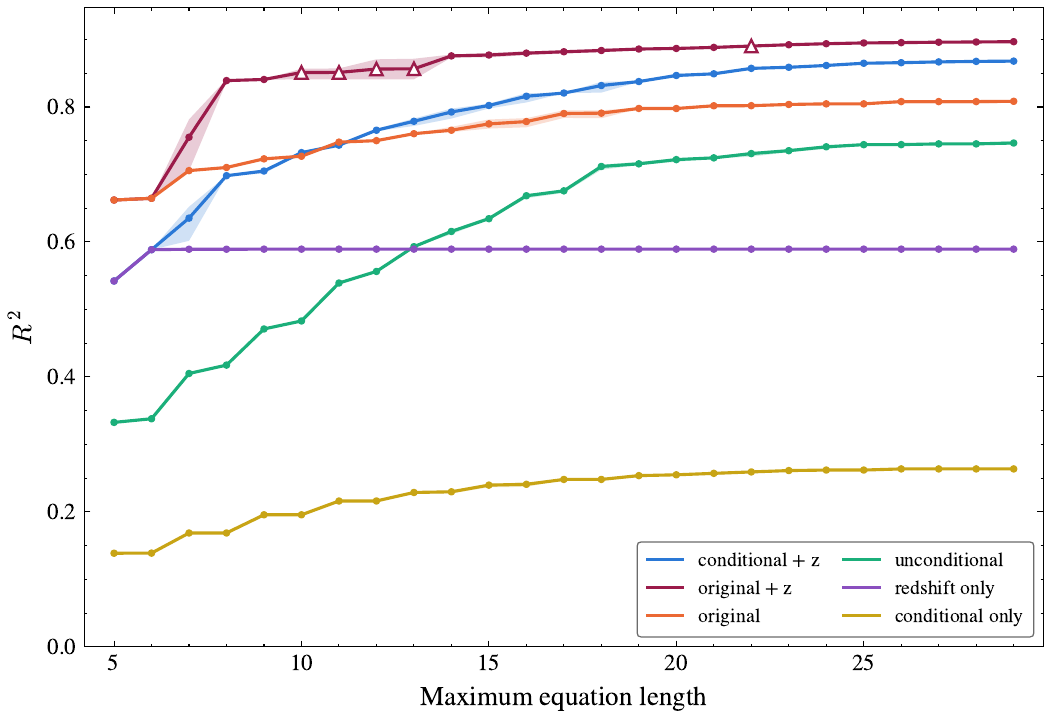}
  \caption{$R^2$ against expression complexity for stellar mass predictions on the test set, for each representation. Each curve is the equation selected by validation $R^2$ for each seed, evaluated on the test set and averaged over seeds. The shaded regions represent the range of the best and worst performing equation for the seeds. \condz\ remains above \orig\ from length
  $\sim$12. Redshift alone is approximately flat from $L=6$ at $R^2$ = 0.589, with only
a small further gain at larger budgets. We use an open triangle to denote any length for which any of the seeds falls back to the $R^2$ of a lower length because it contains nonfinite predictions on the test set.
  }
  \label{fig:frontier}
\end{figure}

Figure~\ref{fig:frontier} shows the Pareto frontier, the tradeoff between equation complexity and prediction performance for stellar mass measured with $R^2$, which is the proportion of the variation in the stellar mass that is predictable from symbolic regression models using the following distinct variable types:
redshift ($z$) only, conditional only (\cond), unconditional (\uncond), original (\orig), original with redshift (\origz), and conditional with redshift (\condz) as outlined in \S\ref{sec:redshift_removal}. We observe that the original latent variable produced by the \textit{Spender} model
achieves a mean test $R^2=0.808$ when predicting stellar mass at a maximum equation length of 29.

On its own, \cond\ predicts the stellar mass with a mean test $R^2=0.264$ at a maximum equation length of $29$, which is much worse than \orig. This is expected from Equation~\ref{eq:z2} because redshift is an important variable in predicting stellar mass; conditioning reduces the representation's redshift dependence, as intended. However, learning a symbolic equation jointly with the conditional latent variable
and redshift outperforms \orig\ for all length budgets of $12$ and above. This means redshift, as expected,  provides a significant contribution to the stellar mass prediction: when it is controlled for in \cond, performance gets much worse but when it is appended to the conditional representation to produce \condz\ and refitted, prediction improves significantly.

A fair comparison of performance is with the original latent variable and redshift (\origz) because including redshift in the equation search can provide additional information to drive better prediction. The \origz\ equations perform better when considering Figure~\ref{fig:frontier} which is expected. We observe that the difference between the mean test $R^2$ values of the \origz\ and \condz, at $L=29$, is $0.029$. The performance gap may reflect differences in how readily a finite length symbolic equation search can express the prediction in the two representations. Small numerical errors in the inverse may also contribute which means that information may be lost in the conditional latent. However, the important use case for the conditional latents developed for this work over the originals is demonstrated in \S\ref{subsec:inspect} and \S\ref{subsec:interpretation}.

Appending redshift to the conditional representation significantly increases the symbolic regression's performance for stellar mass
prediction over redshift alone, which shows approximately an $R^2=0.589$ from equation lengths of 6 and above. Using the conditional representation along with redshift achieves a mean test $R^2\approx0.868$ across seeds at a maximum expression length of 29.
In \S\ref{subsec:interpretation}, we interpret the learned functional forms of these equations as being driven primarily by the redshift-dependent mass distribution of the survey sample, which is strongly shaped by its flux-limited selection --- a selection effect closely related to Malmquist bias --- and further predictive power provided by the conditional latent variables.

To summarise, conditioning the representation and applying symbolic regression makes the redshift-dependent contribution to stellar-mass prediction explicit. The improvement of \condz\ over redshift alone demonstrates that the conditional representation retains additional predictive information. We explore the physical interpretation of this information in the following sections.

We note that the prediction performance is not perfect and this is expected. The total mass from the MPA-JHU catalogue uses the photometry whilst we are using representations derived from the spectra and not the photometry. Further, the \textit{Spender} encoder normalises the spectra before encoding which means that the latents may not be directly aware of a spectrum's flux. It is also important to consider that the encoding itself can lose information due to the compression of the spectrum to ten latent variables.

To assess stellar-mass prediction from the spectra and their
representations, we trained multilayer perceptrons (MLPs) on the same
10,000 objects as the seed-42 symbolic-regression analysis. Models
selected by validation MSE achieved test-set $R^2$ values of
\StellarMLPOriginalRtwo{} for the original latents,
\StellarMLPRawSpectrumRtwo{} for raw-flux spectra,
\StellarMLPNormalisedSpectrumRtwo{} for normalised spectra, and
\StellarMLPSpectrumRtwo{} for normalised spectra with an asinh
transformation. The stronger performance with raw flux suggests that
flux amplitude provides useful predictive information, consistent with its removal by normalisation 
prior to encoding. These results provide 
benchmarks for the predictive performance of the symbolic-regression models using the same 10{,}000 training spectra. 
Further details are given in 
Appendix~\ref{app:stellar_mlp}.

\begin{figure}[htbp]
      \centering
      \includegraphics[width=0.9\textwidth]{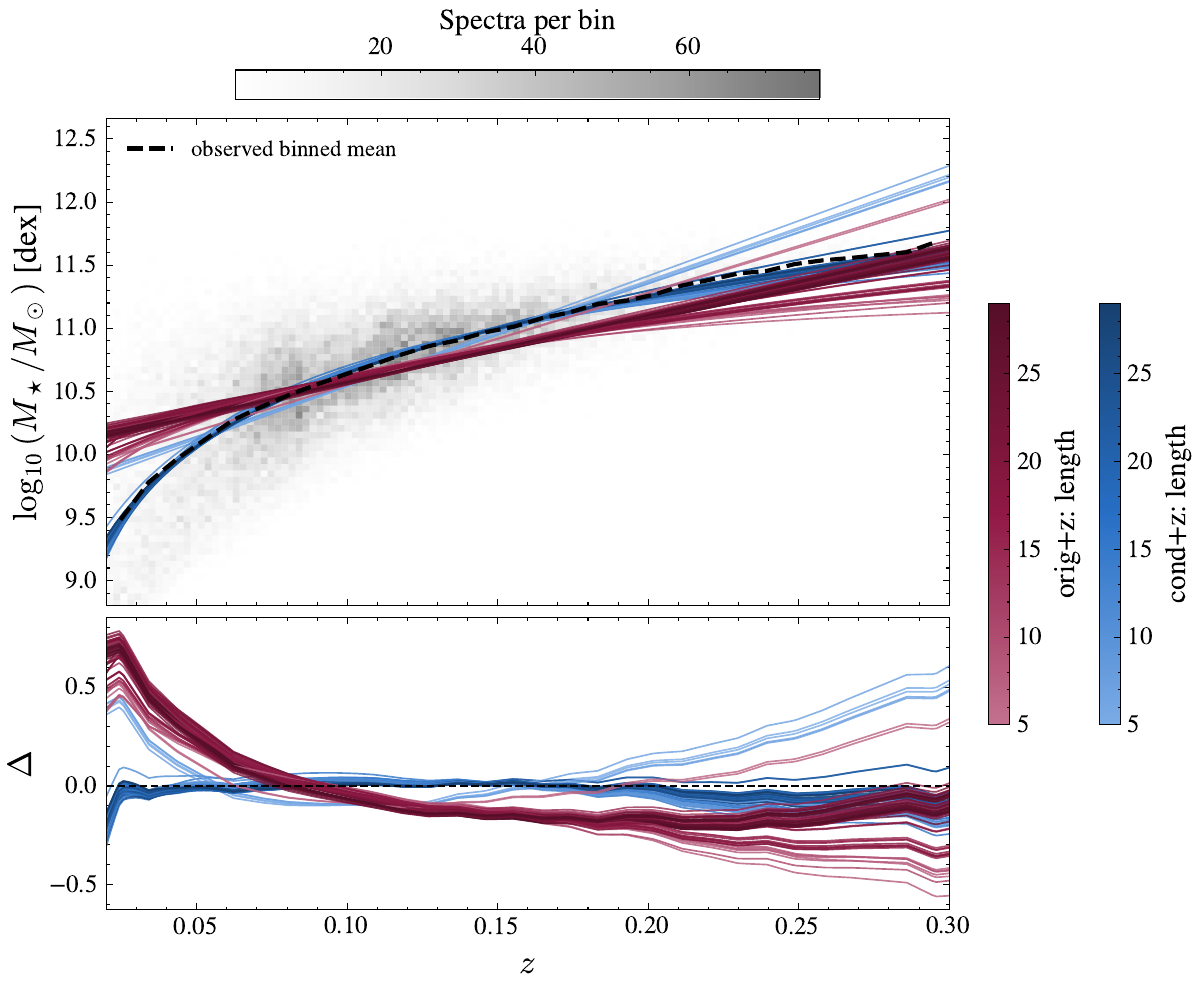}
      \caption{$a + bF(z)$, the dominant redshift part of Equation~\ref{eq:canonical}, is isolated by setting
      every latent $x_k=0$ and is plotted for each retained, redshift-dependent expression in the Pareto front. The observed density of stellar mass
      in the test set is plotted along with the conditional mean (black dashed).
      The \condz\ curves follow the observed conditional mean closely. The \origz\ curves do not lie on the conditional mean indicating that the latent terms encode redshift-related properties. Lower panel: $\Delta$, the deviation of
      each curve from the observed conditional mean.
      }
      \label{fig:x0}
\end{figure}

\subsection{Inspecting the learned equations using the conditional representations and redshift}
\label{subsec:inspect}
In \S\ref{subsec:frontier}, Figure~\ref{fig:frontier} showed that increasing the equation complexity
improved performance at predicting stellar mass with gains plateauing at larger equation lengths. For example, the prediction gains are marginal for many of the curves beyond lengths 20-25 and we do not consider lengths higher than 29. All of the equations discovered for \condz\ are
presented in Appendix~\ref{app:full-front}. For the \condz\ front (seed 42), we see the following discovered equations:

\begin{equation}
    \log_{10}\widehat{M}_{*,L=20}
    =
    c_0
    \left(
        \alpha_1 x_1
        + \alpha_3 x_3
        + \alpha_5 x_5
        + \alpha_6 x_6
        + \alpha_9 x_9
        + e^{\alpha_{10}x_{10}}
    \right)
    \ln\left|\ln(1-\beta_1 z)\right|
    + c_1,
\end{equation}

\begin{equation}
    \log_{10}\widehat{M}_{*,L=21}
    =
    c_0
    \left(
        \alpha_1 x_1
        + \alpha_3 x_3
        + \alpha_5 x_5
        + \alpha_6 x_6
        + \alpha_7 x_7
        + \alpha_9 x_9
    \right)
    \ln(\beta_1 |z|)
    + c_1 \ln(\beta_2 z + 1)
    + c_2,
\end{equation}

\begin{equation}
    \log_{10}\widehat{M}_{*,L=22}
    =
    c_0
    \left(
        \alpha_1 x_1
        + \alpha_3 x_3
        + \alpha_5 x_5
        + \alpha_6 x_6
        + \alpha_7 x_7
        + \alpha_9 x_9
        + e^{\alpha_{10}x_{10}}
    \right)
    \ln\left|\ln(1-\beta_1 z)\right|
    + c_1,
\end{equation}

\begin{equation}
    \log_{10}\widehat{M}_{*,L=23}
    =
    c_0
    \left(
        \alpha_1 x_1
        + \alpha_3 x_3
        + \alpha_5 x_5
        + \alpha_6 x_6
        + \alpha_7 x_7
        + \alpha_9 x_9
        + \alpha_{10}x_{10}
    \right)
    \ln(\beta_1 |z|)
    + c_1 \ln(\beta_2 z + 1)
    + c_2,
\end{equation}

\begin{equation}
    \log_{10}\widehat{M}_{*,L=24}
    =
    \left(
        c_0
        + \alpha_1 x_1
        + \alpha_3 x_3
        + \alpha_5 x_5
        + \alpha_6 x_6
        + \alpha_7 x_7
        + \alpha_9 x_9
        + \alpha_{10}x_{10}
    \right)
    \ln(\beta_1 |z|)
    + c_1,
\end{equation}

\begin{equation}
    \log_{10}\widehat{M}_{*,L=25}
    =
    c_0
    \left(
        \alpha_1 x_1
        + \alpha_3 x_3
        + \alpha_4 x_4
        + \alpha_5 x_5
        + \alpha_6 x_6
        + \alpha_7 x_7
        + \alpha_9 x_9
        + \alpha_{10}x_{10}
    \right)
    \ln(\beta_1 |z|)
    + c_1 \ln(\beta_2 z + 1)
    + c_2.
\end{equation}
$\alpha_i$, $c_i$, and $\beta_i$ are constants which do not necessarily have the same numerical value between equations. These expressions share a redshift-dependent modulation of a latent contribution, although the latent contribution is not always fully linear: the $L=20$ and $22$ expressions contain an exponential latent term. The $L=21$, $23$, $24$, and $25$ expressions have a linear latent contribution and can be written in the form
\begin{equation}
\label{eq:canonical}
      \log_{10} \widehat{M}_\star = a + b\left[F(z) + G(z)\sum_k w_k x_k\right],
\end{equation}
where $x_k$ denotes a conditional latent variable at index $k$, $w_k$ is a fitted weight for each latent, and $F$ and $G$ are
functions of redshift alone. $a$ and $b$ are constants. This equation has a straightforward interpretation: a redshift curve $a + bF(z)$, plus a \emph{single} linear direction in
latent space, $\sum_k w_k x_k$, whose amplitude is modulated by a function of redshift, $G(z)$.

Equation~\ref{eq:canonical} is the discovered form of the first seed (seed 42) at $L=24$. The corresponding expressions for seeds 43 and 44 reduce to the same structure using a first-order Taylor expansion, as demonstrated in Appendix~\ref{app:seeds}. 

For simplicity, we normalise the weights of the latent sum such that $\hat w_k = -w_k/\lVert w\rVert$. This provides a more interpretable way of understanding the contribution of each dimension of the representation. We then denote the latent sum as $s$:
\begin{equation}
    \label{eq:s_def}
    s \triangleq \sum_k \hat{w}_k x_k, \qquad A(z) \triangleq -b\,\lVert w\rVert\,G(z)\end{equation}
where we can absorb the normalisation into $A(z)$. This means that Equation~\ref{eq:canonical} can also be written as
\begin{equation}
\label{eq:canonical_simple}
      \log_{10}\widehat M_\star = a + bF(z) + A(z)\,s .
\end{equation}

\subsection{Interpreting the learned equations: $a + bF(z)$ traces the redshift-conditional mean for stellar mass}
\label{subsec:interpretation}
Having established a general and interpretable form of the learned equations, we now examine what the redshift component is. 
Under Equation~\ref{eq:canonical}, the conditional latents enter only through $bG(z)\sum_k w_k x_k$, so setting
every $x_k$ to zero removes the latent component, leaving a function that depends only on redshift. The blue curves
in Figure~\ref{fig:x0} show all of the retained \condz\ expressions with $x_k=0$, across all seeds.
The black dashed line is the observed conditional mean of $\log_{10} M_\star$, taken in 30 redshift bins over $0.02 < z < 0.3$. The recovered curves from the conditional and redshift fit follow the empirical conditional mean much more closely than the original and redshift fit, suggesting that the original latent variables still contain redshift-related information. This provides evidence that the conditioning mechanism is effective; with conditioning, we have made the representations more insensitive to redshift, leaving the (mean) redshift relation of the sample for the symbolic regression model to learn from the supplied redshift.

The agreement of the empirical conditional mean with the learned equations suggests that the prediction of stellar mass is strongly influenced by the redshift-dependent selection of the survey. In this flux-limited sample, this selection is closely related to the Malmquist bias: at increasing redshift, only increasingly luminous galaxies are observable, producing a redshift-dependent distribution of stellar masses. There is also the effect that at lower redshifts we are also less likely to observe very bright objects because for the same redshift interval, we sample a smaller volume. From an observational standpoint this is hardly surprising. 
However, it is not obvious that representation learning should discover this.
As latent variables are often entangled with multiple factors, it is not often clear why a representation
can successfully (or not) predict a given factor. Given the learned, separable equations and zeroing the conditional latents, the explanation becomes straightforward: 
the dominant term carrying the prediction is $a + bF(z)$, the redshift-only component of the equations,
tracing the empirical redshift-conditional mean stellar mass. This redshift dependence is consistent with the selection effects expected from a flux-limited survey and, in particular, with the Malmquist bias. This interpretation does not exclude genuine redshift evolution of the galaxy population, which could also contribute to the observed redshift dependence; rather, it identifies the selection effect expected from the flux-limited survey as a major contribution. We address the potential implications for modern pre-training methods in astrophysics in \S\ref{sec:discussion}.

Applying $\tilde{x}_k=0$ (i.e., setting the original latents in the expression to zero) 
to equations learned with the original representation and redshift jointly produces the red curves on
Figure~\ref{fig:x0}. These curves miss the observed conditional mean much more than the \condz\ expression, which may indicate that the original latent variables are entangled with redshift.
The original representation does not produce the same decomposition into a redshift-only component and a latent-dependent component as the conditioned representation, suggesting that the original latents retain redshift-related information.

\subsection{Interpreting the learned equations: $a + bF(z)$ recovers the redshift dependence of the observed mass distribution}
\label{subsec:notevolution}

In \S\ref{subsec:interpretation}, $a + bF(z)$ (i.e., the redshift-only component of the learned equations) was shown to trace the redshift--conditional
mean of stellar mass empirically. This section asks why this relation likely appears. Setting $x_k = 0$ in
Equation~\ref{eq:canonical} and using the discovered function $F(z) = \ln(\beta_1 z)$ gives

\begin{equation}
  \label{eq:redshift_factor}
  \log_{10} \widehat{M}_\star = a + b \ln\!\left(\beta_1 z\right)
\end{equation}
which means that $\widehat{M}_\star$ is a power law. The $L=24$ expressions of seeds 43 and 44 contain a $1+\beta_1 z$ term inside the logarithm but given that
the fitted coefficient $\beta_1z \gg 1$, the addition of one is negligible and Equation~\ref{eq:redshift_factor}
holds (see Appendix~\ref{app:seeds} for the recovery of Equation ~\ref{eq:canonical} using these seeds). 
\begin{equation}
  \label{eq:power_proportionality}
  \widehat{M}_\star \propto z^{\,k}, \qquad k = b\ln 10 .
\end{equation}
Substituting the discovered $F(z) = \ln \beta_1z$ and converting to base-ten logarithm gives 
$$b\ln \beta_1z = b\ln 10 \,\log_{10} \beta_1z = k \log_{10} \beta_1z$$ 
with $k$ as
defined in Equation~\ref{eq:power_proportionality}. Equation~\ref{eq:canonical} forms the same
three-term shape as Equation~\ref{eq:z2}:
\begin{align}
\label{eq:mapping}
  \text{Equation ~\ref{eq:z2}:} \quad && \log_{10} M_\star \;& \approx \; 2\log_{10} z
    &&+\; \log_{10} F + \log_{10} \Upsilon &&+\; \mathrm{const}\\[2pt]
\text{Equation ~\ref{eq:canonical}:} \quad && \log_{10} \widehat{M}_\star \;&=\; k\log_{10} z
    &&+\; b\,G(z)\textstyle\sum_k w_k x_k &&+\; \big(a + k\log_{10} \beta_1\big) \nonumber 
\end{align}
The search recovers $k = 1.95$, $1.97$ and $1.98$ for the seeds at $L=24$ which is close to the analytically expected value of 
$k=2$ in Equation~\ref{eq:z2}. We thus have automatically recovered the form of the geometric redshift term that was suggested in Equation~\ref{eq:expected_model}. The exact recovery of $k=2$ may not occur because of the low redshift approximation used or any residual redshift information present in the conditional latents. In the next section, we interpret $G(z)$ using the convenient $A(z)$ function introduced in Equation~\ref{eq:s_def}.

\subsection{$A(z)$ reflects selection and scale}
\label{subsec:selection}
Discovering the geometric term from the data in \S\ref{subsec:notevolution} validates that conditioning and symbolic regression can automatically produce physically meaningful equations. It also highlights why conditioning is important -- alongside evidence in Figure~\ref{fig:x0} which shows that using the original latent variables with redshift does not accurately model the conditional mean -- because repressing redshift in the representations helps to deal with the problem of entanglement and reveal the form we expect (Equation ~\ref{eq:expected_model}). We now consider what the $A(z)$ term means, defined in Equation~\ref{eq:s_def}, and its role in predicting stellar mass, finding that it relates similarly to $a + bF(z)$, tracing elements of the geometry defined by the survey. 

\begin{figure}
    \centering
    \includegraphics[width=\linewidth]{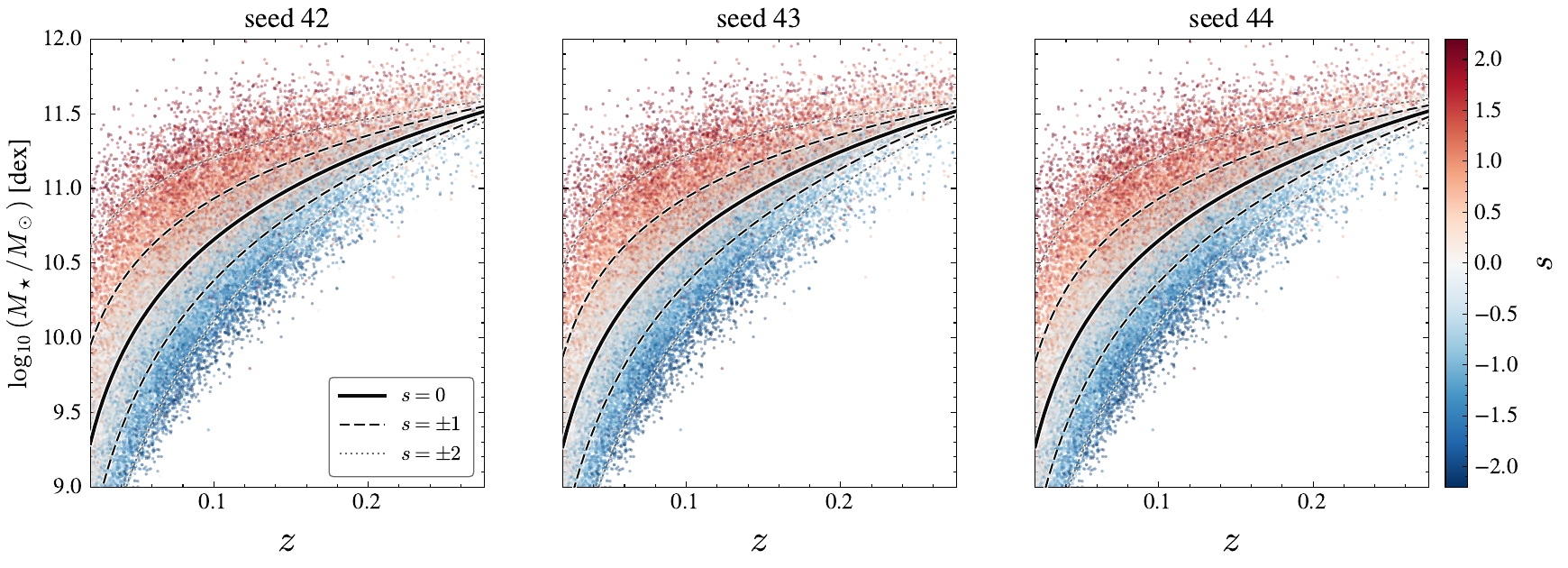}
    \caption{$a + bF(z)$ plotted with $s=0, \pm 1, \pm 2$ for each seed; we use the first-order approximation for seeds 43 and 44. The envelope traces the contraction of the observable mass range expected from the flux-limited sample. Each catalogue stellar mass is coloured by its value of $s$, as found in Equation~\ref{eq:canonical_simple}.}
    \label{fig:g_z}
\end{figure}

In Figure~\ref{fig:g_z}, we plot $a + bF(z) \pm A(z)$, which corresponds approximately to moving one unit of $s$ either side of the redshift-only prediction.

We interpret $A(z)$ as a characteristic scale for the spread of predicted masses about $a + bF(z)$. In Appendix~\ref{app:a_z_counts}, we count the fraction of test spectra whose predicted masses lie within $\pm A(z)$ and $\pm2A(z)$ of the redshift-only prediction $a+bF(z)$, obtained by setting $s=0$. Across the 
test sample, these fractions are close to the $68.3\%$ and $95.4\%$ expected for a normal distribution, supporting an approximately Gaussian interpretation of the scaled deviations.

The latent sum then acts to multiply this characteristic scale, like a $Z$-score, based on the encoded properties of the galaxies. We discuss a physical interpretation for $s$ in the next section.

For each seed in Figure~\ref{fig:g_z}, we can see that $A(z)$ shrinks at higher redshifts, consistent with the contraction of the observable mass range expected from the flux-limited selection of the sample. Not only does the redshift-only prediction increase at higher redshift, as seen in $a + bF(z)$, but also the range of predicted stellar masses decreases as the range of $\pm A(z)$ shrinks at higher redshifts because the range of observable galaxy masses contracts. To summarise, $A(z)$ is discovered from the data and it uncovers two relevant properties which make sense: it sets the scale for how much mass can change at a given redshift modulating the magnitude of $s$ and it traces properties of the Malmquist bias that defines the survey's sample of galaxies. In some sense, these are two sides of the same coin and are related to each other through the survey's construction of the observed sample.

\subsection{What can be said about $s$?}
\label{app:latents}
In the last section, we interpreted the role of $A(z)$. We now consider what $s$ suggests about the conditional representations -- as these are the constituents that make up $s$ -- and consequently, the physical properties of the galaxies it encodes. Starting with a direct interpretation using Equation~\ref{eq:canonical_simple}, $A(z)$ multiplies the latent sum, $s$. 
Rearranging Equation~\ref{eq:canonical_simple} gives

\begin{equation}
    \label{eq:z_score}
    s \;=\; \frac{\log_{10}\widehat{M}_\star - \left[a + bF(z)\right]}{A(z)}
\end{equation}
Thus, $s$ measures the displacement of the predicted logarithmic stellar mass from the redshift-only prediction in units of $A(z)$, analogous to a $Z$-score.
At a fixed redshift, larger values of $s$ correspond to larger predicted stellar masses. But what does $s$ actually encode from the galaxy's spectrum that gives it this property?

\begin{figure}
    \centering
    \includegraphics[width=\linewidth]{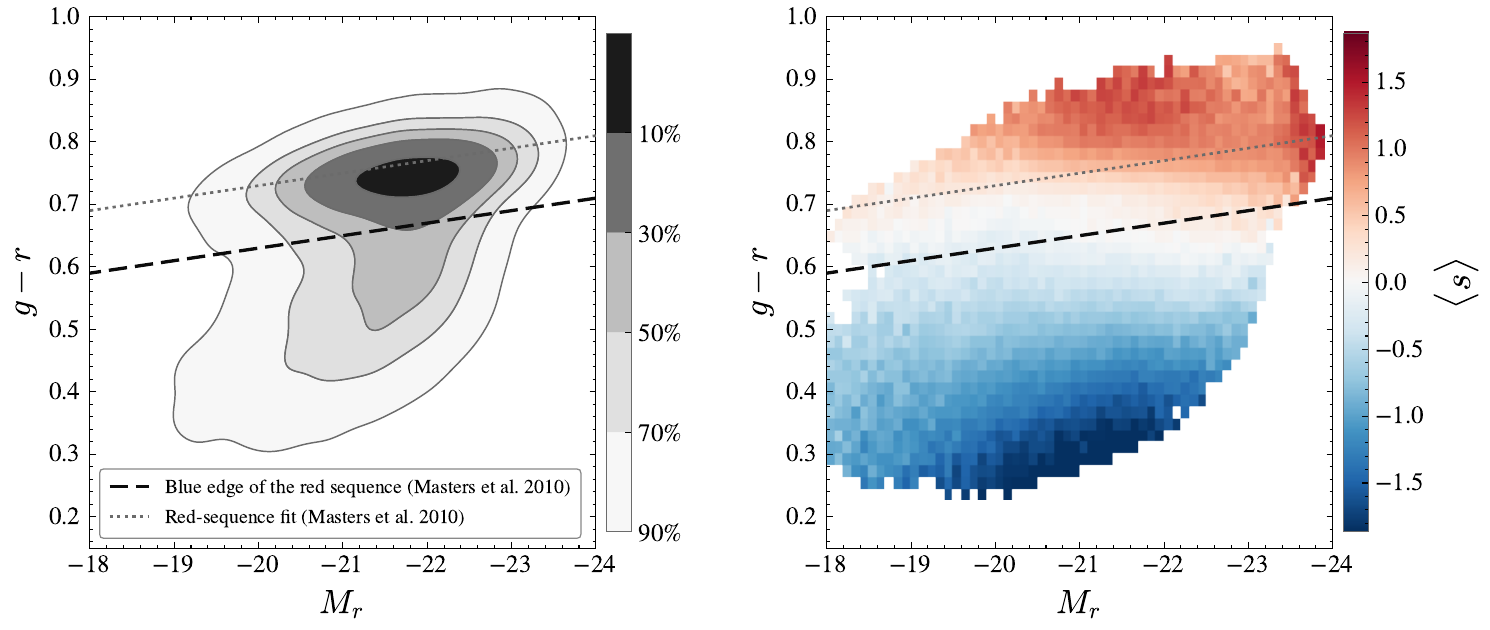}
    \caption{\textit{Left}: The colour-magnitude diagram (CMD) shaded by number density of galaxies using kernel density estimation \citep{scikit-learn}; the red-sequence fit and the blue edge of the red sequence from \cite{masters2010galaxy} are plotted on top. \textit{Right}: The CMD binned and coloured by the average value of $s$: we can observe a distinct separation between red galaxies and the blue cloud. $s$ uses the seed 42 values from the $L=24$ expression.} 
    \label{fig:cmd}
\end{figure}

We first notice that Equation~\ref{eq:canonical} does not use the whole latent space to define the direction of $s$: some of the weights, $w_k$, are zero and some are larger than others. We present the full table of normalised weights for $L=24$ in Appendix~\ref{app:weights}. This suggests that some individual latent dimensions are more related to stellar mass than others, and it suggests that the symbolic search is finding the directions most meaningful for stellar mass prediction. 

A particularly insightful diagnostic of a galaxy is where it falls on a colour-magnitude diagram (CMD). On the \textit{left} side of Figure~\ref{fig:cmd}, we plot the CMD for the SDSS sample along with classification boundaries from \cite{masters2010galaxy} who fit the red sequence and the blue edge of the red sequence which we overlay on the CMD presented in Figure~\ref{fig:cmd}. 
We use the absolute magnitudes for the $g$ and $r$ bands from the NYU Value-Added Galaxy Catalog \citep{Blanton_2005} which have been K-corrected.  We convert the catalogue absolute magnitudes from $h=1$ to $h=0.7$, adopting a flat cosmology with $\Omega_{\mathrm m}=0.3$ and using the Astropy distance moduli. 
On the \textit{right} side of Figure~\ref{fig:cmd} we plot a binned CMD and colour it by $s$. Large, positive values of $s$ align with the red sequence: the red sequence tends to have more massive galaxies with older stellar populations and lower specific star formation rates. Negative values of $s$ align much more with the blue cloud where generally younger galaxies with lower masses and higher star formation rates reside. This is what we expected from considering Equation~\ref{eq:canonical}: a larger value of $s$ indicates a larger mass. There is also an additional empirical justification for including the CMD here which relates to the stellar mass equation derived from theory in Equation ~\ref{eq:z2}. In \cite{Bell_2003}, the stellar mass-to-light ratio is estimated in terms of colour

\begin{equation}
    \log_{10}(\widehat{\Upsilon}) = a_\lambda + (b_\lambda \times colour).
\end{equation}
For the $g-r$ colour, $a_r=-0.306$, $b_r=1.097$, $a_g=-0.499$, and $b_g=1.519$.
As the analytical equation relies on $\log_{10}(\Upsilon)$, it is natural to find that the latent sum correlates with the colour axis in Figure~\ref{fig:cmd}. 

In this section we have shown that the redshift-conditioned representations can enable the discovery of more physically interpretable equations for stellar mass. The results suggest that the flux limit of the survey is driving much of the prediction of the stellar masses of the observed galaxies. In the next section, we condition on the flux of the galaxy, extending beyond the redshift conditioning used in this section, to examine whether flux is the underlying driver of this effect. 

\section{Conditioning on spectral normalisation}
\label{sec:norm_conditioning}
We observed in \S~\ref{subsec:inspect} that conditioning on redshift allowed symbolic regression to discover an interpretable predictive form. 
We note that over the redshift range considered in this work, $0.02 < z < 0.30$, we do not expect redshift evolution to play 
a significant role in explaining the stellar mass across the sample. The finding from \S\ref{sec:results}, that the flux-limit of the survey is influencing the stellar mass prediction exposed by conditioning, suggests that the 
conditioning on the flux may provide a more direct way of examining this proposed dependence. We now condition on the spectral normalisation --- a useful proxy for flux to be used in conditioning ---
which allows a natural follow-up question: do we discover similar equations when using flux as the conditioning variable rather than redshift? 
We use the normalisation factor from \cite{melchior_Spender} which is the median usable flux density over the rest-frame wavelength window 5300--5850\,\AA. This characterises the spectral flux-density scale, rather than an integrated or total galaxy flux.
We also include the normalisation factor in prediction, observing that it positively impacts the prediction performance. 
It is somewhat surprising that the normalisation remains predictable to any degree in the representation, as shown in Table~\ref{tab:norm_probes}, because each spectrum is normalised prior to encoding. 
This suggests that other factors, related to flux and redshift, are inducing a coupling to the normalisation or other flux-related properties.

\subsection{The effect of normalisation conditioning}
\label{subsec:effect_norm_conditioning}
\begin{figure}[htbp]
      \centering
      \includegraphics[width=0.88\linewidth,height=0.78\textheight,keepaspectratio]{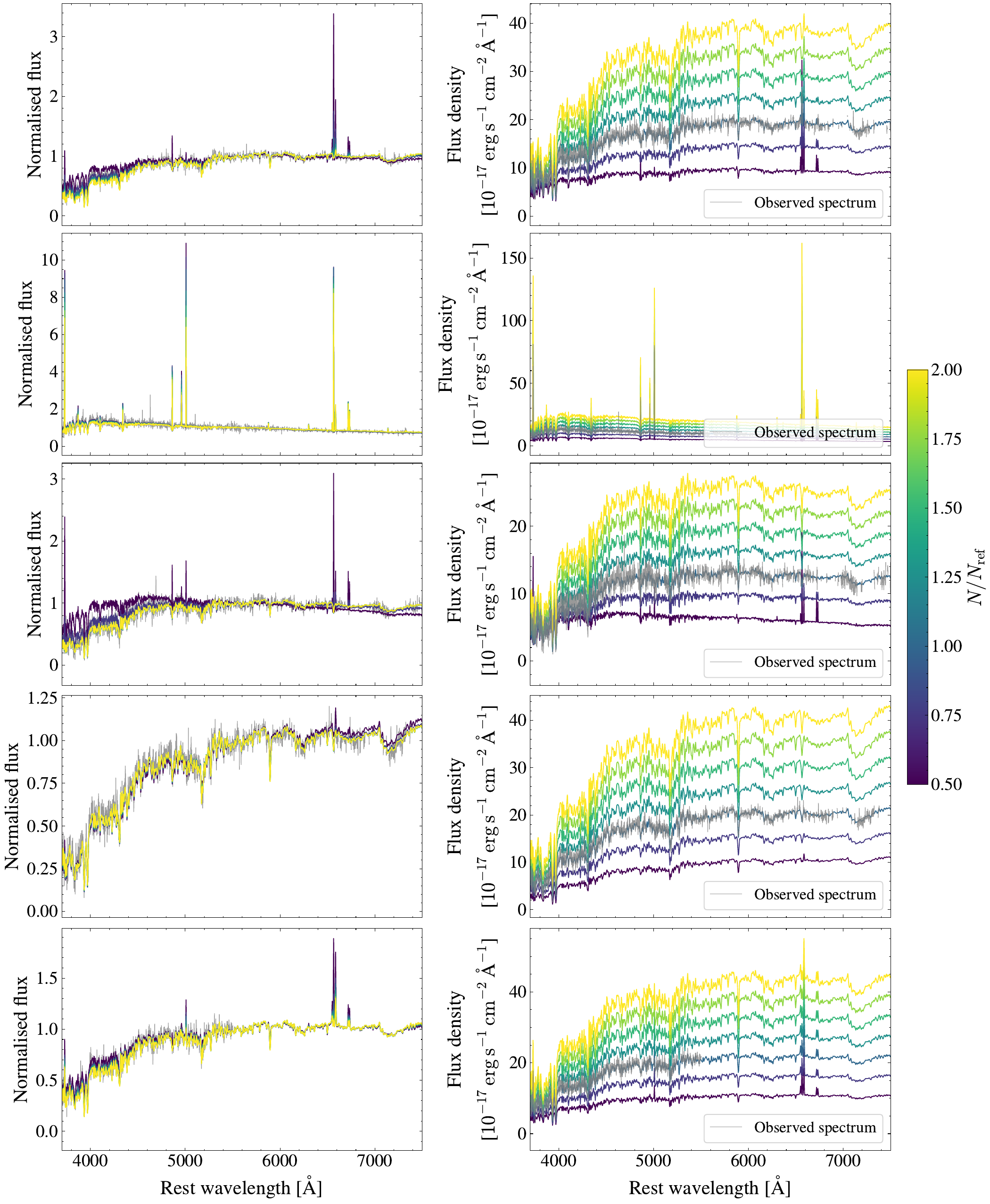}
      \caption{Five randomly selected test spectra (grey) and spectra generated by varying the normalisation supplied to the flow while holding each object's inferred conditional latent fixed. 
      The colour bar shows relative normalisation $N/N_{\rm ref}$, where $N_{\rm ref}$ is the object's measured normalisation; the curve at $N/N_{\rm ref}=1$ is the flow round-trip reconstruction at the observed normalisation. We use 100 midpoint steps for these generated examples. 
      \textit{Left}: direct decoder outputs in normalised flux units, without additional normalisation. \textit{Right}: the same decoder outputs multiplied by the requested normalisation. 
      The restored amplitude is obtained by multiplying each decoded `counterfactual' normalised spectrum by its requested normalisation factor. 
      The resemblance of spectral features provides a qualitative check that conditioning aligns successfully with what we would expect.
      }
      \label{fig:norm_sequence}
\end{figure}

In Figure~\ref{fig:norm_sequence}, we generate spectra using normalisation as a conditioning variable. 
For each object, we map its original latent representation through the inverse flow at its observed normalisation, $N_{\rm ref}$, to obtain a conditional latent. We hold this conditional latent fixed and vary the normalisation supplied to the forward flow, using relative factors $N/N_{\rm ref}\in\{0.50,0.75,1.00,1.25,1.50,1.75,2.00\}$. 
We decode the resulting `counterfactual' latents with the Spender decoder. 
For the left-hand panels of Figure~\ref{fig:norm_sequence}, we show the decoder output directly, in the normalised flux units used during training, without any additional normalisation. 
The right-hand panels multiply this decoder output by the requested normalisation to express it on the original flux scale. 
This is not a direct output from the decoder but it allows one to see that the underlying transformation of the `counterfactual' normalised spectrum is reasonable.
The $R^2$ metrics from the probes in Table~\ref{tab:norm_probes} provide quantitative evidence for reduced normalisation information in the conditional representations.

\begin{table}[htbp]
\centering\small
\begin{tabular}{lrrrr}
\toprule
Representation & Max $|r|$ & Max $|\rho|$ & Linear $R^2$ & MLP $R^2$ (range)\\
\midrule
Original & 0.493 & 0.483 & 0.333 & 0.503 (0.497--0.507)\\
Normalisation-conditioned & 0.067 & 0.068 & 0.014 & 0.025 (0.025--0.026)\\
$z$-conditioned & 0.392 & 0.396 & 0.451 & 0.530 (0.526--0.534)\\
\bottomrule
\end{tabular}
\caption{Prediction of $\log_{10}(N/N_0)$ from the ten latent coordinates without appended normalisation or redshift. Correlations are the largest absolute single-latent Pearson $r$ and Spearman $\rho$ on the test sample. Linear and MLP $R^2$ values are the mean values across seeds 42--44; parentheses are the MLP minimum and maximum across the seeds. MLP checkpoints are selected using validation loss and evaluated on the test set.}
\label{tab:norm_probes}
\end{table}

In Table~\ref{tab:norm_probes}, we show the quantitative effect of conditioning. In the conditional representation, the normalisation factor has been suppressed as evidenced by the lower 
correlations with normalisation and predictive power with linear and MLP probes. The results from the probe indicate that the recoverable normalisation information has been reduced in the conditional representation.
We note that the spectra are deliberately normalised prior to encoding with a neural network which is a standard pre-processing technique used to stabilise network training. So it is not expected nor obvious that the original representation from the encoder would hold any flux information. 
This is potentially similar to how the Spender architecture is designed to reduce redshift dependence in the latent variables but 
some redshift correlations are still observed in the latent variables. We suggest that other galaxy properties that are present in the sampled spectra 
can induce couplings with the normalisation factor mimicking a parameter dependence. Conditioning allows us to control and highlight these unexpected dependencies. 
In the next section, we use the normalisation-conditioned representations to predict the stellar mass using symbolic regression, in the same way that we used redshift in \S~\ref{sec:results}.

\subsection{Discovered equations from symbolic regression using normalisation-conditioned representations}
\begin{figure}[htbp]
      \centering
      \includegraphics[width=0.90\linewidth]{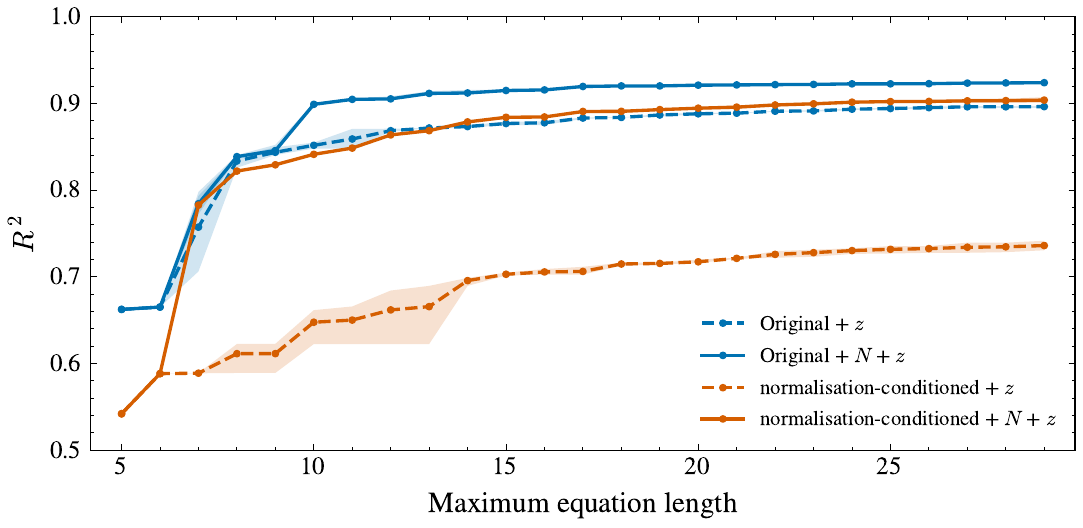}
      \caption{Test $R^2$ against maximum equation length for original and normalisation-conditioned latents, with and without normalisation ($N$) supplied explicitly to symbolic regression search. 
      All four comparisons include redshift as an input variable in the symbolic search. 
      Curves show the mean across seeds 42--44 within each length budget and shaded regions span the minimum and maximum test $R^2$.}
      \label{fig:norm_frontier}
\end{figure}

In Figure~\ref{fig:norm_frontier}, we present the frontier of discovered equations from symbolic regression. We note that the inclusion of the normalisation coefficient in fitting provides better performance than when it is not included as in Figure~\ref{fig:frontier}.
In Table~\ref{tab:norm_ablation}, we summarise how the normalisation factor improves prediction performance alongside redshift and the latent variables used in the symbolic regression.
For the original representations, including normalisation improves the prediction performance. We also see this for the normalisation-conditioned latents 
where the relative improvement in performance is larger which is natural as they have been conditioned on normalisation.
\begin{table}[htbp]
\centering\small
\begin{tabular}{lrrrr}
\toprule
Representation & $L$ & $R^2$ without $N$ & $R^2$ with $N$ & $\Delta R^2$\\
\midrule
Original & 15 & 0.877 & 0.915 & +0.038\\
Original & 29 & 0.896 & 0.924 & +0.028\\
Normalisation-conditioned & 15 & 0.703 & 0.884 & +0.181\\
Normalisation-conditioned & 29 & 0.736 & 0.904 & +0.168\\
\bottomrule
\end{tabular}
\caption{Mean test $R^2$ across seeds 42--44 for total-mass prediction, with and without the normalisation included. Every fit includes redshift as an input variable. Equations are selected by validation performance within maximum length $L$.}
\label{tab:norm_ablation}
\end{table}

We present some of the discovered conditional equations below. The $L=12$ and $L=15$ expressions displayed are validation-selected equations from seed 42. Their quoted test $R^2$ values refer to these individual equations. We denote standardised normalisation-conditioned latent coordinates by $x_i$. 
We define $m=\log_{10}(M_{\star,\mathrm{tot}}/M_\odot)$ and $\ell=\log_{10}(N/N_0)$ 
and undo the standardisation applied to the normalisation for display in these equations. Here $N_0=10^{-17}\,\mathrm{erg\,s^{-1}\,cm^{-2}}\,\text{\AA}^{-1}$. For $L=12$, we find the following expression

\begin{equation}
\widehat m=0.05076+1.07555\ell+0.88613\ln(1+380687.16z)-0.08899x_6+0.09542x_9,
\label{eq:norm_L12}
\end{equation}

which resembles the form we expect in physical equations, for example Equation~\ref{eq:z2}; 
this equation has test $R^2=0.864$. At equation length $L=15$ we find a similar equation with $R^2=0.884$,

\begin{equation}
\begin{aligned}
\widehat m={}&0.76488+0.28939\exp(0.99433\ell)
      +0.92792\ln(1+151781.69z)\\
      &-0.06781x_5-0.09666x_6+0.08966x_9,
\end{aligned}
\label{eq:norm_L15}
\end{equation}
which differs primarily in its exponential dependence on $\ell$, rather than a linear dependence.
We also see the linear addition of the latents along with the natural logarithmic function of redshift, 
similar to \S\ref{subsec:inspect}. For the three seeds, we see the following general form presented in Equation~\ref{eq:norm_family} and we present the associated values in this general equation in Table~\ref{tab:norm_family_values}:
\begin{equation}
\widehat m=C+A\exp(b\ell)+D\ln(1+kz)+a_5x_5+a_6x_6+a_9x_9.
\label{eq:norm_family}
\end{equation}
\begin{table}[htbp]
\centering\small
\begin{tabular}{lrrr}
\toprule
 & Seed 42 & Seed 43 & Seed 44\\
\midrule
$C$ & 0.76488 & 0.79323 & 0.84069\\
$A$ & 0.28939 & 0.29078 & 0.28904\\
$b$ & 0.99433 & 0.98805 & 0.98873\\
$D$ & 0.92792 & 0.92550 & 0.92071\\
$k$ & 151781.69 & 151271.86 & 152053.89\\
$a_5$ & -0.06781 & -0.06835 & -0.06387\\
$a_6$ & -0.09666 & -0.09038 & -0.09160\\
$a_9$ & 0.08966 & 0.09428 & 0.08914\\
Test $R^2$ & 0.88428 & 0.88416 & 0.88399\\
\bottomrule
\end{tabular}
\caption{Rounded coefficients of Equation~\ref{eq:norm_family} for the three normalisation-conditioned fits selected at maximum length $L=15$.}
\label{tab:norm_family_values}
\end{table}

We note that over the redshift range of the sample $kz >> 1$, so $D\ln(1+kz) \approx D\ln{z} + D\ln{k}$ and so $D\ln{k}$ is a constant that can be absorbed into $C$. The expressions separate the contributions of normalisation, redshift and the latent variables which allows for a clearer interpretation of the learned equations; this is a clean result produced by the conditioning process. The $L=12$ equation is linear in log-normalisation, \(\ell=\log_{10}(N/N_0)\), with a coefficient close to one. 
The $L=15$ equation retains additive separation but introduces an exponential dependence on the log-normalisation. 
We contrast this equation with the original-latent expression at $L=14$ which has the following form for seed 42
\begin{equation}
\widehat m={}
7.97226+(0.45886+0.08914h_9)\exp(0.67196\ell)
      +1.00843\ln(1+39.93480z-0.22043h_4),
\label{eq:original_comparator}
\end{equation}
where $h_i$ denotes a standardised original latent coordinate. We note the similarities to the results of \S~\ref{sec:results} 
where the entanglement of factors hampered the overall interpretability of the discovered equations but the test $R^2=0.916$ remains higher than that obtained with the conditioned
representations. 
In Appendix~\ref{app:fibre_control}, we show a counterexample to this where the original latents produce a 
compact and interpretable equation and conditioning does not improve the simplicity of the selected equations. 
In the following section, we examine the physical correspondence of the learned latent 
sum to the colour-magnitude diagram.

\subsection{Interpreting the discovered additive latent term}
\begin{figure}[htbp]
      \centering
      \includegraphics[width=\linewidth]{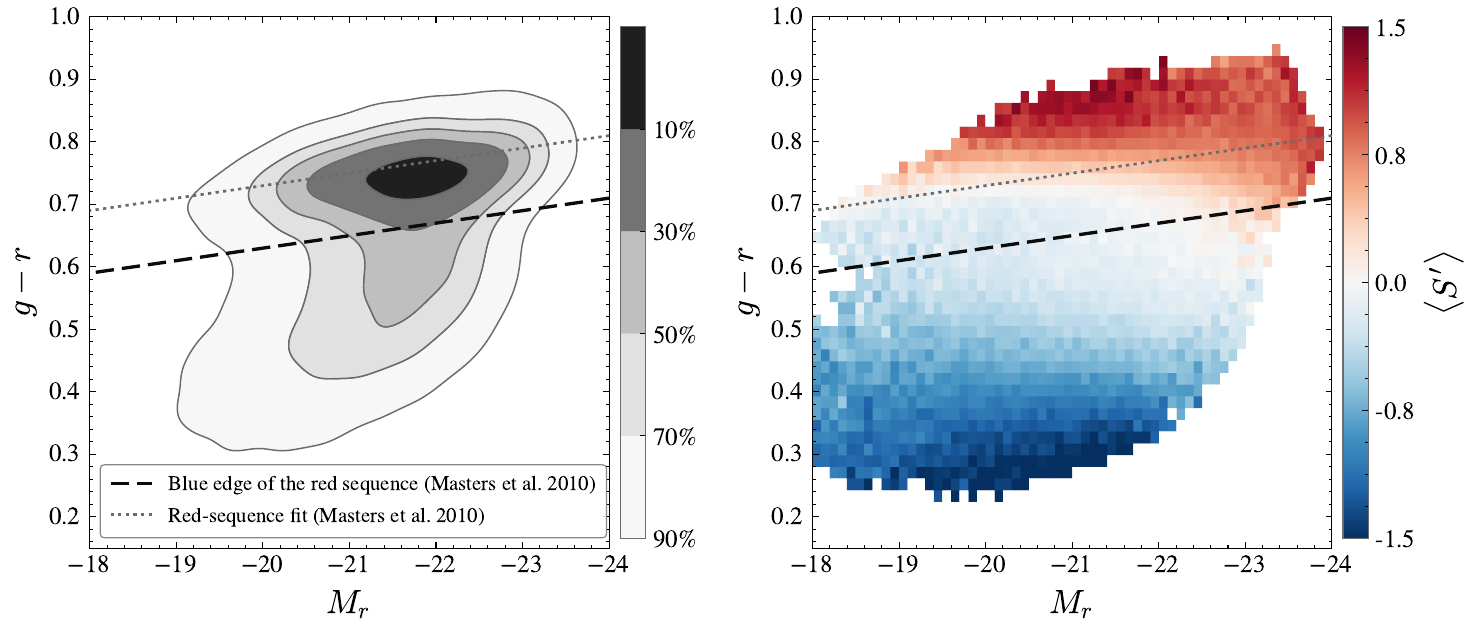}
      \caption{Colour--magnitude diagram for all matched spectra with valid photometry across the training, validation and test splits. 
      Left: filled grey kernel density estimate for 60,000 of these galaxies with contours enclosing 10, 30, 50, 70 and 90\% of the estimated probability mass.
      Right: mean normalised latent score $S'$ from the seed 42 normalisation-conditioned expression of $L=15$.
      Dashed and dotted lines show the blue edge and ridge of the red sequence from \cite{masters2010galaxy}. The panels use catalogue $g-r$ colours and the same magnitude convention as Figure~\ref{fig:cmd}.}
      \label{fig:norm_cmd}
\end{figure}

We denote the raw latent contribution in Equation~\ref{eq:norm_L15} by $S$. We normalise its coefficient vector $\mathbf a=(a_5,a_6,a_9)$ to unit length and define the score $S'$ plotted in Figure~\ref{fig:norm_cmd} as
\begin{equation}
      \label{eq:norm_latent_score}
      S=\sum_{k\in\{5,6,9\}}a_k x_k,
      \qquad \hat{\mathbf a}=\frac{\mathbf a}{\|\mathbf a\|_2},
      \qquad S'=\sum_{k\in\{5,6,9\}}\hat a_k x_k.
\end{equation}
This follows the unit-normalisation convention used for the redshift-conditioned score. As in Figure~\ref{fig:cmd}, redder galaxies tend to have larger values of $S'$ than bluer galaxies.
At fixed normalisation and redshift, increasing $S'$ increases the predicted logarithmic stellar mass.
The broad agreement in findings from \S\ref{sec:results} suggests that conditioning on the normalisation, a proxy for flux, can produce similar predictive structures as conditioning on redshift.

\section{Discussion}
\label{sec:discussion}
By conditioning the spectra representations and applying symbolic regression, we have shown how we can successfully recover an approximation to the expected equation for the stellar mass (Equation~\ref{eq:expected_model}) automatically. This could have two potential use cases. If we have an expectation for what the underlying form of the expression should be (e.g., from expressions that exist in the literature), then conditioning and searching for a symbolic equation could help us isolate what latent factors or parts of a representation actually help in prediction, controlling for known or nuisance factors prior to fitting. This provides a way of interpreting latent variables mathematically in the context of observables. If the underlying form is not known, then this method offers the possibility of discovering equations automatically. Conditioning on different sets of observables and controlling their influence on the latent terms could help make these equations easier to understand by isolating known from unknown factors in the learned equation. 

In the analysis of \S\ref{subsec:inspect} and \S\ref{subsec:selection}, we have shown that stellar mass predictions rely on a redshift term that is consistent with the selection of a flux-limited survey, closely related to Malmquist bias, rather than solely to properties intrinsic to the galaxy population. In the SDSS spectroscopic sample we consider, survey constraints mean that the observed galaxy population is biased; when considering luminosity-related properties this manifests as a Malmquist bias in the SDSS sample.
Of course, astronomers are well aware of selection effects such as Malmquist bias.
However, we note that exploring the impacts of selection biases on representations in astronomy is a relatively underexplored but emerging area of research.

Some works have stated the importance of considering selection biases when pre-training models in astronomy \citep{parker2026aion} but modern pre-training methods face a fundamental tension with simply making a selection cut to deal with potential biases:
as more data can maximise the downstream performance of deep learning models, making cuts to the training data can have potential negative impacts on training. In an era where scaling is becoming increasingly important for the development of new and larger models in astrophysics \citep{smith2024astropt, pan2024scaling, parker2026aion}, this is a potential tension for existing pre-training methodologies. More work is required to quantify how selection cuts in pre-training affect the performance of models for downstream inference, the underlying physical significance of their representations and robustness in transfer learning. The conditional representations presented in this work may be one way of addressing selection biases in representations across surveys.

\section{Conclusion}
\label{sec:conclusion}
In this work, we have presented an application of the conditional latent variables developed by \cite{2025dontcrepresentationsscientific}
to symbolic regression. Using stellar mass as a motivating example of a downstream parameter,
this work has demonstrated that we can recover equations expected from theoretical and modelling considerations automatically using symbolic regression with conditional latent variables of galaxy spectra. 

We show that this equation captures selection-induced structure in the observed galaxy population arising from the flux-limited nature of the survey, closely related to Malmquist bias. We also explore
the potential implications for training self-supervised models in astronomy. We have shown that
applying symbolic regression to conditional representations can help produce interpretable equations that highlight what the conditional representation means in prediction: we suggest that this may provide a pathway for greater physical insight for parameter prediction using self-supervised representations. For galaxy spectra, this may include star formation rates and dust attenuation which may allow for a clearer interpretation of what latent variables encode about these fundamental properties of galaxies. By conditioning on other factors, we may examine how they may influence prediction. Conditioning on known observables could help identify the additional predictive information retained in the representation. We note that because the framework in this paper is general, this may be applied to other aspects of astrophysics for guided and data-driven equation discovery, especially to new surveys including \textit{Euclid} \citep{euclid2025euclid}.

\begin{acknowledgments}
BR and CJL are supported by Breakthrough Listen and acknowledge the Advanced Research Computing (ARC) at the University of Oxford.
DJB is supported by Christ Church, Oxford and acknowledges that support was provided by Schmidt Sciences, LLC.

BR would like to acknowledge a valuable conversation he had with Harry Desmond related to the symbolic regression aspect of this work.

Funding for the SDSS and SDSS-II has been provided by the Alfred P. Sloan Foundation, the Participating Institutions, the National Science Foundation, the U.S. Department of Energy, the National Aeronautics and Space Administration, the Japanese Monbukagakusho, the Max Planck Society, and the Higher Education Funding Council for England. The SDSS Web Site is \url{http://www.sdss.org/}.

The SDSS is managed by the Astrophysical Research Consortium for the Participating Institutions. The Participating Institutions are the American Museum of Natural History, Astrophysical Institute Potsdam, University of Basel, University of Cambridge, Case Western Reserve University, University of Chicago, Drexel University, Fermilab, the Institute for Advanced Study, the Japan Participation Group, Johns Hopkins University, the Joint Institute for Nuclear Astrophysics, the Kavli Institute for Particle Astrophysics and Cosmology, the Korean Scientist Group, the Chinese Academy of Sciences (LAMOST), Los Alamos National Laboratory, the Max-Planck-Institute for Astronomy (MPIA), the Max-Planck-Institute for Astrophysics (MPA), New Mexico State University, Ohio State University, University of Pittsburgh, University of Portsmouth, Princeton University, the United States Naval Observatory, and the University of Washington.
\end{acknowledgments}

\software{%
  astroML \citep{astroML},
  Astropy \citep{astropy:2022},
  Operon \citep{Burlacu:2020:GECCOcomp},
  scikit-learn \citep{scikit-learn},
  SciPy \citep{2020SciPy-NMeth},
  Spender \citep{melchior_Spender},
  SymPy \citep{10.7717/peerj-cs.103}%
}

\appendix
\section{Symbolic regression}
\subsection{Seed-by-seed Pareto Front}
\begin{figure}[H]
    \centering
    \includegraphics[width=\linewidth]{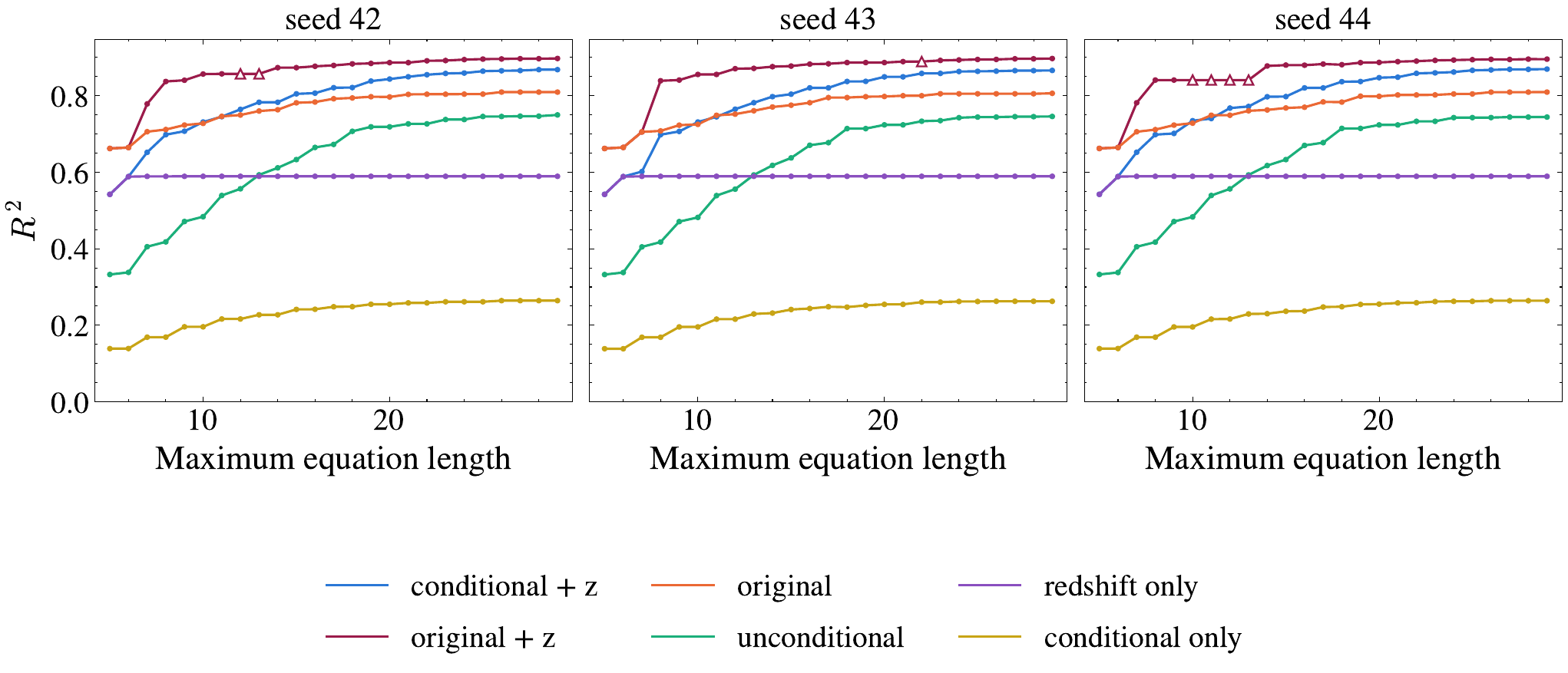}
    \caption{The Pareto fronts for each variable type, like in Figure~\ref{fig:frontier}, split into panels for each seed. We use an open triangle to denote any length for which any of the seeds falls back to the $R^2$ of a lower length because it contains nonfinite predictions on the test set.}
    \label{fig:performance_by_seed}
\end{figure}

In Figure~\ref{fig:performance_by_seed}, we show the Pareto fronts for each seed used to construct Figure~\ref{fig:frontier}. Plotting the results separately for each seed shows that independent runs produce broadly similar results.

\clearpage

\subsection{The complete \condz\ front}
\label{app:full-front}

Every expression for the three flux-limited \condz\ Pareto fronts is presented in full in Tables~\ref{tab:equations_seed42}--\ref{tab:equations_seed44},
for seeds 42, 43 and 44, respectively.

{\small
\renewcommand{\arraystretch}{1.2}
\subsubsection*{Seed 42}

\setlength{\LTcapwidth}{\linewidth}

\begin{longtable}{@{}r@{\ \ \ }l@{\ \ \ }l@{}}
\caption{Discovered expressions and test-set $R^2$ values for the \protect\condz{} search with seed 42.}
\label{tab:equations_seed42}\\
\toprule
$L$ & Test $R^2$ & expression \\
\midrule
\endhead
$5$ & $0.542$ & \adjustbox{max width=0.80\linewidth}{$\displaystyle 8.371 z + 9.703$} \\
$6$ & $0.589$ & \adjustbox{max width=0.80\linewidth}{$\displaystyle 0.8488 \ln{\left(358400.0 z + 1 \right)} + 1.75$} \\
$7$ & $0.652$ & \adjustbox{max width=0.80\linewidth}{$\displaystyle 0.2018 x_{9} + 8.074 z + 9.738$} \\
$8$ & $0.698$ & \adjustbox{max width=0.80\linewidth}{$\displaystyle 0.1899 x_{9} + 0.8325 \ln{\left(360900.0 z + 1 \right)} + 1.916$} \\
$9$ & $0.707$ & \adjustbox{max width=0.80\linewidth}{$\displaystyle 2.747 \ln{\left(0.2083 x_{9} + \ln{\left(57.03 z + 1 \right)} + 1 \right)} + 7.748$} \\
$10$ & $0.731$ & \adjustbox{max width=0.80\linewidth}{$\displaystyle - 0.09862 x_{6} + 0.1911 x_{9} + 0.8374 \ln{\left(358400.0 z + 1 \right)} + 1.871$} \\
$11$ & $0.745$ & \adjustbox{max width=0.80\linewidth}{$\displaystyle 2.786 \ln{\left(- 0.1178 x_{6} + 0.1959 x_{9} + \ln{\left(57.03 z + 1 \right)} + 1 \right)} + 7.707$} \\
$12$ & $0.764$ & \adjustbox{max width=0.80\linewidth}{$\displaystyle 0.09434 x_{3} - 0.09961 x_{6} + 0.193 x_{9} + 0.8458 \ln{\left(357700.0 z + 1 \right)} + 1.784$} \\
$13$ & $0.783$ & \adjustbox{max width=0.80\linewidth}{$\displaystyle 2.816 \ln{\left(0.1087 x_{3} - 0.1178 x_{6} + 0.1959 x_{9} + \ln{\left(57.03 z + 1 \right)} + 1 \right)} + 7.678$} \\
$15$ & $0.805$ & \adjustbox{max width=0.80\linewidth}{$\displaystyle 2.806 \ln{\left(0.08499 x_{1} + 0.1087 x_{3} - 0.1245 x_{6} + 0.1959 x_{9} + \ln{\left(57.03 z + 1 \right)} + 1 \right)} + 7.691$} \\
$16$ & $0.807$ & \adjustbox{max width=0.80\linewidth}{$\displaystyle 5.513 \ln{\left(\ln{\left(0.08499 x_{1} + 0.1109 x_{3} - 0.1245 x_{6} + 0.1959 x_{9} + \ln{\left(57.37 z + 1 \right)} + 1 \right)} + 1 \right)} + 6.699$} \\
$17$ & $0.821$ & \adjustbox{max width=0.80\linewidth}{$\displaystyle 0.843 \left(- 0.08499 x_{1} - 0.123 x_{3} + 0.1245 x_{6} - 0.1949 x_{9}\right) \ln{\left(3.294 \left|{z}\right| \right)} + 0.843 \ln{\left(492200.0 \left|{z}\right| \right)} + 1.55$} \\
$18$ & $0.821$ & \adjustbox{max width=0.80\linewidth}{$\displaystyle 1.0 \left(- 0.06814 x_{1} - 0.09629 x_{3} + 0.0981 x_{6} - 0.1613 x_{9} + 0.8438\right) \ln{\left(3.141 \left|{z}\right| \right)} + 11.63$} \\
$19$ & $0.838$ & \adjustbox{max width=0.80\linewidth}{$\displaystyle 0.8519 \left(- 0.0861 x_{1} - 0.1027 x_{3} + 0.06383 x_{5} + 0.1107 x_{6} - 0.1872 x_{9}\right) \ln{\left(3.132 \left|{z}\right| \right)} + 0.8519 \ln{\left(428400.0 \left|{z}\right| \right)} + 1.572$} \\
$20$ & $0.844$ & \adjustbox{max width=0.80\linewidth}{$\displaystyle 0.7781 \left(- 0.06859 x_{1} - 0.08952 x_{3} + 0.05453 x_{5} + 0.09789 x_{6} - 0.1514 x_{9} + e^{- 0.0436 x_{10}}\right) \ln{\left(\left|{\ln{\left(1 - 2.142 z \right)}}\right| \right)} + 11.75$} \\
$21$ & $0.850$ & \adjustbox{max width=0.80\linewidth}{$\displaystyle 0.8616 \left(- 0.073 x_{1} - 0.1027 x_{3} + 0.06383 x_{5} + 0.1107 x_{6} - 0.05205 x_{7} - 0.1612 x_{9}\right) \ln{\left(2.888 \left|{z}\right| \right)} + 0.8616 \ln{\left(358300.0 z + 1 \right)} + 1.621$} \\
$22$ & $0.855$ & \adjustbox{max width=0.80\linewidth}{$\displaystyle 0.779 \left(- 0.06799 x_{1} - 0.08952 x_{3} + 0.05453 x_{5} + 0.09789 x_{6} - 0.05067 x_{7} - 0.1499 x_{9} + e^{- 0.0436 x_{10}}\right) \ln{\left(\left|{\ln{\left(1 - 2.142 z \right)}}\right| \right)} + 11.75$} \\
$23$ & $0.858$ & \adjustbox{max width=0.80\linewidth}{$\displaystyle - 0.8666 \left(0.07274 x_{1} + 0.04486 x_{10} + 0.1009 x_{3} - 0.06196 x_{5} - 0.1089 x_{6} + 0.05394 x_{7} + 0.1559 x_{9}\right) \ln{\left(2.888 \left|{z}\right| \right)} + 0.8666 \ln{\left(358400.0 z + 1 \right)} + 1.57$} \\
$24$ & $0.859$ & \adjustbox{max width=0.80\linewidth}{$\displaystyle 1.0 \left(- 0.06994 x_{1} - 0.04387 x_{10} - 0.09494 x_{3} + 0.05747 x_{5} + 0.1029 x_{6} - 0.05205 x_{7} - 0.1544 x_{9} + 0.8485\right) \ln{\left(3.142 \left|{z}\right| \right)} + 11.64$} \\
$25$ & $0.864$ & \adjustbox{max width=0.80\linewidth}{$\displaystyle 0.8411 \left(- 0.0861 x_{1} - 0.04576 x_{10} - 0.0988 x_{3} + 0.03983 x_{4} + 0.05976 x_{5} + 0.1142 x_{6} - 0.06187 x_{7} - 0.1872 x_{9}\right) \ln{\left(3.013 \left|{z}\right| \right)} + 0.8411 \ln{\left(358400.0 z + 1 \right)} + 1.837$} \\
$26$ & $0.865$ & \adjustbox{max width=0.80\linewidth}{$\displaystyle 1.0 \left(- 0.07298 x_{1} - 0.04509 x_{10} - 0.09677 x_{3} + 0.03436 x_{4} + 0.05936 x_{5} + 0.1047 x_{6} - 0.05331 x_{7} - 0.1606 x_{9} + 0.8437\right) \ln{\left(3.259 \left|{z}\right| \right)} + 11.6$} \\
$27$ & $0.866$ & \adjustbox{max width=0.80\linewidth}{$\displaystyle 1.003 \left(0.2343 x_{1} + 0.1453 x_{10} + 0.3101 x_{3} - 0.111 x_{4} - 0.1892 x_{5} - 0.3357 x_{6} + 0.1698 x_{7} + 0.5135 x_{9} + 0.4885\right) e^{- 10.64 z} + 1.003 \ln{\left(425600.0 \left|{z}\right| \right)} - 0.2033$} \\
$28$ & $0.868$ & \adjustbox{max width=0.80\linewidth}{$\displaystyle - 0.05637 x_{10} + 0.8431 \left({1.517}^{0.302 x_{6}} - 0.0861 x_{1} - 0.1082 x_{10} - 0.1142 x_{3} + 0.03983 x_{4} + 0.07088 x_{5} - 0.06187 x_{7} - 0.1872 x_{9}\right) \ln{\left(3.294 \left|{z}\right| \right)} + 11.6$} \\
\bottomrule
\end{longtable}

\newpage
\subsubsection*{Seed 43}
\begin{longtable}{@{}r@{\ \ \ }l@{\ \ \ }l@{}}
\caption{Discovered expressions and test-set $R^2$ values for the \protect\condz{} search with seed 43.}
\label{tab:equations_seed43}\\
\toprule
$L$ & Test $R^2$ & expression \\
\midrule
\endhead
$5$ & $0.542$ & \adjustbox{max width=0.80\linewidth}{$\displaystyle 8.434 z + 9.701$} \\
$6$ & $0.589$ & \adjustbox{max width=0.80\linewidth}{$\displaystyle 0.8544 \ln{\left(427000.0 z + 1 \right)} + 1.545$} \\
$7$ & $0.602$ & \adjustbox{max width=0.80\linewidth}{$\displaystyle 0.06534 x_{9} + 8.733 z + 9.668$} \\
$8$ & $0.698$ & \adjustbox{max width=0.80\linewidth}{$\displaystyle 0.194 x_{9} + 0.8379 \ln{\left(363600.0 z + 1 \right)} + 1.852$} \\
$9$ & $0.707$ & \adjustbox{max width=0.80\linewidth}{$\displaystyle 2.809 \ln{\left(0.2141 x_{9} + \ln{\left(63.59 z + 1 \right)} + 1 \right)} + 7.591$} \\
$10$ & $0.731$ & \adjustbox{max width=0.80\linewidth}{$\displaystyle - 0.1135 x_{6} + 0.1945 x_{9} + 0.8402 \ln{\left(427000.0 z + 1 \right)} + 1.695$} \\
$11$ & $0.745$ & \adjustbox{max width=0.80\linewidth}{$\displaystyle 2.827 \ln{\left(- 0.1173 x_{6} + 0.2141 x_{9} + \ln{\left(64.2 z + 1 \right)} + 1 \right)} + 7.569$} \\
$12$ & $0.765$ & \adjustbox{max width=0.80\linewidth}{$\displaystyle 0.1007 x_{3} - 0.1153 x_{6} + 0.1913 x_{9} + 0.8531 \ln{\left(329700.0 z + 1 \right)} + 1.778$} \\
$13$ & $0.782$ & \adjustbox{max width=0.80\linewidth}{$\displaystyle 2.903 \ln{\left(0.1181 x_{3} - 0.1173 x_{6} + 0.1902 x_{9} + \ln{\left(63.67 z + 1 \right)} + 1 \right)} + 7.493$} \\
$14$ & $0.798$ & \adjustbox{max width=0.80\linewidth}{$\displaystyle 0.8603 \left(3.305 z\right)^{- 0.0116 x_{3} + 0.01121 x_{6} - 0.01866 x_{9}} \ln{\left(513200.0 z + 1 \right)} + 1.321$} \\
$15$ & $0.804$ & \adjustbox{max width=0.80\linewidth}{$\displaystyle 2.902 \ln{\left(0.08277 x_{1} + 0.1146 x_{3} - 0.1163 x_{6} + 0.1902 x_{9} + \ln{\left(63.67 z + 1 \right)} + 1 \right)} + 7.496$} \\
$16$ & $0.821$ & \adjustbox{max width=0.80\linewidth}{$\displaystyle 0.8628 \left(3.36 z\right)^{- 0.008017 x_{1} - 0.01206 x_{3} + 0.01154 x_{6} - 0.01874 x_{9}} \ln{\left(427000.0 z + 1 \right)} + 1.453$} \\
$17$ & $0.820$ & \adjustbox{max width=0.80\linewidth}{$\displaystyle 11.59 \left(3.547 z\right)^{- 0.007509 x_{1} - 0.0107 x_{3} + 0.0102 x_{6} - 0.01688 x_{9} + 0.08205} - 0.006639$} \\
$18$ & $0.837$ & \adjustbox{max width=0.80\linewidth}{$\displaystyle 0.8696 \left(3.292 z\right)^{- 0.007983 x_{1} - 0.0116 x_{3} + 0.006521 x_{5} + 0.01121 x_{6} - 0.01783 x_{9}} \ln{\left(426700.0 \left|{z}\right| \right)} + 1.38$} \\
$19$ & $0.838$ & \adjustbox{max width=0.80\linewidth}{$\displaystyle 9.744 \ln{\left(\left(3.228 z\right)^{- 0.007983 x_{1} - 0.0116 x_{3} + 0.006521 x_{5} + 0.01121 x_{6} - 0.01783 x_{9}} \ln{\left(377000.0 z + 1 \right)} + 1 \right)} - 13.17$} \\
$20$ & $0.849$ & \adjustbox{max width=0.80\linewidth}{$\displaystyle 0.8694 \left(3.348 z\right)^{- 0.008243 x_{1} - 0.01151 x_{3} + 0.006798 x_{5} + 0.01125 x_{6} - 0.005358 x_{7} - 0.01783 x_{9}} \ln{\left(427000.0 z + 1 \right)} + 1.381$} \\
$22$ & $0.858$ & \adjustbox{max width=0.80\linewidth}{$\displaystyle 0.8626 \left(3.36 z\right)^{- 0.00849 x_{1} - 0.004425 x_{10} - 0.01191 x_{3} + 0.006798 x_{5} + 0.01176 x_{6} - 0.005485 x_{7} - 0.01874 x_{9}} \ln{\left(378900.0 z + 1 \right)} + 1.557$} \\
$23$ & $0.858$ & \adjustbox{max width=0.80\linewidth}{$\displaystyle 9.702 \ln{\left(\left(3.305 z\right)^{- 0.008334 x_{1} - 0.004425 x_{10} - 0.01177 x_{3} + 0.006798 x_{5} + 0.01176 x_{6} - 0.005451 x_{7} - 0.01783 x_{9}} \ln{\left(377000.0 z + 1 \right)} + 1 \right)} - 13.06$} \\
$24$ & $0.863$ & \adjustbox{max width=0.80\linewidth}{$\displaystyle 0.8575 \left(3.305 z\right)^{- 0.008334 x_{1} - 0.004425 x_{10} - 0.01191 x_{3} + 0.003862 x_{4} + 0.006798 x_{5} + 0.01176 x_{6} - 0.005451 x_{7} - 0.01783 x_{9}} \ln{\left(513200.0 z + 1 \right)} + 1.351$} \\
$25$ & $0.864$ & \adjustbox{max width=0.80\linewidth}{$\displaystyle 43.07 z \left(3.728 z\right)^{- 0.007898 x_{1} - 0.004394 x_{10} - 0.01093 x_{3} + 0.003844 x_{4} + 0.006213 x_{5} + 0.0108 x_{6} - 0.0052 x_{7} - 0.01727 x_{9} - 0.918} - 0.01161$} \\
$26$ & $0.864$ & \adjustbox{max width=0.80\linewidth}{$\displaystyle 11.54 \ln{\left(5.702 z + 1 \right)}^{- 0.009652 x_{1} - 0.005312 x_{10} - 0.0134 x_{3} + 0.004705 x_{4} + 0.007668 x_{5} + 0.01332 x_{6} - 0.006315 x_{7} - 0.02095 x_{9} + 0.09994} - 0.001227$} \\
$27$ & $0.866$ & \adjustbox{max width=0.80\linewidth}{$\displaystyle 1.002 \left(0.2416 x_{1} + 0.1364 x_{10} + 0.3321 x_{3} - 0.1222 x_{4} - 0.1906 x_{5} - 0.3323 x_{6} + 0.1544 x_{7} + 0.5212 x_{9} + 0.4524\right) e^{- 10.97 z} + 1.002 \ln{\left(364900.0 \left|{z}\right| \right)} - 0.01831$} \\
$29$ & $0.866$ & \adjustbox{max width=0.80\linewidth}{$\displaystyle 1.001 \left(- 0.02007 x_{6} + \ln{\left(5.829 z + 1 \right)}\right)^{- 0.009893 x_{1} - 0.005512 x_{10} - 0.01356 x_{3} + 0.004837 x_{4} + 0.00788 x_{5} + 0.01485 x_{6} - 0.006403 x_{7} - 0.0214 x_{9} - 0.01917} \ln{\left(363800.0 z + 1 \right)} - 0.0105$} \\
\bottomrule
\end{longtable}

\newpage
\subsubsection*{Seed 44}
\begin{longtable}{@{}r@{\ \ \ }l@{\ \ \ }l@{}}
\caption{Discovered expressions and test-set $R^2$ values for the \protect\condz{} search with seed 44.}
\label{tab:equations_seed44}\\
\toprule
$L$ & Test $R^2$ & expression \\
\midrule
\endhead
$5$ & $0.542$ & \adjustbox{max width=0.80\linewidth}{$\displaystyle 8.28 z + 9.714$} \\
$6$ & $0.589$ & \adjustbox{max width=0.80\linewidth}{$\displaystyle 0.8472 \ln{\left(325000.0 z + 1 \right)} + 1.851$} \\
$7$ & $0.652$ & \adjustbox{max width=0.80\linewidth}{$\displaystyle 0.1962 x_{9} + 8.11 z + 9.734$} \\
$8$ & $0.698$ & \adjustbox{max width=0.80\linewidth}{$\displaystyle 0.194 x_{9} + 0.8332 \ln{\left(317600.0 z + 1 \right)} + 2.017$} \\
$9$ & $0.701$ & \adjustbox{max width=0.80\linewidth}{$\displaystyle 7.648 \ln{\left(\left|{0.2475 x_{9} + \ln{\left(130000.0 z + 1 \right)}}\right| \right)} - 6.527$} \\
$10$ & $0.735$ & \adjustbox{max width=0.80\linewidth}{$\displaystyle 0.1953 x_{9} + 0.8389 \ln{\left(- 2940.0 x_{6} + 428500.0 z + 1 \right)} + 1.71$} \\
$11$ & $0.740$ & \adjustbox{max width=0.80\linewidth}{$\displaystyle 2.529 \ln{\left(0.2328 x_{9} + \ln{\left(- 0.2858 x_{6} + 35.76 z + 1 \right)} + 1 \right)} + 8.338$} \\
$12$ & $0.768$ & \adjustbox{max width=0.80\linewidth}{$\displaystyle 0.09891 x_{3} + 0.1972 x_{9} + 0.8469 \ln{\left(- 2940.0 x_{6} + 428500.0 z + 1 \right)} + 1.625$} \\
$13$ & $0.772$ & \adjustbox{max width=0.80\linewidth}{$\displaystyle 7.832 \ln{\left(\left|{0.1168 x_{3} - 0.1365 x_{6} + 0.2328 x_{9} + \ln{\left(130000.0 z + 1 \right)}}\right| \right)} - 6.938$} \\
$14$ & $0.797$ & \adjustbox{max width=0.80\linewidth}{$\displaystyle 0.8458 \left(3.343 z\right)^{- 0.01061 x_{3} + 0.01051 x_{6} - 0.01643 x_{9}} \ln{\left(2518000.0 \left|{z}\right| \right)} + 0.1355$} \\
$15$ & $0.798$ & \adjustbox{max width=0.80\linewidth}{$\displaystyle 11.69 \left(3.177 z\right)^{- 0.009347 x_{3} + 0.009363 x_{6} - 0.01573 x_{9} + 0.08106} - 0.004674$} \\
$16$ & $0.820$ & \adjustbox{max width=0.80\linewidth}{$\displaystyle 0.8527 \left(3.413 z\right)^{- 0.007564 x_{1} - 0.01061 x_{3} + 0.01051 x_{6} - 0.01604 x_{9}} \ln{\left(2518000.0 \left|{z}\right| \right)} + 0.04839$} \\
$17$ & $0.820$ & \adjustbox{max width=0.80\linewidth}{$\displaystyle 1.001 \left(3.185 z\right)^{- 0.009587 x_{3} + 0.009326 x_{6} - 0.01548 x_{9} - 0.9184} \left(0.02279 x_{1} + 37.21 z\right) - 0.007117$} \\
$18$ & $0.837$ & \adjustbox{max width=0.80\linewidth}{$\displaystyle 0.8635 \left(3.142 z\right)^{- 0.008292 x_{1} - 0.01094 x_{3} + 0.006391 x_{5} + 0.01103 x_{6} - 0.01643 x_{9}} \ln{\left(458000.0 z + 1 \right)} + 1.384$} \\
$19$ & $0.837$ & \adjustbox{max width=0.80\linewidth}{$\displaystyle 1.001 \left(3.104 z\right)^{- 0.00907 x_{3} + 0.005394 x_{5} + 0.009326 x_{6} - 0.01498 x_{9} - 0.9182} \left(0.02224 x_{1} + 36.34 z\right) - 0.009769$} \\
$20$ & $0.847$ & \adjustbox{max width=0.80\linewidth}{$\displaystyle 0.8455 \left(3.343 z\right)^{- 0.007042 x_{1} - 0.004397 x_{10} - 0.00979 x_{3} + 0.006391 x_{5} + 0.01063 x_{6} - 0.01643 x_{9}} \ln{\left(2518000.0 \left|{z}\right| \right)} + 0.1362$} \\
$21$ & $0.848$ & \adjustbox{max width=0.80\linewidth}{$\displaystyle 1.001 \left(3.213 z\right)^{- 0.006605 x_{1} - 0.009453 x_{3} + 0.005452 x_{5} + 0.009786 x_{6} - 0.01537 x_{9} - 0.919} \left(0.01627 x_{10} + 37.49 z\right) - 0.01468$} \\
$22$ & $0.859$ & \adjustbox{max width=0.80\linewidth}{$\displaystyle 0.8442 \left(3.343 z\right)^{- 0.007042 x_{1} - 0.004397 x_{10} - 0.009605 x_{3} + 0.006391 x_{5} + 0.01063 x_{6} - 0.004359 x_{7} - 0.01643 x_{9}} \ln{\left(2518000.0 \left|{z}\right| \right)} + 0.1525$} \\
$23$ & $0.860$ & \adjustbox{max width=0.80\linewidth}{$\displaystyle 1.004 \left(3.154 z\right)^{- 0.006631 x_{1} - 0.009288 x_{3} + 0.00546 x_{5} + 0.009662 x_{6} - 0.004244 x_{7} - 0.01482 x_{9} - 0.9193} \left(0.01588 x_{10} + 36.85 z\right) - 0.04331$} \\
$24$ & $0.862$ & \adjustbox{max width=0.80\linewidth}{$\displaystyle 0.8578 \left(3.142 z\right)^{- 0.008342 x_{1} - 0.004151 x_{10} - 0.01115 x_{3} + 0.002445 x_{4} + 0.006918 x_{5} + 0.01132 x_{6} - 0.004933 x_{7} - 0.01643 x_{9}} \ln{\left(458000.0 z + 1 \right)} + 1.445$} \\
$25$ & $0.866$ & \adjustbox{max width=0.80\linewidth}{$\displaystyle 1.001 \left(3.079 z\right)^{- 0.006619 x_{1} - 0.009188 x_{3} + 0.005412 x_{5} - 0.004177 x_{7} - 0.0147 x_{9} - 0.9193} \left(0.01592 x_{10} - 0.01073 x_{4} - 0.03223 x_{6} + 36.03 z\right) - 0.01125$} \\
$26$ & $0.868$ & \adjustbox{max width=0.80\linewidth}{$\displaystyle 0.8437 \left(3.343 z\right)^{- 0.007796 x_{1} - 0.01058 x_{3} + 0.006391 x_{5} + 0.01063 x_{6} - 0.005025 x_{7} - 0.01551 x_{9}} \left(6.722 z\right)^{- 0.009328 x_{10} + 0.006596 x_{4}} \ln{\left(2518000.0 \left|{z}\right| \right)} + 0.1601$} \\
$27$ & $0.869$ & \adjustbox{max width=0.80\linewidth}{$\displaystyle 11.67 \left(3.227 z\right)^{- 0.006848 x_{1} - 0.009532 x_{3} + 0.005495 x_{5} + 0.009812 x_{6} - 0.004273 x_{7} - 0.01527 x_{9} - \left(7.193 z\right)^{- 0.005553 x_{10} + 0.003943 x_{4}} + 1.081} - 0.01079$} \\
$29$ & $0.870$ & \adjustbox{max width=0.80\linewidth}{$\displaystyle 1.001 \left(3.116 z\right)^{- 0.006674 x_{1} - 0.009307 x_{3} + 0.005395 x_{5} + 0.004034 x_{6} - 0.004166 x_{7} - 0.01486 x_{9} - \left(7.235 z\right)^{- 0.005539 x_{10} + 0.003854 x_{4}} + 0.08079} \left(- 0.01927 x_{6} + 36.45 z\right) - 0.01011$} \\
\bottomrule
\end{longtable}

}
\clearpage

\subsection{Does the form hold across different runs?}
\label{app:seeds}
We next test whether the recovered form is robust across search initialisations. Finding the same or a similar equation using different initialisations would strengthen the significance of \S\ref{subsec:inspect} and also indicate that the search is robust beyond
a single instance.

At $L=24$, all of the seeds can produce a similar form found in Equation~\ref{eq:canonical} using a Taylor approximation; beyond $L=24$, performance gains are also marginal with increases in complexity.
Taking the $L=24$ equation of each seed, we can demonstrate reproduction of Equation~\ref{eq:canonical}, writing each seed out at $L=24$
\begin{align}
\label{eq:seed-forms}
  \text{seed }42:\ \ &\log_{10} \widehat{M_\star} = 11.639
          + 0.848\Big(1 + \textstyle\sum_k w'_k x_k\Big)
            \ln\left|3.14\,z\right|
          &&(R^2 = 0.859) \nonumber \\
  \text{seed }43:\ \ &\log_{10} \widehat{M_\star} = 1.351 + 0.857\,\ln\!\left(1 + 5.13\times10^{5} z\right)
        \left(3.30\,z\right)^{\sum_k v_k x_k} &&(R^2 = 0.863) \nonumber \\
  \text{seed }44:\ \ &\log_{10} \widehat{M_\star} = 1.445 + 0.858\,\ln\!\left(1 + 4.58\times10^{5} z\right)
        \left(3.14\,z\right)^{\sum_k v_k x_k} &&(R^2 = 0.862).
\end{align}
For seed~42, $w'=w_{\rm raw}/b$, with $b\simeq0.8485$. Thus $w'$ is the vector denoted by $w$ in
Equation~\ref{eq:canonical}, while Appendix~\ref{app:weights} reports
$\lVert w_{\rm raw}\rVert=b\lVert w'\rVert$. Seed~42 adds the latent sum and multiplies it by a logarithm of redshift, while seeds 43 and 44 place it in an exponent.
Writing the power as an exponential and expanding it in the latents using a Taylor approximation gives
\begin{equation}
\label{eq:taylor}
  \left(\beta_1 z\right)^{\sum_k v_k x_k}
    = \exp\!\Big(\ln(\beta_1 z)\textstyle\sum_k v_k x_k\Big)
    = 1 + \ln(\beta_1 z)\textstyle\sum_k v_k x_k + ...
\end{equation}
We take the first-order term of the expansion so the last two lines of Equation~\ref{eq:seed-forms} become
\begin{equation}
\label{eq:taylor-applied}
  \log_{10} \widehat{M_\star} \approx a + b\Big[\underbrace{\ln\!\left(1 + \beta_2 z\right)}_{F(z)}
    + \underbrace{\ln\!\left(1 + \beta_2 z\right)\ln\left(\beta_1 z\right)}_{G(z)}
    \textstyle\sum_k v_k x_k\Big].
\end{equation}
We explore the cost of this truncation in Table~\ref{tab:truncation} which compares the first-order approximation to the full form found by the search. The approximation does not significantly change the predictive power on the samples from the test set.

\begin{table}[H]
\centering
\caption{Full and first-order latent Taylor test scores for the selected $L=24$ equations. Seed 42 is already linear.\label{tab:truncation}}
\begin{tabular}{lccc}
\toprule
\textnormal{Seed} & \textnormal{Full $R^2$} & \textnormal{First-order $R^2$} & \textnormal{$\Delta R^2$}\\
\midrule
42 & $0.8593$ & -- & -- \\
43 & $0.8634$ & $0.8630$ & $0.00037$ \\
44 & $0.8620$ & $0.8616$ & $0.00042$ \\
\bottomrule
\end{tabular}
\end{table}

The lowest redshift in the astroML catalogue sample is $z_{min} = 0.02$ \citep{astroML}. This means that $\beta_2 z \gg 1$ ($\beta_2 z_{\min} =10.3\times 10^3$ for seed 43 and $\beta_2 z_{\min} =9.2\times 10^3$ for seed 44).

Using $\beta_2 z\gg1$, we approximate $\ln(1+\beta_2 z)\simeq\ln z+\ln\beta_2$.
Defining $\tilde a=a+b\ln\beta_2$, Equation~\ref{eq:taylor-applied} becomes
\begin{equation}
\label{eq:taylor-reduced}
  \log_{10}\widehat{M}_\star
  \approx \tilde a+b\Big[
    \underbrace{\ln z}_{F(z)}
    +\underbrace{(\ln z+\ln\beta_2)(\ln z+\ln\beta_1)}_{G(z)}
    \textstyle\sum_k v_k x_k\Big].
\end{equation}

This is Equation~\ref{eq:canonical} with $w_k = v_k$. Seed~42 is already in that form with
$G = \log|3.14\,z|$; seeds 43 and 44 differ only in carrying a
second redshift factor inside $G$. However, this does not materially change the structure when compared to Equation ~\ref{eq:canonical}.

\Needspace{0.65\textheight}
\subsection{Weights in the conditional representation sum}
\label{app:weights}
Table~\ref{tab:weights} lists the unit-length latent directions and raw coefficient norms for the $L=24$ symbolic equations. 
\begin{table}[H]
\centering
\caption{Unit-length latent directions $\hat{w}_{k}$ for the $L=24$ expressions in Equation~\ref{eq:seed-forms}. These weights are oriented so that increasing $s$ increases the predicted stellar mass over the analysed redshift range for ease of interpretation. For seed 42, \(w_{\rm raw}=-\lVert w_{\rm raw}\rVert\hat w\) and \(w'=w_{\rm raw}/b\),  where $b\simeq0.8485$ is the
prefactor in the seed-42 expression. For seeds 43 and 44, \(v=-\lVert v\rVert\hat w\). The final row reports \(\lVert w_{\rm raw}\rVert\) for seed 42 and $\lVert v \rVert$ for seeds 43 and 44. Dashes indicate absent terms.\label{tab:weights}}
\begin{tabular}{lccc}
\toprule
\textnormal{Latent} & \textnormal{Seed 42} & \textnormal{Seed 43} & \textnormal{Seed 44}\\
\midrule
$X_1$    & $+0.295$ & $+0.299$ & $+0.318$ \\
$X_2$    & --       & --       & -- \\
$X_3$    & $+0.400$ & $+0.427$ & $+0.425$ \\
$X_4$    & --       & $-0.138$ & $-0.093$ \\
$X_5$    & $-0.242$ & $-0.244$ & $-0.264$ \\
$X_6$    & $-0.434$ & $-0.422$ & $-0.432$ \\
$X_7$    & $+0.219$ & $+0.195$ & $+0.188$ \\
$X_8$    & --       & --       & -- \\
$X_9$    & $+0.651$ & $+0.639$ & $+0.627$ \\
$X_{10}$ & $+0.185$ & $+0.159$ & $+0.158$ \\
\hline
Raw norm & $0.237$  & $0.0279$ & $0.0262$ \\
\bottomrule
\end{tabular}
\end{table}

\section{Latent Distributions}
\label{app:latent_distributions}
\begin{figure}
    \centering
    \includegraphics[width=\linewidth]{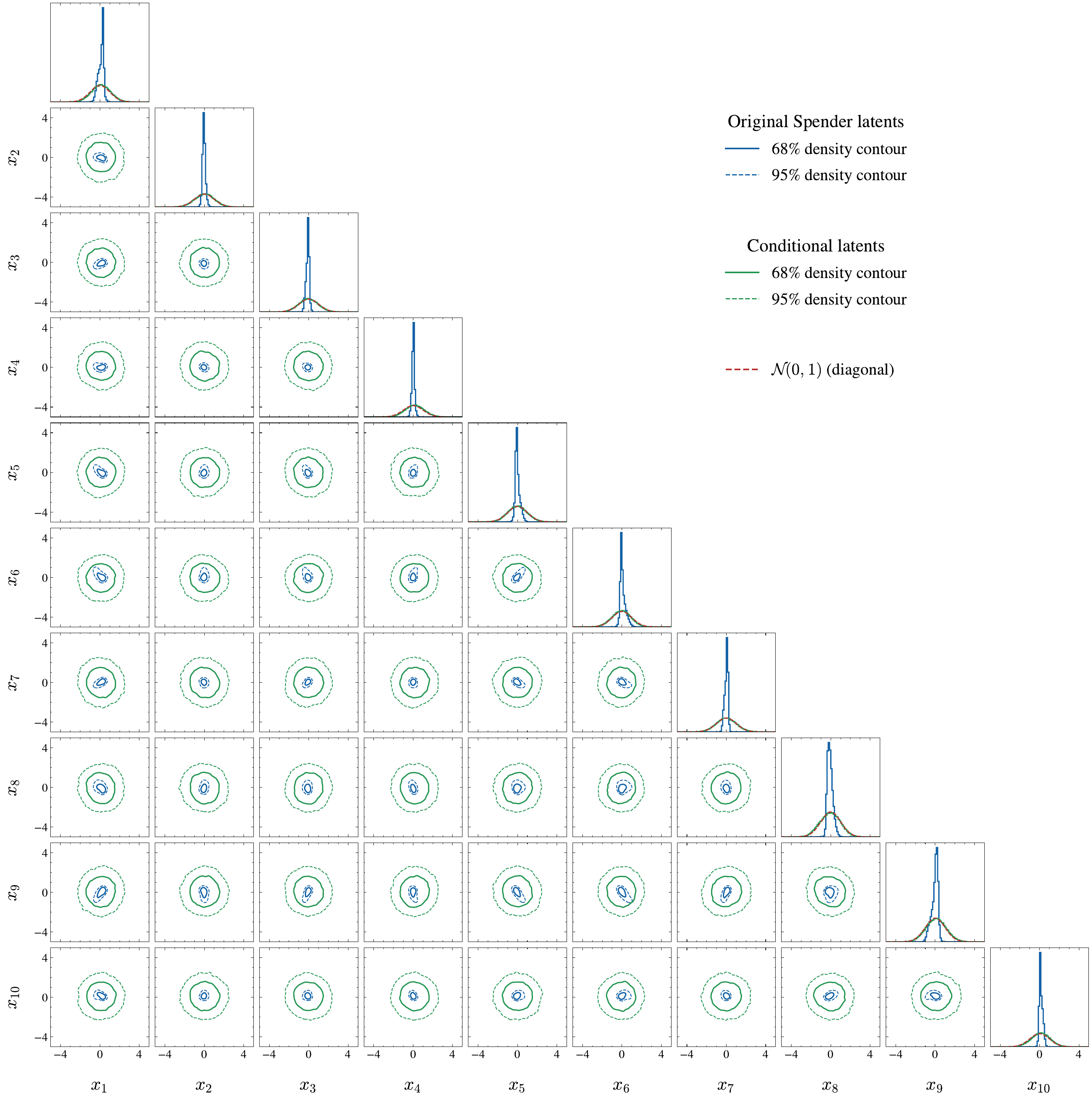}
    \caption{Latent distributions for the original \textit{Spender} latent variables (blue) and the conditional representations produced by the flow model (green) on the test set of spectra. The solid and dashed contours enclose approximately 68\% and 95\% of the probability and are generated using the \texttt{corner} package \citep{corner}. We overlay a unit Gaussian distribution (red) on the diagonal for comparison.}
    \label{fig:latent_distributions}
\end{figure}

In Figure~\ref{fig:latent_distributions}, we plot the original \textit{Spender} latents in blue along with a unit Gaussian in red. We also plot the conditional latents, which are transported to a unit Gaussian using the flow, in green. The flow must learn a transport between the base (unit Gaussian) and the latent distribution from the \textit{Spender} encoder.

\FloatBarrier
\Needspace{0.35\textheight}
\section{$A(z)$ counts}
\label{app:a_z_counts}
Table~\ref{tab:coverage} reports the fraction of test spectra that have predicted masses within $\pm A(z)$ and $\pm2A(z)$ of $a + bF (z)$.
\begin{table}[H]
\centering
\caption{Fraction of test spectra whose full predicted masses lie within $a+bF(z) \pm A(z)$ (the unit amplitude at each object's redshift) and $\pm 2A(z)$. Gaussian fractions are shown for comparison.\label{tab:coverage}}
\begin{tabular}{lcc}
\toprule
\textnormal{Seed} & \textnormal{$\pm A$} & \textnormal{$\pm 2A$}\\
\midrule
42 & $68.2\%$ & $95.7\%$ \\
43 & $68.5\%$ & $95.7\%$ \\
44 & $68.4\%$ & $95.6\%$ \\
\hline
$\mathcal{N}(0,1)$ & $\approx68.3\%$ & $\approx95.4\%$ \\
\bottomrule
\end{tabular}
\end{table}

\section{Fibre stellar mass as the prediction target}
\label{app:fibre_control}
\suppressfloats[t]

In this section, we examine fibre stellar masses, \texttt{lgm\_fib\_p50}, from the MPA-JHU catalog. This is a different target than the total mass used in the main text; the fibre-mass estimate refers to the region sampled by the spectroscopic
fibre, whereas the total-mass estimate refers to the whole galaxy. We drop any galaxy without a valid fibre mass measurement.
In particular, we show an example in which a symbolic regression search can learn a simple form from the original latents.
Both the original and normalisation-conditioned symbolic regression searches receive the normalisation and redshift explicitly as arguments. We use the same 10,000 training spectra per seed and validation-based equation selection as before. 
Both expressions were selected with a maximum length of 15; the equation lengths from Operon displayed here are 14 and 15, respectively. For seed 42, the original representation yields the following expression with $L=14$ and test $R^2=0.9808$:
\begin{equation}
\widehat m_{\rm fib}=11.0820+0.89998\ell+0.88686\ln z -0.02263h_4-0.06498h_6+0.14593h_9.
\label{eq:fibre_original}
\end{equation}

Here $\widehat m_{\rm fib}$ predicts $\log_{10}(M_{\star,\rm fib}/M_\odot)$, $h_i$ denotes a standardised original latent coordinate, and $\ell=\log_{10}(N/N_0)$, where $N$ is the spectral normalisation: the median usable flux density over the rest-frame wavelength window 5300--5850\,\AA, with $N_0=10^{-17}\,\mathrm{erg\,s^{-1}\,cm^{-2}}\,\text{\AA}^{-1}$. 
The original latent contribution is a linear sum. At the same maximum length of 15, the normalisation-conditioned seed-42 expression has $L=15$ and test $R^2=0.9561$:
\begin{equation}
\begin{aligned}
\widehat m_{\rm fib}={}&10.98440\ln\!\bigl[
 1.17572\ell+\ln(1+229234.45z)-0.37770\\
 &\hspace{21mm}-0.07347x_5-0.08454x_6+0.08484x_9\bigr]-16.26174,
\end{aligned}
\label{eq:fibre_norm15}
\end{equation}
where $x_i$ denotes a standardised normalisation-conditioned latent coordinate. Although the latents enter through a linear combination, the outer logarithm couples their contribution to normalisation and redshift. 
All three normalisation-conditioned equations selected at maximum length 15 have nonlinear latent contributions.
These results suggest that, in the conditioned representations, accurate fibre-mass prediction may require nonlinear interactions between the conditional latent variables, normalisation and redshift. 
The substantial recovery in performance compared to the original latents when using an MLP is consistent with this interpretation: 
Table~\ref{tab:fibre_performance} shows that the normalisation-conditioned mean test $R^2$ increases from \FibreNormSR{} for SR at maximum length 29 to \FibreNormMLP{} for the MLP, narrowing the gap from the original representation from \FibreSRGap{} to \FibreMLPGap{}. 
Conditioning may therefore make a predictive relationship less accessible to compact symbolic expressions, even when the original representation admits an accurate additive approximation. This could suggest that the normalisation has a more 
complex interaction with the underlying properties in latent variables when considering the fibre-mass prediction.

\begin{table}[htbp]
\centering\small
\begin{tabular}{lrrr}
\toprule
Representation & SR, $L\leq15$ & SR, $L\leq29$ & MLP\\
\midrule
Original & 0.9808 & 0.9834 & 0.9868\\
Normalisation-conditioned & 0.9561 & 0.9688 & 0.9824\\
\bottomrule
\end{tabular}
\caption{Mean test $R^2$ for fibre-mass prediction across seeds 42--44. All models receive the specified representation, normalisation and redshift, and use the same 10,000-spectrum training subset per seed. Symbolic regression equations are selected by validation performance within each length budget. The MLP has hidden layers of 64 and 32 with ReLU activations and uses Adam with learning rate $10^{-3}$ and batch size 1024. Training uses at most 500 epochs, patience 40, and the minimum-validation-loss checkpoint.}
\label{tab:fibre_performance}
\end{table}

\FloatBarrier

\section{Stellar-mass MLP benchmark}
\label{app:stellar_mlp}
We used the scikit-learn \texttt{MLPRegressor} implementation \citep{scikit-learn} to predict $\log_{10} M_\star$ from a number of inputs: the original latent variables, the normalised observed-frame spectrum, 
the normalised observed-frame spectrum with asinh scaling and the raw-flux spectrum without any per-spectrum flux normalisation. We do not supply redshift or normalisation factor to the input of the MLP.
We use the same 10,000 training spectra as the symbolic-regression analysis for seed 42, with 44,246 validation spectra and 44,141 test spectra.
We standardised each latent dimension or wavelength pixel using scikit-learn's \texttt{StandardScaler}, fitted on the full cleaned training split of 352,896 spectra before selecting the 10,000 model-fitting objects. Target log stellar masses were also standardised using the full training split. These training-derived transformations were applied unchanged to validation and test data.
For the asinh-transformed spectra, we apply
  \begin{equation}
      u_{ij} = \operatorname{arcsinh}\!\left(\frac{f_{ij}}{q}\right),
  \end{equation}
where $f_{ij}$ is the normalised flux of spectrum $i$ at wavelength
index $j$, and $q$ is the median absolute flux across all training
spectra and wavelength pixels. We subsequently standardise each
wavelength pixel using the mean and standard deviation of its
transformed training values.
Table~\ref{tab:stellar_mass_mlp} reports the test performance of a number of different network configurations, including a network with two hidden layers of size (128, 64) and a comparably larger network with widths (1024, 512). We train these networks with two learning rates of $10^{-3}$ and $10^{-4}$.
Training used ReLU hidden activations, the Adam optimiser \citep{kingma2014adam},
a batch size of 256 and L2 regularisation with $\alpha=10^{-4}$.
Using the validation-MSE, we either stopped
after 25 epochs without improvement or at a maximum of 300 epochs.
Models were selected by validation MSE at the best performing epoch.

We restrict training to the same 10,000 spectra used for symbolic
regression for direct comparison. The performance of the MLPs may
improve with more training data or further hyperparameter tuning.
The results presented in Table~\ref{tab:stellar_mass_mlp} provide a reasonable benchmark 
for the symbolic regression models rather than an exhaustive search for best achievable MLP performance.

\begingroup
\color{red}
\begin{table}[htbp]
\centering\normalsize
\renewcommand{\arraystretch}{1.15}
\begin{tabular*}{\textwidth}{@{\extracolsep{\fill}}lrrrr@{}}
\toprule
Hidden layers & Learning rate & Test $R^2$ & RMSE (dex) & MAE (dex)\\
\midrule
\multicolumn{5}{@{}l}{\textbf{Original latents}}\\
\addlinespace[0.2em]
$(128,\,64)$ & $10^{-3}$ & 0.8337 & 0.2384 & 0.1777\\
$(128,\,64)$ & $10^{-4}$ & 0.8331 & 0.2388 & 0.1778\\
\addlinespace[0.3em]
$(1024,\,512)$ & $10^{-3}$ & 0.8344 & 0.2379 & 0.1774\\
$(1024,\,512)$ & $10^{-4}$ & 0.8353 & 0.2373 & 0.1768\\
\addlinespace[0.3em]
\midrule
\multicolumn{5}{@{}l}{\textbf{Normalised spectrum}}\\
\addlinespace[0.2em]
$(128,\,64)$ & $10^{-3}$ & 0.6976 & 0.3215 & 0.2028\\
$(128,\,64)$ & $10^{-4}$ & 0.7269 & 0.3055 & 0.1873\\
\addlinespace[0.3em]
$(1024,\,512)$ & $10^{-3}$ & 0.7517 & 0.2913 & 0.1908\\
$(1024,\,512)$ & $10^{-4}$ & 0.7695 & 0.2807 & 0.1892\\
\addlinespace[0.3em]
\midrule
\multicolumn{5}{@{}l}{\textbf{Normalised spectrum + asinh}}\\
\addlinespace[0.2em]
$(128,\,64)$ & $10^{-3}$ & 0.7697 & 0.2806 & 0.2002\\
$(128,\,64)$ & $10^{-4}$ & 0.7071 & 0.3164 & 0.2182\\
\addlinespace[0.3em]
$(1024,\,512)$ & $10^{-3}$ & 0.7916 & 0.2669 & 0.1918\\
$(1024,\,512)$ & $10^{-4}$ & 0.7702 & 0.2802 & 0.1944\\
\addlinespace[0.3em]
\midrule
\multicolumn{5}{@{}l}{\textbf{Raw-flux spectrum}}\\
\addlinespace[0.2em]
$(128,\,64)$ & $10^{-3}$ & 0.8517 & 0.2251 & 0.1629\\
$(128,\,64)$ & $10^{-4}$ & 0.8659 & 0.2141 & 0.1521\\
\addlinespace[0.3em]
$(1024,\,512)$ & $10^{-3}$ & 0.8532 & 0.2240 & 0.1591\\
$(1024,\,512)$ & $10^{-4}$ & 0.8653 & 0.2145 & 0.1509\\
\bottomrule
\end{tabular*}
\caption{Test performance for each of the trained MLPs, using the matched seed-42 sample of 10,000 spectra and evaluated on the test spectra. Each model uses its minimum-validation-MSE checkpoint.}
\label{tab:stellar_mass_mlp}
\end{table}

\endgroup
\FloatBarrier

\section{Code and data availability}
\label{app:repro}
Code, along with instructions for accessing the data used in this manuscript, is available at \url{https://github.com/Birr0/wwdc_symbolic_regression}. 

\section{Disclosure of Delegation to Generative AI}
\label{app:ai_usage}
The authors declare the use of generative AI in the research and writing process. According to the GAIDeT taxonomy \citep{Suchikova2026GAIDeT}, the following tasks were delegated to GAI tools under full human supervision: Literature search and systematization, code generation, code optimization, data analysis, visualization, and some proofreading and editing.

The GAI tools used were GPT-6 Astra (OpenAI), accessed through Codex; and Claude Opus 5.5 (Anthropic), accessed through Claude Code.
Responsibility for the final manuscript lies entirely with the authors.
GAI tools are not listed as authors and do not bear responsibility for the final outcomes.

Declaration submitted by: Brian Rogers

\newpage

\bibliographystyle{aasjournalv7}
\bibliography{sample701}

@article{Abazajian_2009,
doi = {10.1088/0067-0049/182/2/543},
url = {https://doi.org/10.1088/0067-0049/182/2/543},
year = {2009},
month = {may},
publisher = {The American Astronomical Society},
volume = {182},
number = {2},
pages = {543},
author = {Abazajian, Kevork N. and Adelman-McCarthy, Jennifer K. and Agüeros, Marcel A. and Allam, Sahar S. and Prieto, Carlos Allende and An, Deokkeun and Anderson, Kurt S. J. and Anderson, Scott F. and Annis, James and Bahcall, Neta A. and Bailer-Jones, C. A. L. and Barentine, J. C. and Bassett, Bruce A. and Becker, Andrew C. and Beers, Timothy C. and Bell, Eric F. and Belokurov, Vasily and Berlind, Andreas A. and Berman, Eileen F. and Bernardi, Mariangela and Bickerton, Steven J. and Bizyaev, Dmitry and Blakeslee, John P. and Blanton, Michael R. and Bochanski, John J. and Boroski, William N. and Brewington, Howard J. and Brinchmann, Jarle and Brinkmann, J. and Brunner, Robert J. and Budavári, Tamás and Carey, Larry N. and Carliles, Samuel and Carr, Michael A. and Castander, Francisco J. and Cinabro, David and Connolly, A. J. and Csabai, István and Cunha, Carlos E. and Czarapata, Paul C. and Davenport, James R. A. and de Haas, Ernst and Dilday, Ben and Doi, Mamoru and Eisenstein, Daniel J. and Evans, Michael L. and Evans, N. W. and Fan, Xiaohui and Friedman, Scott D. and Frieman, Joshua A. and Fukugita, Masataka and Gänsicke, Boris T. and Gates, Evalyn and Gillespie, Bruce and Gilmore, G. and Gonzalez, Belinda and Gonzalez, Carlos F. and Grebel, Eva K. and Gunn, James E. and Györy, Zsuzsanna and Hall, Patrick B. and Harding, Paul and Harris, Frederick H. and Harvanek, Michael and Hawley, Suzanne L. and Hayes, Jeffrey J. E. and Heckman, Timothy M. and Hendry, John S. and Hennessy, Gregory S. and Hindsley, Robert B. and Hoblitt, J. and Hogan, Craig J. and Hogg, David W. and Holtzman, Jon A. and Hyde, Joseph B. and Ichikawa, Shin-ichi and Ichikawa, Takashi and Im, Myungshin and Ivezić, Željko and Jester, Sebastian and Jiang, Linhua and Johnson, Jennifer A. and Jorgensen, Anders M. and Jurić, Mario and Kent, Stephen M. and Kessler, R. and Kleinman, S. J. and Knapp, G. R. and Konishi, Kohki and Kron, Richard G. and Krzesinski, Jurek and Kuropatkin, Nikolay and Lampeitl, Hubert and Lebedeva, Svetlana and Lee, Myung Gyoon and Lee, Young Sun and Leger, R. French and Lépine, Sébastien and Li, Nolan and Lima, Marcos and Lin, Huan and Long, Daniel C. and Loomis, Craig P. and Loveday, Jon and Lupton, Robert H. and Magnier, Eugene and Malanushenko, Olena and Malanushenko, Viktor and Mandelbaum, Rachel and Margon, Bruce and Marriner, John P. and Martínez-Delgado, David and Matsubara, Takahiko and McGehee, Peregrine M. and McKay, Timothy A. and Meiksin, Avery and Morrison, Heather L. and Mullally, Fergal and Munn, Jeffrey A. and Murphy, Tara and Nash, Thomas and Nebot, Ada and Neilsen, Eric H. and Newberg, Heidi Jo and Newman, Peter R. and Nichol, Robert C. and Nicinski, Tom and Nieto-Santisteban, Maria and Nitta, Atsuko and Okamura, Sadanori and Oravetz, Daniel J. and Ostriker, Jeremiah P. and Owen, Russell and Padmanabhan, Nikhil and Pan, Kaike and Park, Changbom and Pauls, George and Peoples, John and Percival, Will J. and Pier, Jeffrey R. and Pope, Adrian C. and Pourbaix, Dimitri and Price, Paul A. and Purger, Norbert and Quinn, Thomas and Raddick, M. Jordan and Fiorentin, Paola Re and Richards, Gordon T. and Richmond, Michael W. and Riess, Adam G. and Rix, Hans-Walter and Rockosi, Constance M. and Sako, Masao and Schlegel, David J. and Schneider, Donald P. and Scholz, Ralf-Dieter and Schreiber, Matthias R. and Schwope, Axel D. and Seljak, Uroš and Sesar, Branimir and Sheldon, Erin and Shimasaku, Kazu and Sibley, Valena C. and Simmons, A. E. and Sivarani, Thirupathi and Smith, J. Allyn and Smith, Martin C. and Smolčić, Vernesa and Snedden, Stephanie A. and Stebbins, Albert and Steinmetz, Matthias and Stoughton, Chris and Strauss, Michael A. and SubbaRao, Mark and Suto, Yasushi and Szalay, Alexander S. and Szapudi, István and Szkody, Paula and Tanaka, Masayuki and Tegmark, Max and Teodoro, Luis F. A. and Thakar, Aniruddha R. and Tremonti, Christy A. and Tucker, Douglas L. and Uomoto, Alan and Vanden Berk, Daniel E. and Vandenberg, Jan and Vidrih, S. and Vogeley, Michael S. and Voges, Wolfgang and Vogt, Nicole P. and Wadadekar, Yogesh and Watters, Shannon and Weinberg, David H. and West, Andrew A. and White, Simon D. M. and Wilhite, Brian C. and Wonders, Alainna C. and Yanny, Brian and Yocum, D. R. and York, Donald G. and Zehavi, Idit and Zibetti, Stefano and Zucker, Daniel B.},
title = {THE SEVENTH DATA RELEASE OF THE SLOAN DIGITAL SKY SURVEY},
journal = {The Astrophysical Journal Supplement Series}
}

@article{audenaert2024multimodal,
  title={The multimodal universe: enabling large-scale machine learning with 100TB of astronomical scientific data},
  author={Audenaert, Jeroen and Bowles, Micah and Boyd, Benjamin M and Chemaly, David and Cherinka, Brian and Ciuc{\u{a}}, Ioana and Cranmer, Miles and Do, Aaron and Grayling, Matthew and Hayes, Erin E and others},
  journal={arXiv preprint arXiv:2412.02527},
  year={2024}
}

@ARTICLE{2003MNRAS.341...33K,
       author = {{Kauffmann}, Guinevere and {Heckman}, Timothy M. and {White}, Simon D.~M. and {Charlot}, St{\'e}phane and {Tremonti}, Christy and {Brinchmann}, Jarle and {Bruzual}, Gustavo and {Peng}, Eric W. and {Seibert}, Mark and {Bernardi}, Mariangela and {Blanton}, Michael and {Brinkmann}, Jon and {Castander}, Francisco and {Cs{\'a}bai}, Istvan and {Fukugita}, Masataka and {Ivezic}, Zeljko and {Munn}, Jeffrey A. and {Nichol}, Robert C. and {Padmanabhan}, Nikhil and {Thakar}, Aniruddha R. and {Weinberg}, David H. and {York}, Donald},
        title = "{Stellar masses and star formation histories for {}10$^{5}$ galaxies from the Sloan Digital Sky Survey}",
      journal = {\mnras},
         year = 2003,
        month = may,
       volume = {341},
       number = {1},
        pages = {33-53},
          doi = {10.1046/j.1365-8711.2003.06291.x},
archivePrefix = {arXiv},
       eprint = {astro-ph/0204055},
 primaryClass = {astro-ph},
       adsurl = {https://ui.adsabs.harvard.edu/abs/2003MNRAS.341...33K}
}

@INPROCEEDINGS{astroML,
 author={{Vanderplas}, J.T. and {Connolly}, A.J.
         and {Ivezi{\'c}}, {\v Z}. and {Gray}, A.},
 booktitle={Conference on Intelligent Data Understanding (CIDU)},
 title={Introduction to astroML: Machine learning for astrophysics},
 month={oct.},
 pages={47 -54},
 doi={10.1109/CIDU.2012.6382200},
 year={2012}
}

@misc{melchior_Spender,
  author = {Melchior, Peter},
  title = {spender},
  url = {https://github.com/pmelchior/spender},
  organization = {GitHub},
  year = "2025"
}

@article{spenderI,
  title={Autoencoding galaxy spectra. i. architecture},
  author={Melchior, Peter and Liang, Yan and Hahn, ChangHoon and Goulding, Andy},
  journal={The Astronomical Journal},
  volume={166},
  number={2},
  pages={74},
  year={2023},
  publisher={IOP Publishing}
}

@article{lipman2024flow,
  title={Flow matching guide and code},
  author={Lipman, Yaron and Havasi, Marton and Holderrieth, Peter and Shaul, Neta and Le, Matt and Karrer, Brian and Chen, Ricky TQ and Lopez-Paz, David and Ben-Hamu, Heli and Gat, Itai},
  journal={arXiv preprint arXiv:2412.06264},
  year={2024}
}

@book{Iserles_2008, place={Cambridge}, edition={2}, series={Cambridge Texts in Applied Mathematics}, title={A First Course in the Numerical Analysis of Differential Equations}, publisher={Cambridge University Press}, author={Iserles, Arieh}, year={2008}, collection={Cambridge Texts in Applied Mathematics}}

@misc{2025dontcrepresentationsscientific,
  title={{What We Don't C}: Representations for scientific discovery beyond {VAEs}},
  author={Brian Rogers and Micah Bowles and Chris J. Lintott and Steve Croft},
  year={2025},
  eprint={2511.09433},
  archivePrefix={arXiv},
  primaryClass={cs.AI},
  url={https://arxiv.org/abs/2511.09433},
}

@inproceedings{Burlacu:2020:GECCOcomp,
author = {Bogdan Burlacu and Gabriel Kronberger and Michael Kommenda},
title = {Operon C++: An Efficient Genetic Programming Framework for Symbolic Regression},
year = {2020},
  editor = {Richard Allmendinger and others},
  isbn13 = {9781450371278},
publisher = {Association for Computing Machinery},
  publisher_address = {New York, NY, USA},
url = {https://doi.org/10.1145/3377929.3398099},
booktitle = {Proceedings of the 2020 Genetic and Evolutionary Computation Conference Companion},
pages = {1562–1570},
  size = {9 pages},
  address = {internet},
series = {GECCO '20},
  month = {July 8-12},
  organisation = {SIGEVO},
  notes = {Also known as \cite{10.1145/3377929.3398099}
           GECCO-2020
           A Recombination of the 29th International Conference on Genetic Algorithms (ICGA) and the 25th Annual Genetic Programming Conference (GP)},
}

@article{10.7717/peerj-cs.103,
 title = {SymPy: symbolic computing in Python},
 author = {Meurer, Aaron and Smith, Christopher P. and Paprocki, Mateusz and \v{C}ert\'{i}k, Ond\v{r}ej and Kirpichev, Sergey B. and Rocklin, Matthew and Kumar, Amit and Ivanov, Sergiu and Moore, Jason K. and Singh, Sartaj and Rathnayake, Thilina and Vig, Sean and Granger, Brian E. and Muller, Richard P. and Bonazzi, Francesco and Gupta, Harsh and Vats, Shivam and Johansson, Fredrik and Pedregosa, Fabian and Curry, Matthew J. and Terrel, Andy R. and Rou\v{c}ka, \v{S}t\v{e}p\'{a}n and Saboo, Ashutosh and Fernando, Isuru and Kulal, Sumith and Cimrman, Robert and Scopatz, Anthony},
 year = 2017,
 month = Jan,
 volume = 3,
 pages = {e103},
 journal = {PeerJ Computer Science},
 issn = {2376-5992},
 url = {https://doi.org/10.7717/peerj-cs.103},
 doi = {10.7717/peerj-cs.103}
}

@ARTICLE{2020SciPy-NMeth,
  author  = {Virtanen, Pauli and Gommers, Ralf and Oliphant, Travis E. and
            Haberland, Matt and Reddy, Tyler and Cournapeau, David and
            Burovski, Evgeni and Peterson, Pearu and Weckesser, Warren and
            Bright, Jonathan and {van der Walt}, St{\'e}fan J. and
            Brett, Matthew and Wilson, Joshua and Millman, K. Jarrod and
            Mayorov, Nikolay and Nelson, Andrew R. J. and Jones, Eric and
            Kern, Robert and Larson, Eric and Carey, C J and
            Polat, {\.I}lhan and Feng, Yu and Moore, Eric W. and
            {VanderPlas}, Jake and Laxalde, Denis and Perktold, Josef and
            Cimrman, Robert and Henriksen, Ian and Quintero, E. A. and
            Harris, Charles R. and Archibald, Anne M. and
            Ribeiro, Ant{\^o}nio H. and Pedregosa, Fabian and
            {van Mulbregt}, Paul and {SciPy 1.0 Contributors}},
  title   = {{{SciPy} 1.0: Fundamental Algorithms for Scientific
            Computing in Python}},
  journal = {Nature Methods},
  year    = {2020},
  volume  = {17},
  pages   = {261--272},
  adsurl  = {https://rdcu.be/b08Wh},
  doi     = {10.1038/s41592-019-0686-2},
}

@article{parker2026aion,
  title={AION-1: Omnimodal foundation model for astronomical sciences},
  author={Parker, Liam and Lanusse, Francois and Shen, Jeff and Liu, Ollie and Hehir, Tom and Sarra, Leopoldo and Meyer, Lucas and Bowles, Micah and Wagner-Carena, Sebastian and Qu, Helen and others},
  journal={Advances in Neural Information Processing Systems},
  volume={38},
  pages={95386--95428},
  year={2026}
}

@article{Parker_2024,
   title={AstroCLIP: a cross-modal foundation model for galaxies},
   volume={531},
   ISSN={1365-2966},
   url={http://dx.doi.org/10.1093/mnras/stae1450},
   DOI={10.1093/mnras/stae1450},
   number={4},
   journal={Monthly Notices of the Royal Astronomical Society},
   publisher={Oxford University Press (OUP)},
   author={Parker, Liam and Lanusse, Francois and Golkar, Siavash and Sarra, Leopoldo and Cranmer, Miles and Bietti, Alberto and Eickenberg, Michael and Krawezik, Geraud and McCabe, Michael and Morel, Rudy and Ohana, Ruben and Pettee, Mariel and Régaldo-Saint Blancard, Bruno and Cho, Kyunghyun and Ho, Shirley},
   year={2024},
   month=jun, pages={4990–5011}
}

@ARTICLE{astropy:2022,
       author = {{Astropy Collaboration} and {Price-Whelan}, Adrian M. and {Lim}, Pey Lian and {Earl}, Nicholas and {Starkman}, Nathaniel and {Bradley}, Larry and {Shupe}, David L. and {Patil}, Aarya A. and {Corrales}, Lia and {Brasseur}, C.~E. and {N{"o}the}, Maximilian and {Donath}, Axel and {Tollerud}, Erik and {Morris}, Brett M. and {Ginsburg}, Adam and {Vaher}, Eero and {Weaver}, Benjamin A. and {Tocknell}, James and {Jamieson}, William and {van Kerkwijk}, Marten H. and {Robitaille}, Thomas P. and {Merry}, Bruce and {Bachetti}, Matteo and {G{"u}nther}, H. Moritz and {Aldcroft}, Thomas L. and {Alvarado-Montes}, Jaime A. and {Archibald}, Anne M. and {B{'o}di}, Attila and {Bapat}, Shreyas and {Barentsen}, Geert and {Baz{'a}n}, Juanjo and {Biswas}, Manish and {Boquien}, M{'e}d{'e}ric and {Burke}, D.~J. and {Cara}, Daria and {Cara}, Mihai and {Conroy}, Kyle E. and {Conseil}, Simon and {Craig}, Matthew W. and {Cross}, Robert M. and {Cruz}, Kelle L. and {D'Eugenio}, Francesco and {Dencheva}, Nadia and {Devillepoix}, Hadrien A.~R. and {Dietrich}, J{"o}rg P. and {Eigenbrot}, Arthur Davis and {Erben}, Thomas and {Ferreira}, Leonardo and {Foreman-Mackey}, Daniel and {Fox}, Ryan and {Freij}, Nabil and {Garg}, Suyog and {Geda}, Robel and {Glattly}, Lauren and {Gondhalekar}, Yash and {Gordon}, Karl D. and {Grant}, David and {Greenfield}, Perry and {Groener}, Austen M. and {Guest}, Steve and {Gurovich}, Sebastian and {Handberg}, Rasmus and {Hart}, Akeem and {Hatfield-Dodds}, Zac and {Homeier}, Derek and {Hosseinzadeh}, Griffin and {Jenness}, Tim and {Jones}, Craig K. and {Joseph}, Prajwel and {Kalmbach}, J. Bryce and {Karamehmetoglu}, Emir and {Ka{l}uszy{'n}ski}, Miko{l}aj and {Kelley}, Michael S.~P. and {Kern}, Nicholas and {Kerzendorf}, Wolfgang E. and {Koch}, Eric W. and {Kulumani}, Shankar and {Lee}, Antony and {Ly}, Chun and {Ma}, Zhiyuan and {MacBride}, Conor and {Maljaars}, Jakob M. and {Muna}, Demitri and {Murphy}, N.~A. and {Norman}, Henrik and {O'Steen}, Richard and {Oman}, Kyle A. and {Pacifici}, Camilla and {Pascual}, Sergio and {Pascual-Granado}, J. and {Patil}, Rohit R. and {Perren}, Gabriel I. and {Pickering}, Timothy E. and {Rastogi}, Tanuj and {Roulston}, Benjamin R. and {Ryan}, Daniel F. and {Rykoff}, Eli S. and {Sabater}, Jose and {Sakurikar}, Parikshit and {Salgado}, Jes{'u}s and {Sanghi}, Aniket and {Saunders}, Nicholas and {Savchenko}, Volodymyr and {Schwardt}, Ludwig and {Seifert-Eckert}, Michael and {Shih}, Albert Y. and {Jain}, Anany Shrey and {Shukla}, Gyanendra and {Sick}, Jonathan and {Simpson}, Chris and {Singanamalla}, Sudheesh and {Singer}, Leo P. and {Singhal}, Jaladh and {Sinha}, Manodeep and {Sip{H{o}}cz}, Brigitta M. and {Spitler}, Lee R. and {Stansby}, David and {Streicher}, Ole and {{{S}}umak}, Jani and {Swinbank}, John D. and {Taranu}, Dan S. and {Tewary}, Nikita and {Tremblay}, Grant R. and {Val-Borro}, Miguel de and {Van Kooten}, Samuel J. and {Vasovi{'c}}, Zlatan and {Verma}, Shresth and {de Miranda Cardoso}, Jos{'e} Vin{'i}cius and {Williams}, Peter K.~G. and {Wilson}, Tom J. and {Winkel}, Benjamin and {Wood-Vasey}, W.~M. and {Xue}, Rui and {Yoachim}, Peter and {Zhang}, Chen and {Zonca}, Andrea and {Astropy Project Contributors}},
        title = "{The Astropy Project: Sustaining and Growing a Community-oriented Open-source Project and the Latest Major Release (v5.0) of the Core Package}",
      journal = {\apj},
         year = 2022,
        month = aug,
       volume = {935},
       number = {2},
          eid = {167},
        pages = {167},
          doi = {10.3847/1538-4357/ac7c74},
archivePrefix = {arXiv},
       eprint = {2206.14220},
 primaryClass = {astro-ph.IM},
       adsurl = {https://ui.adsabs.harvard.edu/abs/2022ApJ...935..167A}
}

@article{scikit-learn,
  title={Scikit-learn: Machine Learning in {P}ython},
  author={Pedregosa, F. and Varoquaux, G. and Gramfort, A. and Michel, V.
          and Thirion, B. and Grisel, O. and Blondel, M. and Prettenhofer, P.
          and Weiss, R. and Dubourg, V. and Vanderplas, J. and Passos, A. and
          Cournapeau, D. and Brucher, M. and Perrot, M. and Duchesnay, E.},
  journal={Journal of Machine Learning Research},
  volume={12},
  pages={2825--2830},
  year={2011}
}

@ARTICLE{sommovigo2026learning,
       author = {{Sommovigo}, Laura and {Bartlett}, Deaglan J. and {Cochrane}, Rachel K. and {Ho}, Matthew and {Lovell}, Christopher C. and {Somerville}, Rachel S.},
        title = "{Learning the Universe: The Structure of Dust Attenuation Curves in Galaxy Simulations}",
      journal = {\apj},
         year = 2026,
        month = sep,
       volume = {1008},
       number = {2},
          eid = {218},
        pages = {218},
          doi = {10.3847/1538-4357/ae8e78},
archivePrefix = {arXiv},
       eprint = {2606.10027},
 primaryClass = {astro-ph.GA},
       adsurl = {https://ui.adsabs.harvard.edu/abs/2026ApJ..1008..218S}
}

@article{ho2022classifier,
  title={Classifier-free diffusion guidance},
  author={Ho, Jonathan and Salimans, Tim},
  journal={arXiv preprint arXiv:2207.12598},
  year={2022}
}

@inproceedings{gengmean,
  title={Mean Flows for One-step Generative Modeling},
  author={Geng, Zhengyang and Deng, Mingyang and Bai, Xingjian and Kolter, J Zico and He, Kaiming},
  booktitle={The Thirty-ninth Annual Conference on Neural Information Processing Systems},
  year={2025}
}

@inproceedings{peebles2023scalable,
  title={Scalable diffusion models with transformers},
  author={Peebles, William and Xie, Saining},
  booktitle={Proceedings of the IEEE/CVF international conference on computer vision},
  pages={4195--4205},
  year={2023}
}

@article{elfwing2018sigmoid,
  title={Sigmoid-weighted linear units for neural network function approximation in reinforcement learning},
  author={Elfwing, Stefan and Uchibe, Eiji and Doya, Kenji},
  journal={Neural networks},
  volume={107},
  pages={3--11},
  year={2018},
  publisher={Elsevier}
}

@article{masters2010galaxy,
  title={Galaxy Zoo: passive red spirals},
  author={Masters, Karen L and Mosleh, Moein and Romer, A Kathy and Nichol, Robert C and Bamford, Steven P and Schawinski, Kevin and Lintott, Chris J and Andreescu, Dan and Campbell, Heather C and Crowcroft, Ben and others},
  journal={Monthly Notices of the Royal Astronomical Society},
  volume={405},
  number={2},
  pages={783--799},
  year={2010},
}

@article{Bell_2003,
   title={The Optical and Near‐Infrared Properties of Galaxies. I. Luminosity and Stellar Mass Functions},
   volume={149},
   ISSN={1538-4365},
   url={http://dx.doi.org/10.1086/378847},
   DOI={10.1086/378847},
   number={2},
   journal={The Astrophysical Journal Supplement Series},
   publisher={American Astronomical Society},
   author={Bell, Eric F. and McIntosh, Daniel H. and Katz, Neal and Weinberg, Martin D.},
   year={2003},
   month=Dec, pages={289–312} }

@article{rizhko2025astrom3,
  title={AstroM3: A self-supervised multimodal model for astronomy},
  author={Rizhko, Mariia and Bloom, Joshua S},
  journal={The Astronomical Journal},
  volume={170},
  number={1},
  pages={28},
  year={2025},
  publisher={The American Astronomical Society}
}

@article{ho2023information,
  title={Information-ordered bottlenecks for adaptive semantic compression},
  author={Ho, Matthew and Zhao, Xiaosheng and Wandelt, Benjamin},
  journal={arXiv preprint arXiv:2305.11213},
  year={2023}
}

@article{spenderII,
doi = {10.3847/1538-3881/ace100},
url = {https://doi.org/10.3847/1538-3881/ace100},
year = {2023},
month = {jul},
publisher = {The American Astronomical Society},
volume = {166},
number = {2},
pages = {75},
author = {Liang, Yan and Melchior, Peter and Lu, Sicong and Goulding, Andy and Ward, Charlotte},
title = {Autoencoding Galaxy Spectra. II. Redshift Invariance and Outlier Detection},
journal = {The Astronomical Journal}
}

@article{nicolaou2026identifying,
  title={Identifying Anomalous DESI Galaxy Spectra with a Variational Autoencoder},
  author={Nicolaou, C and Nathan, RP and Lahav, O and Palmese, A and Saintonge, A and Aguilar, J and Ahlen, S and Prieto, C Allende and Bailey, S and BenZvi, S and others},
  journal={Monthly Notices of the Royal Astronomical Society},
  pages={stag010},
  year={2026},
  publisher={Oxford University Press}
}

@article{liang2023outlier,
  title={Outlier Detection in the DESI Bright Galaxy Survey},
  author={Liang, Yan and Melchior, Peter and Hahn, ChangHoon and Shen, Jeff and Goulding, Andy and Ward, Charlotte},
  journal={The Astrophysical Journal Letters},
  volume={956},
  number={1},
  pages={L6},
  year={2023},
  publisher={IOP Publishing}
}

@article{hahn2025reconstructing,
  title={Reconstructing Quasar Spectra and Measuring the Ly $$\backslash$alpha $ Forest with $$\{$$\backslash$rm S $\{$$\backslash$scriptsize pender$\}$ Q$\}$ $},
  author={Hahn, ChangHoon and Gontcho, Satya Gontcho A and Melchior, Peter and Herrera-Alcantar, Hiram K and Aguilar, Jessica Nicole and Ahlen, Steven and Bianchi, Davide and Brooks, David and Claybaugh, Todd and de la Macorra, Axel and others},
  journal={arXiv preprint arXiv:2506.18986},
  year={2025}
}

@article{portillo2020dimensionality,
  title={Dimensionality reduction of SDSS spectra with variational autoencoders},
  author={Portillo, Stephen KN and Parejko, John K and Vergara, Jorge R and Connolly, Andrew J},
  journal={The Astronomical Journal},
  volume={160},
  number={1},
  pages={45},
  year={2020},
  publisher={IOP Publishing}
}

@article{wu2025insights,
  title={Insights into Galaxy Evolution from Interpretable Sparse Feature Networks},
  author={Wu, John F},
  journal={The Astrophysical Journal},
  volume={980},
  number={2},
  pages={183},
  year={2025},
  publisher={The American Astronomical Society}
}

@article{lipman2022flow,
  title={Flow matching for generative modeling},
  author={Lipman, Yaron and Chen, Ricky TQ and Ben-Hamu, Heli and Nickel, Maximilian and Le, Matt},
  journal={arXiv preprint arXiv:2210.02747},
  year={2022}
}

@article{bohm2023fast,
  title={Fast and efficient identification of anomalous galaxy spectra with neural density estimation},
  author={B{\"o}hm, Vanessa and Kim, Alex G and Juneau, St{\'e}phanie},
  journal={Monthly Notices of the Royal Astronomical Society},
  volume={526},
  number={2},
  pages={3072--3087},
  year={2023},
  publisher={Oxford University Press}
}

@article{cranmer2020discovering,
  title={Discovering symbolic models from deep learning with inductive biases},
  author={Cranmer, Miles and Sanchez Gonzalez, Alvaro and Battaglia, Peter and Xu, Rui and Cranmer, Kyle and Spergel, David and Ho, Shirley},
  journal={Advances in neural information processing systems},
  volume={33},
  pages={17429--17442},
  year={2020}
}

@article{shao2023universal,
  title={A Universal Equation to Predict $\Omega$m from Halo and Galaxy Catalogs},
  author={Shao, Helen and de Santi, Natal{\'\i} SM and Villaescusa-Navarro, Francisco and Teyssier, Romain and Ni, Yueying and Angl{\'e}s-Alc{\'a}zar, Daniel and Genel, Shy and Steinwandel, Ulrich P and Hern{\'a}ndez-Mart{\'\i}nez, Elena and Dolag, Klaus and others},
  journal={The Astrophysical Journal},
  volume={956},
  number={2},
  pages={149},
  year={2023},
  publisher={The American Astronomical Society}
}

@article{lemos2023rediscovering,
  title={Rediscovering orbital mechanics with machine learning},
  author={Lemos, Pablo and Jeffrey, Niall and Cranmer, Miles and Ho, Shirley and Battaglia, Peter},
  journal={Machine Learning: Science and Technology},
  volume={4},
  number={4},
  pages={045002},
  year={2023},
  publisher={IOP Publishing}
}

@book{Kronberger_2024,
  title = {Symbolic Regression},
  author = {Gabriel Kronberger and Bogdan Burlacu and Michael Kommenda and Stephan M. Winkler and Michael Affenzeller},
  publisher = "Chapman \& Hall / CRC Press",
  year = "2024",
}

@article{smith2024astropt,
  title={AstroPT: Scaling Large Observation Models for Astronomy},
  author={Smith, Michael J and Roberts, Ryan J and Angeloudi, Eirini and Huertas-Company, Marc},
  journal={arXiv preprint arXiv:2405.14930},
  year={2024}
}

@article{pan2024scaling,
  title={The Scaling Law in Stellar Light Curves},
  author={Pan, Jia-Shu and Ting, Yuan-Sen and Huang, Yang and Yu, Jie and Liu, Ji-Feng},
  journal={arXiv preprint arXiv:2405.17156},
  year={2024}
}

@article{euclid2025euclid,
   title={Euclid: I. Overview of the Euclid mission},
   volume={697},
   ISSN={1432-0746},
   url={http://dx.doi.org/10.1051/0004-6361/202450810},
   DOI={10.1051/0004-6361/202450810},
   journal={Astronomy \& Astrophysics},
   publisher={EDP Sciences},
   author={Mellier, Y. and Abdurro’uf and Acevedo Barroso, J. A. and Achúcarro, A. and Adamek, J. and Adam, R. and Addison, G. E. and Aghanim, N. and Aguena, M. and Ajani, V. and Akrami, Y. and Al-Bahlawan, A. and Alavi, A. and Albuquerque, I. S. and Alestas, G. and Alguero, G. and Allaoui, A. and Allen, S. W. and Allevato, V. and Alonso-Tetilla, A. V. and Altieri, B. and Alvarez-Candal, A. and Alvi, S. and Amara, A. and Amendola, L. and Amiaux, J. and Andika, I. T. and Andreon, S. and Andrews, A. and Angora, G. and Angulo, R. E. and Annibali, F. and Anselmi, A. and Anselmi, S. and Arcari, S. and Archidiacono, M. and Aricò, G. and Arnaud, M. and Arnouts, S. and Asgari, M. and Asorey, J. and Atayde, L. and Atek, H. and Atrio-Barandela, F. and Aubert, M. and Aubourg, E. and Auphan, T. and Auricchio, N. and Aussel, B. and Aussel, H. and Avelino, P. P. and Avgoustidis, A. and Avila, S. and Awan, S. and Azzollini, R. and Baccigalupi, C. and Bachelet, E. and Bacon, D. and Baes, M. and Bagley, M. B. and Bahr-Kalus, B. and Balaguera-Antolinez, A. and Balbinot, E. and Balcells, M. and Baldi, M. and Baldry, I. and Balestra, A. and Ballardini, M. and Ballester, O. and Balogh, M. and Bañados, E. and Barbier, R. and Bardelli, S. and Baron, M. and Barreiro, T. and Barrena, R. and Barriere, J.-C. and Barros, B. J. and Barthelemy, A. and Bartolo, N. and Basset, A. and Battaglia, P. and Battisti, A. J. and Baugh, C. M. and Baumont, L. and Bazzanini, L. and Beaulieu, J.-P. and Beckmann, V. and Belikov, A. N. and Bel, J. and Bellagamba, F. and Bella, M. and Bellini, E. and Benabed, K. and Bender, R. and Benevento, G. and Bennett, C. L. and Benson, K. and Bergamini, P. and Bermejo-Climent, J. R. and Bernardeau, F. and Bertacca, D. and Berthe, M. and Berthier, J. and Bethermin, M. and Beutler, F. and Bevillon, C. and Bhargava, S. and Bhatawdekar, R. and Bianchi, D. and Bisigello, L. and Biviano, A. and Blake, R. P. and Blanchard, A. and Blazek, J. and Blot, L. and Bosco, A. and Bodendorf, C. and Boenke, T. and Böhringer, H. and Boldrini, P. and Bolzonella, M. and Bonchi, A. and Bonici, M. and Bonino, D. and Bonino, L. and Bonvin, C. and Bon, W. and Booth, J. T. and Borgani, S. and Borlaff, A. S. and Borsato, E. and Bosco, A. and Bose, B. and Botticella, M. T. and Boucaud, A. and Bouche, F. and Boucher, J. S. and Boutigny, D. and Bouvard, T. and Bouwens, R. and Bouy, H. and Bowler, R. A. A. and Bozza, V. and Bozzo, E. and Branchini, E. and Brando, G. and Brau-Nogue, S. and Brekke, P. and Bremer, M. N. and Brescia, M. and Breton, M.-A. and Brinchmann, J. and Brinckmann, T. and Brockley-Blatt, C. and Brodwin, M. and Brouard, L. and Brown, M. L. and Bruton, S. and Bucko, J. and Buddelmeijer, H. and Buenadicha, G. and Buitrago, F. and Burger, P. and Burigana, C. and Busillo, V. and Busonero, D. and Cabanac, R. and Cabayol-Garcia, L. and Cagliari, M. S. and Caillat, A. and Caillat, L. and Calabrese, M. and Calabro, A. and Calderone, G. and Calura, F. and Camacho Quevedo, B. and Camera, S. and Campos, L. and Cañas-Herrera, G. and Candini, G. P. and Cantiello, M. and Capobianco, V. and Cappellaro, E. and Cappelluti, N. and Cappi, A. and Caputi, K. I. and Cara, C. and Carbone, C. and Cardone, V. F. and Carella, E. and Carlberg, R. G. and Carle, M. and Carminati, L. and Caro, F. and Carrasco, J. M. and Carretero, J. and Carrilho, P. and Carron Duque, J. and Carry, B. and Carvalho, A. and Carvalho, C. S. and Casas, R. and Casas, S. and Casenove, P. and Casey, C. M. and Cassata, P. and Castander, F. J. and Castelao, D. and Castellano, M. and Castiblanco, L. and Castignani, G. and Castro, T. and Cavet, C. and Cavuoti, S. and Chabaud, P.-Y. and Chambers, K. C. and Charles, Y. and Charlot, S. and Chartab, N. and Chary, R. and Chaumeil, F. and Cho, H. and Chon, G. and Ciancetta, E. and Ciliegi, P. and Cimatti, A. and Cimino, M. and Cioni, M.-R. L. and Claydon, R. and Cleland, C. and Clément, B. and Clements, D. L. and Clerc, N. and Clesse, S. and Codis, S. and Cogato, F. and Colbert, J. and Cole, R. E. and Coles, P. and Collett, T. E. and Collins, R. S. and Colodro-Conde, C. and Colombo, C. and Combes, F. and Conforti, V. and Congedo, G. and Conseil, S. and Conselice, C. J. and Contarini, S. and Contini, T. and Conversi, L. and Cooray, A. R. and Copin, Y. and Corasaniti, P.-S. and Corcho-Caballero, P. and Corcione, L. and Cordes, O. and Corpace, O. and Correnti, M. and Costanzi, M. and Costille, A. and Courbin, F. and Courcoult Mifsud, L. and Courtois, H. M. and Cousinou, M.-C. and Covone, G. and Cowell, T. and Cragg, C. and Cresci, G. and Cristiani, S. and Crocce, M. and Cropper, M. and Crouzet, P. E. and Csizi, B. and Cuby, J.-G. and Cucchetti, E. and Cucciati, O. and Cuillandre, J.-C. and Cunha, P. A. C. and Cuozzo, V. and Daddi, E. and D’Addona, M. and Dafonte, C. and Dagoneau, N. and Dalessandro, E. and Dalton, G. B. and D’Amico, G. and Dannerbauer, H. and Danto, P. and Das, I. and Da Silva, A. and da Silva, R. and d’Assignies Doumerg, W. and Daste, G. and Davies, J. E. and Davini, S. and Dayal, P. and de Boer, T. and Decarli, R. and De Caro, B. and Degaudenzi, H. and Degni, G. and de Jong, J. T. A. and de la Bella, L. F. and de la Torre, S. and Delhaise, F. and Delley, D. and Delucchi, G. and De Lucia, G. and Denniston, J. and De Paolis, F. and De Petris, M. and Derosa, A. and Desai, S. and Desjacques, V. and Despali, G. and Desprez, G. and De Vicente-Albendea, J. and Deville, Y. and Dias, J. D. F. and Díaz-Sánchez, A. and Diaz, J. J. and Di Domizio, S. and Diego, J. M. and Di Ferdinando, D. and Di Giorgio, A. M. and Dimauro, P. and Dinis, J. and Dolag, K. and Dolding, C. and Dole, H. and Domínguez Sánchez, H. and Doré, O. and Dournac, F. and Douspis, M. and Dreihahn, H. and Droge, B. and Dryer, B. and Dubath, F. and Duc, P.-A. and Ducret, F. and Duffy, C. and Dufresne, F. and Duncan, C. A. J. and Dupac, X. and Duret, V. and Durrer, R. and Durret, F. and Dusini, S. and Ealet, A. and Eggemeier, A. and Eisenhardt, P. R. M. and Elbaz, D. and Elkhashab, M. Y. and Ellien, A. and Endicott, J. and Enia, A. and Erben, T. and Escartin Vigo, J. A. and Escoffier, S. and Escudero Sanz, I. and Essert, J. and Ettori, S. and Ezziati, M. and Fabbian, G. and Fabricius, M. and Fang, Y. and Farina, A. and Farina, M. and Farinelli, R. and Farrens, S. and Faustini, F. and Feltre, A. and Ferguson, A. M. N. and Ferrando, P. and Ferrari, A. G. and Ferré-Mateu, A. and Ferreira, P. G. and Ferreras, I. and Ferrero, I. and Ferriol, S. and Ferruit, P. and Filleul, D. and Finelli, F. and Finkelstein, S. L. and Finoguenov, A. and Fiorini, B. and Flentge, F. and Focardi, P. and Fonseca, J. and Fontana, A. and Fontanot, F. and Fornari, F. and Fosalba, P. and Fossati, M. and Fotopoulou, S. and Fouchez, D. and Fourmanoit, N. and Frailis, M. and Fraix-Burnet, D. and Franceschi, E. and Franco, A. and Franzetti, P. and Freihoefer, J. and Frenk, C. S. and Frittoli, G. and Frugier, P.-A. and Frusciante, N. and Fumagalli, A. and Fumagalli, M. and Fumana, M. and Fu, Y. and Gabarra, L. and Galeotta, S. and Galluccio, L. and Ganga, K. and Gao, H. and García-Bellido, J. and Garcia, K. and Gardner, J. P. and Garilli, B. and Gaspar-Venancio, L.-M. and Gasparetto, T. and Gautard, V. and Gavazzi, R. and Gaztanaga, E. and Genolet, L. and Genova Santos, R. and Gentile, F. and George, K. and Gerbino, M. and Ghaffari, Z. and Giacomini, F. and Gianotti, F. and Gibb, G. P. S. and Gillard, W. and Gillis, B. and Ginolfi, M. and Giocoli, C. and Girardi, M. and Giri, S. K. and Goh, L. W. K. and Gómez-Alvarez, P. and Gonzalez-Perez, V. and Gonzalez, A. H. and Gonzalez, E. J. and Gonzalez, J. C. and Gouyou Beauchamps, S. and Gozaliasl, G. and Gracia-Carpio, J. and Grandis, S. and Granett, B. R. and Granvik, M. and Grazian, A. and Gregorio, A. and Grenet, C. and Grillo, C. and Grupp, F. and Gruppioni, C. and Gruppuso, A. and Guerbuez, C. and Guerrini, S. and Guidi, M. and Guillard, P. and Gutierrez, C. M. and Guttridge, P. and Guzzo, L. and Gwyn, S. and Haapala, J. and Haase, J. and Haddow, C. R. and Hailey, M. and Hall, A. and Hall, D. and Hamaus, N. and Haridasu, B. S. and Harnois-Déraps, J. and Harper, C. and Hartley, W. G. and Hasinger, G. and Hassani, F. and Hatch, N. A. and Haugan, S. V. H. and Häußler, B. and Heavens, A. and Heisenberg, L. and Helmi, A. and Helou, G. and Hemmati, S. and Henares, K. and Herent, O. and Hernández-Monteagudo, C. and Heuberger, T. and Hewett, P. C. and Heydenreich, S. and Hildebrandt, H. and Hirschmann, M. and Hjorth, J. and Hoar, J. and Hoekstra, H. and Holland, A. D. and Holliman, M. S. and Holmes, W. and Hook, I. and Horeau, B. and Hormuth, F. and Hornstrup, A. and Hosseini, S. and Hu, D. and Hudelot, P. and Hudson, M. J. and Huertas-Company, M. and Huff, E. M. and Hughes, A. C. N. and Humphrey, A. and Hunt, L. K. and Huynh, D. D. and Ibata, R. and Ichikawa, K. and Iglesias-Groth, S. and Ilbert, O. and Ilić, S. and Ingoglia, L. and Iodice, E. and Israel, H. and Israelsson, U. E. and Izzo, L. and Jablonka, P. and Jackson, N. and Jacobson, J. and Jafariyazani, M. and Jahnke, K. and Jain, B. and Jansen, H. and Jarvis, M. J. and Jasche, J. and Jauzac, M. and Jeffrey, N. and Jhabvala, M. and Jimenez-Teja, Y. and Jimenez Muñoz, A. and Joachimi, B. and Johansson, P. H. and Joudaki, S. and Jullo, E. and Kajava, J. J. E. and Kang, Y. and Kannawadi, A. and Kansal, V. and Karagiannis, D. and Kärcher, M. and Kashlinsky, A. and Kazandjian, M. V. and Keck, F. and Keihänen, E. and Kerins, E. and Kermiche, S. and Khalil, A. and Kiessling, A. and Kiiveri, K. and Kilbinger, M. and Kim, J. and King, R. and Kirkpatrick, C. C. and Kitching, T. and Kluge, M. and Knabenhans, M. and Knapen, J. H. and Knebe, A. and Kneib, J.-P. and Kohley, R. and Koopmans, L. V. E. and Koskinen, H. and Koulouridis, E. and Kou, R. and Kovács, A. and Kovačić, I. and Kowalczyk, A. and Koyama, K. and Kraljic, K. and Krause, O. and Kruk, S. and Kubik, B. and Kuchner, U. and Kuijken, K. and Kümmel, M. and Kunz, M. and Kurki-Suonio, H. and Lacasa, F. and Lacey, C. G. and La Franca, F. and Lagarde, N. and Lahav, O. and Laigle, C. and La Marca, A. and La Marle, O. and Lamine, B. and Lam, M. C. and Lançon, A. and Landt, H. and Langer, M. and Lapi, A. and Larcheveque, C. and Larsen, S. S. and Lattanzi, M. and Laudisio, F. and Laugier, D. and Laureijs, R. and Laurent, V. and Lavaux, G. and Lawrenson, A. and Lazanu, A. and Lazeyras, T. and Le Boulc’h, Q. and Le Brun, A. M. C. and Le Brun, V. and Leclercq, F. and Lee, S. and Le Graet, J. and Legrand, L. and Leirvik, K. N. and Le Jeune, M. and Lembo, M. and Le Mignant, D. and Lepinzan, M. D. and Lepori, F. and Le Reun, A. and Leroy, G. and Lesci, G. F. and Lesgourgues, J. and Leuzzi, L. and Levi, M. E. and Liaudat, T. I. and Libet, G. and Liebing, P. and Ligori, S. and Lilje, P. B. and Lin, C.-C. and Linde, D. and Linder, E. and Lindholm, V. and Linke, L. and Li, S.-S. and Liu, S. J. and Lloro, I. and Lobo, F. S. N. and Lodieu, N. and Lombardi, M. and Lombriser, L. and Lonare, P. and Longo, G. and López-Caniego, M. and Lopez Lopez, X. and Lorenzo Alvarez, J. and Loureiro, A. and Loveday, J. and Lusso, E. and Macias-Perez, J. and Maciaszek, T. and Maggio, G. and Magliocchetti, M. and Magnard, F. and Magnier, E. A. and Magro, A. and Mahler, G. and Mainetti, G. and Maino, D. and Maiorano, E. and Maiorano, E. and Malavasi, N. and Mamon, G. A. and Mancini, C. and Mandelbaum, R. and Manera, M. and Manjón-García, A. and Mannucci, F. and Mansutti, O. and Manteiga Outeiro, M. and Maoli, R. and Maraston, C. and Marcin, S. and Marcos-Arenal, P. and Margalef-Bentabol, B. and Marggraf, O. and Marinucci, D. and Marinucci, M. and Markovic, K. and Marleau, F. R. and Marpaud, J. and Martignac, J. and Martín-Fleitas, J. and Martin-Moruno, P. and Martin, E. L. and Martinelli, M. and Martinet, N. and Martin, H. and Martins, C. J. A. P. and Marulli, F. and Massari, D. and Massey, R. and Masters, D. C. and Matarrese, S. and Matsuoka, Y. and Matthew, S. and Maughan, B. J. and Mauri, N. and Maurin, L. and Maurogordato, S. and McCarthy, K. and McConnachie, A. W. and McCracken, H. J. and McDonald, I. and McEwen, J. D. and McPartland, C. J. R. and Medinaceli, E. and Mehta, V. and Mei, S. and Melchior, M. and Melin, J.-B. and Ménard, B. and Mendes, J. and Mendez-Abreu, J. and Meneghetti, M. and Mercurio, A. and Merlin, E. and Metcalf, R. B. and Meylan, G. and Migliaccio, M. and Mignoli, M. and Miller, L. and Miluzio, M. and Milvang-Jensen, B. and Mimoso, J. P. and Miquel, R. and Miyatake, H. and Mobasher, B. and Mohr, J. J. and Monaco, P. and Monguió, M. and Montoro, A. and Mora, A. and Moradinezhad Dizgah, A. and Moresco, M. and Moretti, C. and Morgante, G. and Morisset, N. and Moriya, T. J. and Morris, P. W. and Mortlock, D. J. and Moscardini, L. and Mota, D. F. and Mottet, S. and Moustakas, L. A. and Moutard, T. and Müller, T. and Munari, E. and Murphree, G. and Murray, C. and Murray, N. and Musi, P. and Nadathur, S. and Nagam, B. C. and Nagao, T. and Naidoo, K. and Nakajima, R. and Nally, C. and Natoli, P. and Navarro-Alsina, A. and Navarro Girones, D. and Neissner, C. and Nersesian, A. and Nesseris, S. and Nguyen-Kim, H. N. and Nicastro, L. and Nichol, R. C. and Nielbock, M. and Niemi, S.-M. and Nieto, S. and Nilsson, K. and Noller, J. and Norberg, P. and Nouri-Zonoz, A. and Ntelis, P. and Nucita, A. A. and Nugent, P. and Nunes, N. J. and Nutma, T. and Ocampo, I. and Odier, J. and Oesch, P. A. and Oguri, M. and Magalhaes Oliveira, D. and Onoue, M. and Oosterbroek, T. and Oppizzi, F. and Ordenovic, C. and Osato, K. and Pacaud, F. and Pace, F. and Padilla, C. and Paech, K. and Pagano, L. and Page, M. J. and Palazzi, E. and Paltani, S. and Pamuk, S. and Pandolfi, S. and Paoletti, D. and Paolillo, M. and Papaderos, P. and Pardede, K. and Parimbelli, G. and Parmar, A. and Partmann, C. and Pasian, F. and Passalacqua, F. and Paterson, K. and Patrizii, L. and Pattison, C. and Paulino-Afonso, A. and Paviot, R. and Peacock, J. A. and Pearce, F. R. and Pedersen, K. and Peel, A. and Peletier, R. F. and Pellejero Ibanez, M. and Pello, R. and Penny, M. T. and Percival, W. J. and Perez-Garrido, A. and Perotto, L. and Pettorino, V. and Pezzotta, A. and Pezzuto, S. and Philippon, A. and Pierre, M. and Piersanti, O. and Pietroni, M. and Piga, L. and Pilo, L. and Pires, S. and Pisani, A. and Pizzella, A. and Pizzuti, L. and Plana, C. and Polenta, G. and Pollack, J. E. and Poncet, M. and Pöntinen, M. and Pool, P. and Popa, L. A. and Popa, V. and Popp, J. and Porciani, C. and Porth, L. and Potter, D. and Poulain, M. and Pourtsidou, A. and Pozzetti, L. and Prandoni, I. and Pratt, G. W. and Prezelus, S. and Prieto, E. and Pugno, A. and Quai, S. and Quilley, L. and Racca, G. D. and Raccanelli, A. and Rácz, G. and Radinović, S. and Radovich, M. and Ragagnin, A. and Ragnit, U. and Raison, F. and Ramos-Chernenko, N. and Ranc, C. and Rasera, Y. and Raylet, N. and Rebolo, R. and Refregier, A. and Reimberg, P. and Reiprich, T. H. and Renk, F. and Renzi, A. and Retre, J. and Revaz, Y. and Reylé, C. and Reynolds, L. and Rhodes, J. and Ricci, F. and Ricci, M. and Riccio, G. and Ricken, S. O. and Rissanen, S. and Risso, I. and Rix, H.-W. and Robin, A. C. and Rocca-Volmerange, B. and Rocci, P.-F. and Rodenhuis, M. and Rodighiero, G. and Rodriguez Monroy, M. and Rollins, R. P. and Romanello, M. and Roman, J. and Romelli, E. and Romero-Gomez, M. and Roncarelli, M. and Rosati, P. and Rosset, C. and Rossetti, E. and Roster, W. and Rottgering, H. J. A. and Rozas-Fernández, A. and Ruane, K. and Rubino-Martin, J. A. and Rudolph, A. and Ruppin, F. and Rusholme, B. and Sacquegna, S. and Sáez-Casares, I. and Saga, S. and Saglia, R. and Sahlén, M. and Saifollahi, T. and Sakr, Z. and Salvalaggio, J. and Salvaterra, R. and Salvati, L. and Salvato, M. and Salvignol, J.-C. and Sánchez, A. G. and Sanchez, E. and Sanders, D. B. and Sapone, D. and Saponara, M. and Sarpa, E. and Sarron, F. and Sartori, S. and Sartoris, B. and Sassolas, B. and Sauniere, L. and Sauvage, M. and Sawicki, M. and Scaramella, R. and Scarlata, C. and Scharré, L. and Schaye, J. and Schewtschenko, J. A. and Schindler, J.-T. and Schinnerer, E. and Schirmer, M. and Schmidt, F. and Schmidt, F. and Schmidt, M. and Schneider, A. and Schneider, M. and Schneider, P. and Schöneberg, N. and Schrabback, T. and Schultheis, M. and Schulz, S. and Schuster, N. and Schwartz, J. and Sciotti, D. and Scodeggio, M. and Scognamiglio, D. and Scott, D. and Scottez, V. and Secroun, A. and Sefusatti, E. and Seidel, G. and Seiffert, M. and Sellentin, E. and Selwood, M. and Semboloni, E. and Sereno, M. and Serjeant, S. and Serrano, S. and Setnikar, G. and Shankar, F. and Sharples, R. M. and Short, A. and Shulevski, A. and Shuntov, M. and Sias, M. and Sikkema, G. and Silvestri, A. and Simon, P. and Sirignano, C. and Sirri, G. and Skottfelt, J. and Slezak, E. and Sluse, D. and Smith, G. P. and Smith, L. C. and Smith, R. E. and Smit, S. J. A. and Soldano, F. and Solheim, B. G. B. and Sorce, J. G. and Sorrenti, F. and Soubrie, E. and Spinoglio, L. and Spurio Mancini, A. and Stadel, J. and Stagnaro, L. and Stanco, L. and Stanford, S. A. and Starck, J.-L. and Stassi, P. and Steinwagner, J. and Stern, D. and Stone, C. and Strada, P. and Strafella, F. and Stramaccioni, D. and Surace, C. and Sureau, F. and Suyu, S. H. and Swindells, I. and Szafraniec, M. and Szapudi, I. and Taamoli, S. and Talia, M. and Tallada-Crespí, P. and Tanidis, K. and Tao, C. and Tarrío, P. and Tavagnacco, D. and Taylor, A. N. and Taylor, J. E. and Taylor, P. L. and Teixeira, E. M. and Tenti, M. and Teodoro Idiago, P. and Teplitz, H. I. and Tereno, I. and Tessore, N. and Testa, V. and Testera, G. and Tewes, M. and Teyssier, R. and Theret, N. and Thizy, C. and Thomas, P. D. and Toba, Y. and Toft, S. and Toledo-Moreo, R. and Tolstoy, E. and Tommasi, E. and Torbaniuk, O. and Torradeflot, F. and Tortora, C. and Tosi, S. and Tosti, S. and Trifoglio, M. and Troja, A. and Trombetti, T. and Tronconi, A. and Tsedrik, M. and Tsyganov, A. and Tucci, M. and Tutusaus, I. and Uhlemann, C. and Ulivi, L. and Urbano, M. and Vacher, L. and Vaillon, L. and Valageas, P. and Valdes, I. and Valentijn, E. A. and Valenziano, L. and Valieri, C. and Valiviita, J. and Van den Broeck, M. and Vassallo, T. and Vavrek, R. and Vega-Ferrero, J. and Venemans, B. and Venhola, A. and Ventura, S. and Verdoes Kleijn, G. and Vergani, D. and Verma, A. and Vernizzi, F. and Veropalumbo, A. and Verza, G. and Vescovi, C. and Vibert, D. and Viel, M. and Vielzeuf, P. and Viglione, C. and Viitanen, A. and Villaescusa-Navarro, F. and Vinciguerra, S. and Visticot, F. and Voggel, K. and von Wietersheim-Kramsta, M. and Vriend, W. J. and Wachter, S. and Walmsley, M. and Walth, G. and Walton, D. M. and Walton, N. A. and Wander, M. and Wang, L. and Wang, Y. and Weaver, J. R. and Weller, J. and Wetzstein, M. and Whalen, D. J. and Whittam, I. H. and Widmer, A. and Wiesmann, M. and Wilde, J. and Williams, O. R. and Winther, H.-A. and Wittje, A. and Wong, J. H. W. and Wright, A. H. and Yankelevich, V. and Yeung, H. W. and Yoon, M. and Youles, S. and Yung, L. Y. A. and Zacchei, A. and Zalesky, L. and Zamorani, G. and Zamorano Vitorelli, A. and Zanoni Marc, M. and Zennaro, M. and Zerbi, F. M. and Zinchenko, I. A. and Zoubian, J. and Zucca, E. and Zumalacarregui, M.},
   year={2025},
   month=Apr, pages={A1} }

@misc{torchdiffeq,
	author={Chen, Ricky T. Q.},
	title={torchdiffeq},
	year={2018},
	url={https://github.com/rtqichen/torchdiffeq},
}

@article{Blanton_2005,
doi = {10.1086/429803},
url = {https://doi.org/10.1086/429803},
year = {2005},
month = {jun},
publisher = {},
volume = {129},
number = {6},
pages = {2562},
author = {Blanton, Michael R. and Schlegel, David J. and Strauss, Michael A. and Brinkmann, J. and Finkbeiner, Douglas and Fukugita, Masataka and Gunn, James E. and Hogg, David W. and Ivezić, Željko and Knapp, G. R. and Lupton, Robert H. and Munn, Jeffrey A. and Schneider, Donald P. and Tegmark, Max and Zehavi, Idit},
title = {New York University Value-Added Galaxy Catalog: A Galaxy Catalog Based on New Public Surveys*},
journal = {The Astronomical Journal}
}

@article{corner,
      doi = {10.21105/joss.00024},
      url = {https://doi.org/10.21105/joss.00024},
      year  = {2016},
      month = {jun},
      publisher = {The Open Journal},
      volume = {1},
      number = {2},
      pages = {24},
      author = {Daniel Foreman-Mackey},
      title = {corner.py: Scatterplot matrices in Python},
      journal = {The Journal of Open Source Software}
    }

@article{aihara2011eighth,
  title={The eighth data release of the Sloan Digital Sky Survey: first data from SDSS-III},
  author={Aihara, Hiroaki and Allende Prieto, Carlos and An, Deokkeun and Anderson, Scott F and Aubourg, Eric and Balbinot, Eduardo and Beers, Timothy C and Berlind, Andreas A and Bickerton, Steven J and Bizyaev, Dmitry and others},
  journal={The Astrophysical Journal Supplement Series},
  volume={193},
  number={2},
  pages={29},
  year={2011},
  publisher={The American Astronomical Society}
}

@article{kingma2014adam,
  title={Adam: A method for stochastic optimization},
  author={Kingma, Diederik P and Ba, Jimmy},
  journal={arXiv preprint arXiv:1412.6980},
  year={2014}
}

@article{Abdurro’uf_2022,
doi = {10.3847/1538-4365/ac4414},
url = {https://doi.org/10.3847/1538-4365/ac4414},
year = {2022},
month = {mar},
publisher = {The American Astronomical Society},
volume = {259},
number = {2},
pages = {35},
author = {Abdurro’uf and Accetta, Katherine and Aerts, Conny and Silva Aguirre, Víctor and Ahumada, Romina and Ajgaonkar, Nikhil and Filiz Ak, N. and Alam, Shadab and Allende Prieto, Carlos and Almeida, Andrés and Anders, Friedrich and Anderson, Scott F. and Andrews, Brett H. and Anguiano, Borja and Aquino-Ortíz, Erik and Aragón-Salamanca, Alfonso and Argudo-Fernández, Maria and Ata, Metin and Aubert, Marie and Avila-Reese, Vladimir and Badenes, Carles and Barbá, Rodolfo H. and Barger, Kat and Barrera-Ballesteros, Jorge K. and Beaton, Rachael L. and Beers, Timothy C. and Belfiore, Francesco and Bender, Chad F. and Bernardi, Mariangela and Bershady, Matthew A. and Beutler, Florian and Bidin, Christian Moni and Bird, Jonathan C. and Bizyaev, Dmitry and Blanc, Guillermo A. and Blanton, Michael R. and Boardman, Nicholas Fraser and Bolton, Adam S. and Boquien, Médéric and Borissova, Jura and Bovy, Jo and Brandt, W. N. and Brown, Jordan and Brownstein, Joel R. and Brusa, Marcella and Buchner, Johannes and Bundy, Kevin and Burchett, Joseph N. and Bureau, Martin and Burgasser, Adam and Cabang, Tuesday K. and Campbell, Stephanie and Cappellari, Michele and Carlberg, Joleen K. and Wanderley, Fábio Carneiro and Carrera, Ricardo and Cash, Jennifer and Chen, Yan-Ping and Chen, Wei-Huai and Cherinka, Brian and Chiappini, Cristina and Choi, Peter Doohyun and Chojnowski, S. Drew and Chung, Haeun and Clerc, Nicolas and Cohen, Roger E. and Comerford, Julia M. and Comparat, Johan and da Costa, Luiz and Covey, Kevin and Crane, Jeffrey D. and Cruz-Gonzalez, Irene and Culhane, Connor and Cunha, Katia and Dai, Y. Sophia and Damke, Guillermo and Darling, Jeremy and Davidson Jr., James W. and Davies, Roger and Dawson, Kyle and De Lee, Nathan and Diamond-Stanic, Aleksandar M. and Cano-Díaz, Mariana and Sánchez, Helena Domínguez and Donor, John and Duckworth, Chris and Dwelly, Tom and Eisenstein, Daniel J. and Elsworth, Yvonne P. and Emsellem, Eric and Eracleous, Mike and Escoffier, Stephanie and Fan, Xiaohui and Farr, Emily and Feng, Shuai and Fernández-Trincado, José G. and Feuillet, Diane and Filipp, Andreas and Fillingham, Sean P and Frinchaboy, Peter M. and Fromenteau, Sebastien and Galbany, Lluís and García, Rafael A. and García-Hernández, D. A. and Ge, Junqiang and Geisler, Doug and Gelfand, Joseph and Géron, Tobias and Gibson, Benjamin J. and Goddy, Julian and Godoy-Rivera, Diego and Grabowski, Kathleen and Green, Paul J. and Greener, Michael and Grier, Catherine J. and Griffith, Emily and Guo, Hong and Guy, Julien and Hadjara, Massinissa and Harding, Paul and Hasselquist, Sten and Hayes, Christian R. and Hearty, Fred and Hernández, Jesús and Hill, Lewis and Hogg, David W. and Holtzman, Jon A. and Horta, Danny and Hsieh, Bau-Ching and Hsu, Chin-Hao and Hsu, Yun-Hsin and Huber, Daniel and Huertas-Company, Marc and Hutchinson, Brian and Hwang, Ho Seong and Ibarra-Medel, Héctor J. and Chitham, Jacob Ider and Ilha, Gabriele S. and Imig, Julie and Jaekle, Will and Jayasinghe, Tharindu and Ji, Xihan and Johnson, Jennifer A. and Jones, Amy and Jönsson, Henrik and Katkov, Ivan and Khalatyan, Dr. Arman and Kinemuchi, Karen and Kisku, Shobhit and Knapen, Johan H. and Kneib, Jean-Paul and Kollmeier, Juna A. and Kong, Miranda and Kounkel, Marina and Kreckel, Kathryn and Krishnarao, Dhanesh and Lacerna, Ivan and Lane, Richard R. and Langgin, Rachel and Lavender, Ramon and Law, David R. and Lazarz, Daniel and Leung, Henry W. and Leung, Ho-Hin and Lewis, Hannah M. and Li, Cheng and Li, Ran and Lian, Jianhui and Liang, Fu-Heng and Lin, Lihwai and Lin, Yen-Ting and Lin, Sicheng and Lintott, Chris and Long, Dan and Longa-Peña, Penélope and López-Cobá, Carlos and Lu, Shengdong and Lundgren, Britt F. and Luo, Yuanze and Mackereth, J. Ted and de la Macorra, Axel and Mahadevan, Suvrath and Majewski, Steven R. and Manchado, Arturo and Mandeville, Travis and Maraston, Claudia and Margalef-Bentabol, Berta and Masseron, Thomas and Masters, Karen L. and Mathur, Savita and McDermid, Richard M. and Mckay, Myles and Merloni, Andrea and Merrifield, Michael and Meszaros, Szabolcs and Miglio, Andrea and Di Mille, Francesco and Minniti, Dante and Minsley, Rebecca and Monachesi, Antonela and Moon, Jeongin and Mosser, Benoit and Mulchaey, John and Muna, Demitri and Muñoz, Ricardo R. and Myers, Adam D. and Myers, Natalie and Nadathur, Seshadri and Nair, Preethi and Nandra, Kirpal and Neumann, Justus and Newman, Jeffrey A. and Nidever, David L. and Nikakhtar, Farnik and Nitschelm, Christian and O’Connell, Julia E. and Garma-Oehmichen, Luis and Luan Souza de Oliveira, Gabriel and Olney, Richard and Oravetz, Daniel and Ortigoza-Urdaneta, Mario and Osorio, Yeisson and Otter, Justin and Pace, Zachary J. and Padilla, Nelson and Pan, Kaike and Pan, Hsi-An and Parikh, Taniya and Parker, James and Peirani, Sebastien and Peña Ramírez, Karla and Penny, Samantha and Percival, Will J. and Perez-Fournon, Ismael and Pinsonneault, Marc and Poidevin, Frédérick and Poovelil, Vijith Jacob and Price-Whelan, Adrian M. and Bárbara de Andrade Queiroz, Anna and Raddick, M. Jordan and Ray, Amy and Rembold, Sandro Barboza and Riddle, Nicole and Riffel, Rogemar A. and Riffel, Rogério and Rix, Hans-Walter and Robin, Annie C. and Rodríguez-Puebla, Aldo and Roman-Lopes, Alexandre and Román-Zúñiga, Carlos and Rose, Benjamin and Ross, Ashley J. and Rossi, Graziano and Rubin, Kate H. R. and Salvato, Mara and Sánchez, Sebástian F. and Sánchez-Gallego, José R. and Sanderson, Robyn and Santana Rojas, Felipe Antonio and Sarceno, Edgar and Sarmiento, Regina and Sayres, Conor and Sazonova, Elizaveta and Schaefer, Adam L. and Schiavon, Ricardo and Schlegel, David J and Schneider, Donald P. and Schultheis, Mathias and Schwope, Axel and Serenelli, Aldo and Serna, Javier and Shao, Zhengyi and Shapiro, Griffin and Sharma, Anubhav and Shen, Yue and Shetrone, Matthew and Shu, Yiping and Simon, Joshua D. and Skrutskie, M. F. and Smethurst, Rebecca and Smith, Verne and Sobeck, Jennifer and Spoo, Taylor and Sprague, Dani and Stark, David V. and Stassun, Keivan G. and Steinmetz, Matthias and Stello, Dennis and Stone-Martinez, Alexander and Storchi-Bergmann, Thaisa and Stringfellow, Guy S. and Stutz, Amelia and Su, Yung-Chau and Taghizadeh-Popp, Manuchehr and Talbot, Michael S. and Tayar, Jamie and Telles, Eduardo and Teske, Johanna and Thakar, Ani and Theissen, Christopher and Tkachenko, Andrew and Thomas, Daniel and Tojeiro, Rita and Hernandez Toledo, Hector and Troup, Nicholas W. and Trump, Jonathan R. and Trussler, James and Turner, Jacqueline and Tuttle, Sarah and Unda-Sanzana, Eduardo and Vázquez-Mata, José Antonio and Valentini, Marica and Valenzuela, Octavio and Vargas-González, Jaime and Vargas-Magaña, Mariana and Alfaro, Pablo Vera and Villanova, Sandro and Vincenzo, Fiorenzo and Wake, David and Warfield, Jack T. and Washington, Jessica Diane and Weaver, Benjamin Alan and Weijmans, Anne-Marie and Weinberg, David H. and Weiss, Achim and Westfall, Kyle B. and Wild, Vivienne and Wilde, Matthew C. and Wilson, John C. and Wilson, Robert F. and Wilson, Mikayla and Wolf, Julien and Wood-Vasey, W. M. and Yan, Renbin and Zamora, Olga and Zasowski, Gail and Zhang, Kai and Zhao, Cheng and Zheng, Zheng and Zheng, Zheng and Zhu, Kai},
title = {The Seventeenth Data Release of the Sloan Digital Sky Surveys: Complete Release of MaNGA, MaStar, and APOGEE-2 Data},
journal = {The Astrophysical Journal Supplement Series}
}

@article{Suchikova2026GAIDeT,
    author  = {Suchikova, Y. and Tsybuliak, N. and
               Teixeira da Silva, J. A. and Nazarovets, S.},
    title   = {{GAIDeT} ({Generative AI Delegation Taxonomy}):
               A taxonomy for humans to delegate tasks to generative
               artificial intelligence in scientific research and publishing},
    journal = {Accountability in Research},
    year    = {2026},
    month   = apr,
    volume  = {33},
    number  = {3},
    pages     = {2544331},
    doi     = {10.1080/08989621.2025.2544331}
  }

\end{document}